\documentclass{egpubl}
\usepackage{eurovis2027}
\STAREurovis
\CGFccbyncnd

\usepackage[T1]{fontenc}
\usepackage{dfadobe}
\usepackage{cite}
\BibtexOrBiblatex
\electronicVersion
\ifpdf
  \pdfpagewidth=\paperwidth
  \pdfpageheight=\paperheight
\fi
\PrintedOrElectronic
\ifpdf
  \usepackage[pdftex]{graphicx}
\else
  \usepackage[dvips]{graphicx}
\fi
\usepackage{egweblnk}

\title[Multimodal Intent Modeling in Visual Analytics]{Multimodal Intent Modeling in Visual Analytics:\\Channels, Context, and Interpretation Before and After LLMs}

\author[D.~Liu \& Y.~Chen]{Dongyu Liu\orcid{0000-0002-8915-2785} and Yueqiao Chen\orcid{0009-0007-2682-6862}\\
UC Davis, Davis, CA, USA\\
\texttt{dyuliu@ucdavis.edu}, \texttt{yeqchen@ucdavis.edu}}

\usepackage{amsmath,amssymb}
\usepackage{array}
\usepackage{enumitem}
\usepackage{tabularx}
\usepackage{booktabs}
\usepackage{multirow}
\usepackage{multicol}
\usepackage{makecell}
\usepackage{xurl}
\usepackage[dvipsnames,table]{xcolor}
\usepackage{tikz}
\usetikzlibrary{arrows.meta,positioning,calc,fit,backgrounds,shapes.geometric,decorations.pathreplacing}
\usepackage{pgfplots}
\pgfplotsset{compat=1.18}
\usepackage{pifont}
\usepackage{placeins}
\usepackage{capt-of}

\usepackage{tcolorbox}
\tcbuselibrary{skins,breakable}
\usepackage{marginnote}
\usepackage{adjustbox}
\hypersetup{hidelinks}

\newcolumntype{Y}{>{\raggedright\arraybackslash}X}
\definecolor{dypink}{HTML}{ec008c}

\DeclareRobustCommand{\dy}[1]{\leavevmode{\color{dypink}{}#1}}

\definecolor{lightblue}{RGB}{199, 233, 255}

\newif\ifreviewnotes
\reviewnotesfalse
\definecolor{reviewInk}{HTML}{A31662}
\makeatletter
\newcommand{\reviewmargin}[2]{%
  \begingroup
  \let\revieworiginalmargintest\@mn@margintest
  \def\@mn@margintest{%
    \revieworiginalmargintest
    \if@twocolumn
      \ifx\@mn@currxpos\relax\else
        \ifx\@mn@currxpos\@empty\else
          \ifdim\@mn@currxpos<\dimexpr1in+\oddsidemargin+.5\textwidth\relax
            \@tempswafalse
          \else\@tempswatrue\fi
        \fi
      \fi
    \fi}%
  \marginnote{#1}[#2]%
  \endgroup}
\makeatother
\newcommand{\reviewnote}[4][0pt]{%
  \ifreviewnotes
    \reviewmargin{%
      \parbox[t]{\marginparwidth}{%
        \raggedright\normalfont\sffamily\fontsize{7}{8}\selectfont
        \color{reviewInk}%
        \hbox to\marginparwidth{\rule{0pt}{16pt}\textbf{#2}\hfill
          \ifpdf
            \pdfannot width 16pt height 16pt depth 0pt {%
              /Subtype /Text /Name /Note /C [1 0.84 0.92]
              /T (Author review) /Subj (#2)
              /Contents (\pdfescapestring{#4}) /Open false
            }%
          \fi\kern16pt}%
        \par\vspace{2pt}\hrule height .4pt\vspace{2pt}#3\par
      }%
    }{#1}%
  \fi}

\newcommand{\secref}[1]{Sec.~\ref{#1}}
\newcommand{\secrefs}[2]{Secs.~\ref{#1}--\ref{#2}}
\newcommand{\figlabel}[1]{Fig.~#1}
\newcommand{\figref}[1]{\figlabel{\ref{#1}}}
\newcommand{\tabref}[1]{\mbox{Table}~\ref{#1}}
\makeatletter
\renewcommand{\fnum@figure}{\figlabel{\thefigure}}
\makeatother

\definecolor{chDescribe}{HTML}{0072B2}
\definecolor{chIndicate}{HTML}{E69F00}
\definecolor{chDepict}{HTML}{009E73}
\definecolor{chSpecify}{HTML}{CC79A7}
\definecolor{chEnact}{HTML}{D55E00}
\definecolor{ctxGray}{HTML}{6E6E6E}
\definecolor{chDescribeText}{HTML}{005A8C}
\definecolor{chIndicateText}{HTML}{8F5E00}
\definecolor{chDepictText}{HTML}{00704F}
\definecolor{chSpecifyText}{HTML}{9A4775}
\definecolor{chEnactText}{HTML}{A84700}
\definecolor{eraRule}{HTML}{D4D4D4}
\definecolor{eraLearned}{HTML}{A3A3A3}
\definecolor{eraLLM}{HTML}{5F5F5F}
\definecolor{eraAgentic}{HTML}{1F1F1F}
\colorlet{heatInk}{black!70}

\newcommand{\chname}[2]{\mbox{\textcolor{#1}{\rule{0.55em}{0.55em}}\,\textcolor{#1Text}{\textsf{\textbf{#2}}}}}
\newcommand{\Describe}{\chname{chDescribe}{Describe}}
\newcommand{\Indicate}{\chname{chIndicate}{Indicate}}
\newcommand{\Depict}{\chname{chDepict}{Depict}}
\newcommand{\Specify}{\chname{chSpecify}{Specify}}
\newcommand{\Enact}{\chname{chEnact}{Enact}}

\newcommand{\yes}{\ding{108}}
\newcommand{\no}{\textcolor{black!25}{\textperiodcentered}}
\newcommand{\dotc}[1]{\textcolor{#1}{\ding{108}}}
\newcommand{\matrixerakey}{%
  \mbox{\textcolor{eraRule}{\rule{5pt}{5pt}}~rule-based},
  \mbox{\textcolor{eraLearned}{\rule{5pt}{5pt}}~learned (non-LLM)},
  \mbox{\textcolor{eraLLM}{\rule{5pt}{5pt}}~fixed-pipeline LLM}, and
  \mbox{\textcolor{eraAgentic}{\rule{5pt}{5pt}}~agentic LLM}}

\DeclareRobustCommand{\issue}[1]{\textsf{\textbf{O#1}}}
\DeclareRobustCommand{\issueanchor}[1]{\hypertarget{openissue.#1}{\issue{#1}}}
\DeclareRobustCommand{\issueref}[1]{\hyperlink{openissue.#1}{\issue{#1}}}
\DeclareRobustCommand{\chal}[1]{\textsf{\textbf{C#1}}}
\DeclareRobustCommand{\q}[1]{\textsf{\textbf{Q#1}}}
\DeclareRobustCommand{\chalanchor}[1]{\MakeLinkTarget*{challenge.#1}\chal{#1}}
\DeclareRobustCommand{\chalref}[1]{\hyperlink{challenge.#1}{\chal{#1}}}

\newtcolorbox{takeaway}[1][]{enhanced,unbreakable,colback=black!3,colframe=black!35,boxrule=0.4pt,arc=1pt,left=4pt,right=4pt,top=2pt,bottom=2pt,fonttitle=\small\bfseries\sffamily,coltitle=black,colbacktitle=black!8,title={#1}}
\newenvironment{issuelist}{\begin{itemize}[leftmargin=2.6em,labelwidth=2.2em,labelsep=0.4em,align=left,itemsep=1pt,topsep=2pt]}{\end{itemize}}

\tikzset{every node/.append style={execute at begin node={\hyphenpenalty10000\exhyphenpenalty10000\relax}}}

\newcommand{\nCoded}{125}

\newcommand{\nSystems}{119}
\newcommand{\nBench}{6}

\newcommand{\nSeed}{161}
\newcommand{\nSurveyAdded}{11}
\newcommand{\nSearchAdded}{145}
\newcommand{\nScreened}{317}
\newcommand{\nEarlierBackground}{122}
\newcommand{\nCandidates}{195}
\newcommand{\nScreenExcluded}{70}

\newcommand{\nVISProgramScreened}{204}

\newcommand{\nLLMPubTwentyFour}{6}
\newcommand{\nLLMPubTwentyFive}{13}
\newcommand{\nLLMPubTwentySix}{25}
\newcommand{\nPreRecent}{14}

\newcommand{\nPre}{69}
\newcommand{\nLLM}{46}
\newcommand{\nRule}{48}
\newcommand{\nLearned}{21}
\newcommand{\nLLMonly}{34}
\newcommand{\nAgentic}{12}
\newcommand{\nEraNone}{4}

\newcommand{\nVisPre}{51}
\newcommand{\nVisLLM}{42}

\newcommand{\nEditPre}{30}
\newcommand{\nEditLLM}{23}

\newcommand{\nClarPre}{6}
\newcommand{\nClarLLM}{2}
\newcommand{\nClarAll}{8}

\newcommand{\nAltsAll}{33}
\newcommand{\nProbPre}{5}
\newcommand{\nProbLLM}{1}
\newcommand{\nProbAll}{6}

\newcommand{\nDfltAll}{58}

\newcommand{\nNoAmbAll}{28}

\newcommand{\nSelfRepPre}{14}
\newcommand{\nSelfRepLLM}{8}
\newcommand{\nSelfRepAll}{24}

\newcommand{\nAnnotAll}{37}

\newcommand{\nPercAll}{18}

\newcommand{\nBehPredAll}{4}

\newcommand{\nSimulAll}{5}
\newcommand{\nNoMeasPre}{28}
\newcommand{\nNoMeasLLM}{21}
\newcommand{\nNoMeasAll}{51}

\newcommand{\nGoalPre}{0}
\newcommand{\nGoalLLM}{18}

\newcommand{\nGoalStatedPre}{0}
\newcommand{\nGoalStatedLLM}{16}

\newcommand{\nGoalNoTaskLLM}{11}

\newcommand{\nTaskPre}{16}
\newcommand{\nTaskLLM}{15}

\newcommand{\nCrossLLM}{3}
\newcommand{\nCrossAll}{7}

\newcommand{\nEpiLLM}{40}
\newcommand{\nEpiAll}{96}
\newcommand{\nImgPre}{0}
\newcommand{\nImgLLM}{7}

\newcommand{\nStructAll}{94}

\newcommand{\nHistLLM}{18}

\newcommand{\nDomAll}{29}

\newcommand{\nDataAll}{111}

\newcommand{\nEquiAll}{19}

\newcommand{\nAssignAll}{12}

\newcommand{\nCompAll}{53}

\newcommand{\nRedunAll}{0}

\newcommand{\nImpExpLLM}{4}
\newcommand{\nImpExpAll}{14}

\newcommand{\nCommMulPre}{34}
\newcommand{\nCommMulLLM}{29}
\newcommand{\nCommMulAll}{64}
\newcommand{\nDescPre}{31}
\newcommand{\nDescLLM}{44}
\newcommand{\nDescAll}{77}
\newcommand{\nEnPre}{25}
\newcommand{\nEnLLM}{5}
\newcommand{\nEnAll}{32}

\newcommand{\nIndAll}{57}

\newcommand{\nDepAll}{28}
\newcommand{\nSpePre}{25}
\newcommand{\nSpeLLM}{12}
\newcommand{\nSpeAll}{38}
\newcommand{\nCodePre}{1}
\newcommand{\nCodeLLM}{15}

\newcommand{\nStudyAll}{100}
\newcommand{\nMstepPre}{0}
\newcommand{\nMstepLLM}{12}

\newcommand{\nSiteBPre}{45}
\newcommand{\nSiteBLLM}{0}
\newcommand{\nSiteBAll}{45}
\newcommand{\nSiteLPre}{0}
\newcommand{\nSiteLLLM}{5}
\newcommand{\nSiteLAll}{5}
\newcommand{\nSiteSPre}{0}
\newcommand{\nSiteSLLM}{36}
\newcommand{\nSiteSAll}{36}
\newcommand{\nSiteFPre}{4}
\newcommand{\nSiteFLLM}{5}
\newcommand{\nSiteFAll}{9}
\newcommand{\nSiteMPre}{20}
\newcommand{\nSiteMLLM}{0}
\newcommand{\nSiteMAll}{20}
\newcommand{\nExpGPre}{4}
\newcommand{\nExpGLLM}{16}

\newcommand{\nExpKPre}{28}
\newcommand{\nExpKLLM}{31}

\newcommand{\nEdKPre}{23}
\newcommand{\nEdKLLM}{19}

\newcommand{\nEdGPre}{1}
\newcommand{\nEdGLLM}{5}

\newcommand{\nApprPlanAll}{6}

\newcommand{\nApprScopeAll}{1}

\newcommand{\nApprNoneAll}{5}

\newcommand{\nActingAll}{12}

\newcommand{\nSiteBShown}{37}
\newcommand{\nSiteBEd}{26}
\newcommand{\nSiteLShown}{5}
\newcommand{\nSiteLEd}{4}
\newcommand{\nSiteSShown}{34}
\newcommand{\nSiteSEd}{18}
\newcommand{\nSiteFShown}{4}
\newcommand{\nSiteFEd}{1}
\newcommand{\nSiteMShown}{13}
\newcommand{\nSiteMEd}{4}
\newcommand{\nStudyN}{99}
\newcommand{\nMedianParticipants}{14}
\newcommand{\nMM}{48}

\newcommand{\nMMSelf}{20}

\newcommand{\nKDescLLM}{32}
\newcommand{\nKSysLLM}{23}
\newcommand{\nKAnyChanLLM}{35}
\newcommand{\nKInputHiddenLLM}{7}
\newcommand{\nKAnyChanPre}{38}
\newcommand{\nKInputHiddenPre}{12}

\newcommand{\nEnSelf}{9}
\newcommand{\nSelfRepStatedAll}{8}
\newcommand{\nSelfRepConfAll}{16}

\newcommand{\nDomKAll}{9}

\newcommand{\nSpeKPre}{21}
\newcommand{\nSpeKLLM}{7}

\newcommand{\nKInterpChanPre}{30}
\newcommand{\nKInterpHiddenPre}{6}
\newcommand{\nKSpecOnlyHiddenPre}{6}

\newcommand{\nKInterpChanLLM}{34}
\newcommand{\nKInterpHiddenLLM}{6}
\newcommand{\nKSpecOnlyHiddenLLM}{1}

\newcommand{\nKDescPre}{24}
\newcommand{\nKSysPre}{25}
\newcommand{\nAuxAmbOnlyAll}{21}

\newcommand{\nVISInCollection}{57}

\newcommand{\nPreNoVIS}{62}
\newcommand{\nLLMNoVIS}{28}
\newcommand{\nKShownNoEdPreNoVIS}{5}
\newcommand{\nKShownNoEdLLMNoVIS}{7}
\newcommand{\nSelfRepSinceTwentyThree}{11}
\newcommand{\nPreSinceEighteen}{44}
\newcommand{\nKShownNoEdPreSinceEighteen}{5}
\newcommand{\nSelfRepBeforeTwentyThree}{13}

\newcommand{\nLLMInBrossier}{12}
\newcommand{\nKShownNoEdLLMScoped}{10}
\newcommand{\nBrossierPapers}{48}
\newcommand{\nSelfRepMeasPre}{7}

\newcommand{\nSelfRepMeasLLM}{2}

\newcommand{\nSelfRepMeasAll}{11}
\newcommand{\nSelfRepAnecAll}{13}

\newcommand{\nIndKSys}{10}
\newcommand{\nIndRPre}{27}
\newcommand{\nIndRLLM}{26}
\newcommand{\nSlotIndRPre}{22}
\newcommand{\nSerIndR}{18}
\newcommand{\nLinkIndRLLM}{4}
\newcommand{\nPreDescRecent}{2}
\newcommand{\nSelfRepStatedPre}{6}
\newcommand{\nIndSys}{56}
\newcommand{\nIndRSys}{53}
\newcommand{\nIndOnlyRSys}{41}
\newcommand{\nFusIndRLLM}{4}
\newcommand{\nKShownNoEdLLM}{12}
\newcommand{\nKShownNoEdPre}{5}

\newcommand{\nKShownNoEdDescLLM}{11}
\newcommand{\nKShownNoEdDescPre}{3}
\newcommand{\nProbEnPre}{4}

\newcommand{\nBenchQueryAlt}{2}

\teaser{%
\centering
\ifpdf\pdfinterwordspaceon\fi%
\resizebox{\textwidth}{!}{\input{figure1-artwork}}%
\ifpdf\pdfinterwordspaceoff\fi
\caption{An analyst asks whether two peaks in Line~B's daily energy use reflect higher output or more energy per unit.
Each channel supplies the part of the request it expresses most easily.
\textcolor{chEnactText}{Filtering and zooming~(Enact)} let the dashboard infer which line she is examining.
\textcolor{chIndicateText}{Brushing both peaks~(Indicate)} fixes what ``these'' refers to in her \textcolor{chDescribeText}{request to compare them with ``normal operation''~(Describe)}.
\textcolor{chDepictText}{A sketch~(Depict)} shows the overlay she wants, and \textcolor{chSpecifyText}{a menu~(Specify)} sets the measure to energy per unit produced.
Yet no channel settles which days count as normal (panel~3): per-unit use that looks high against the same weeks last cycle could be typical for days in the same operating mode.}
\label{fig:teaser}
}

\begin{document}
\raggedbottom
\maketitle
\begin{abstract}
Visual analytics has long tried to infer what analysts want. Large language models (LLMs) let a request mix words, selections, sketches, and structured input, yet it states only part of what an analysis needs, and the system infers the rest. A plausible result can conceal an \emph{interpretation gap} between what the analyst meant and what the system inferred, and she may adopt the result without seeing how her request was read. We make three contributions. First, a framework locates this gap with four questions about each request: what the analyst supplied through five channels; how the system interpreted it in context as a goal, referents, an operation, and constraints; what she can inspect and repair; and what reference checked the interpretation. Second, we use it to code \nSystems{} systems and studies (\nPre{} \emph{pre-LLM}, with rules or learned models; \nLLM{} LLM-based; \nEraNone{} human-interpreted) plus \nBench{} benchmarks and compare the two cohorts. A selection usually fixes only the referent (\nIndOnlyRSys{} of the \nIndSys{} systems that accept one), and most LLM-based ones combine evidence mainly in a prompt, leaving the LLM to carry it into the query. LLM-based systems show an interpreted constraint more often, and more often without a control to change it (\nKShownNoEdLLM{} of \nLLM{}, against \nKShownNoEdPre{} of \nPre{}). Only \nSelfRepMeasAll{} of \nSystems{} measure agreement with what the analyst says she meant, and none since 2023 asks before she sees the system's output. Third, we trace eight open issues to five challenges with tests of progress. LLM-based systems widen what can be asked more than what analysts can change or studies check, suggesting a shift of effort from specifying a request to verifying its reading.
\begin{keywords}
Visual analytics, analytical intent, multimodal interaction, natural-language interfaces, large language models, human--AI collaboration.
\end{keywords}

\ccsdesc[500]{Human-centered computing~Visual analytics}
\ccsdesc[300]{Human-centered computing~Natural language interfaces}
\printccsdesc
\end{abstract}

\section{Introduction}
\label{sec:intro}

Visual analytics (VA) combines computational analysis with human interpretation through interactive visual representations. A filter or a brush can hint at what the analyst is trying to find out, and a question can state it. If a system could recognize that purpose, it could recommend a relevant view, complete an underspecified request, or take over a routine step. Inferring the analyst's intent has thus been a VA research goal for two decades, under names such as task inference, analytic focus, guidance, and user modeling~\cite{zhou2021focus,yanez2025adaptive}.

The evidence that systems use to infer intent has broadened. Some systems infer interests or next actions from the marks analysts visit or the phrases they highlight while reading~\cite{endert2012semantic,monadjemi2021competing,ottley2019follow}. Natural-language interfaces let analysts state questions directly~\cite{gao2015datatone,setlur2016eviza,narechania2021nl4dv}, and multimodal interfaces combine speech or text with touch, pen, and selection~\cite{srinivasan2018orko,srinivasan2020inchorus}. Large language models (LLMs) now make it easier to combine these channels. A request can be a prompt together with a selection, a sketch, an image of the chart, and the history of the session~\cite{chen2025interchat,wen2026exploring,zheng2026intelligent}. The constructed example in \figref{fig:teaser} is such a request, about two peaks in a production line's energy use.

Combining channels can lower the effort of expressing intent. Analysts can say what is easy to say, point at what is hard to describe, and draw what is hard to name~\cite{oviatt1999myths}. This also shifts effort to the system, which must decide what each signal refers to, how the signals relate, and which context applies. These questions date from the first multimodal interfaces, which resolved ``that'' against a pointing gesture~\cite{bolt1980put}. LLMs answer them with new mechanisms, such as converting selections into prompt text. Like earlier systems that applied silent defaults, they can execute a fluent interpretation even when it diverges from what the analyst meant~\cite{luo2025nvbench,hong2023aithreads}. We call the distance between what the analyst means and what the system takes the analyst to mean the \emph{interpretation gap}. It can open at each step between four states of a request: what the analyst \emph{intends}, what her input \emph{expresses}, what the system \emph{interprets}, and what she \emph{adopts} after seeing the response. A final chart records only the response, not whether she adopted it. In \figref{fig:teaser}, the channels still leave one choice open (which days count as normal), and a system that fills it silently can return a plausible chart that answers a different question.

\begin{figure*}[t]
\centering
\resizebox{\textwidth}{!}{\providecommand{\dy}[1]{#1}%
\begingroup%
\newcommand{\ffont}[1]{\fontfamily{qhv}\fontseries{m}\fontshape{n}\fontsize{#1}{#1}\selectfont}%
\definecolor{fInk}{HTML}{252B30}%
\definecolor{fSpine}{HTML}{3B5360}%
\definecolor{fMuted}{HTML}{53626B}%
\definecolor{fRule}{HTML}{C6D0D4}%
\definecolor{fSoft}{HTML}{F2F5F6}%
\definecolor{fDays}{HTML}{DAE1E4}%
\newcommand{\fstage}[3]{%
  \fill[fSpine] (#1,8) circle[radius=5.6pt];
  \node[number,text=white] at (#1,8) {#2};
  \node[title] (stage#2) at (#1+9.2,8) {#3};}%
\newcommand{\fbrush}{%
  \begin{scope}[shift={(49,73)},x=0.97pt,y=1.50pt]
    \foreach \lo/\hi in {24/33,61/69}{
      \fill[chIndicate!22] (\lo,0) rectangle (\hi,12);
      \draw[chIndicate,line width=.45pt] (\lo,0) -- (\lo,12) (\hi,0) -- (\hi,12);}
    \draw[fRule,line width=.4pt] (0,0) -- (90,0);
    \draw[fInk,line width=.72pt,samples=181,domain=0:90,smooth]
      plot (\x,{5+.9*sin(deg(\x*.7))+.5*sin(deg(\x*2.3))
        +4.2*exp(-((\x-28.5)^2)/9)+3.4*exp(-((\x-65)^2)/8)});
  \end{scope}}%
\newcommand{\fdays}[2]{%
  \begin{scope}[shift={(367,#1)},x=7.25pt,y=1pt]
    \foreach \dayindex in {0,...,17}
      \fill[fDays] (\dayindex,0) rectangle ++(.81,4);
    \foreach \dayindex in {#2}
      \fill[fSpine] (\dayindex,0) rectangle ++(.81,4);
  \end{scope}}%
\begin{tikzpicture}[x=1pt,y=-1pt,text=fInk,font=\sffamily,
  every node/.style={inner sep=0pt,outer sep=0pt},line cap=round,line join=round,
  number/.style={font=\ffont{8.2}\bfseries},
  title/.style={anchor=west,font=\ffont{10.7}\bfseries},
  label/.style={anchor=west,font=\ffont{8.2}\bfseries,text=fMuted},
  body/.style={anchor=west,font=\ffont{8.5}},
  signal/.style={anchor=west,font=\ffont{8.7}\bfseries},
  forward/.style={-{Stealth[length=3.6pt,width=3.2pt]},draw=fSpine!75,line width=.75pt}]
\path[use as bounding box] (0,0) rectangle (506,167);
\fill[white] (0,0) rectangle (506,167);

\fstage{6}{1}{Analyst evidence}
\fstage{164}{2}{System interpretation}
\fstage{366}{3}{Inspection and repair}
\draw[forward] ($(stage1.east)+(6,0)$) -- (154,8);
\draw[forward] ($(stage2.east)+(6,0)$) -- (356,8);

\node[label] at (1,26) {Communicated in the request};
\node[signal,text=chDescribeText] at (1,41) {Describe};
\node[body] at (48,39) {\textquotedblleft Compare these with};
\node[body] at (48,49) {normal operation.\textquotedblright};
\node[signal,text=chIndicateText] at (1,65) {Indicate};
\fbrush
\node[signal,text=chDepictText] at (1,85) {Depict};
\begin{scope}[shift={(49,78.5)},draw=chDepictText]
  \draw[line width=.85pt] (0,9) .. controls (6,9) and (7,2) .. (11,2)
    .. controls (15,2) and (14,8) .. (18,8) .. controls (21,8) and (22,4) .. (25,4)
    .. controls (27,4) and (27,7) .. (30,7);
  \draw[dash pattern=on 1.5pt off 1.2pt,line width=.68pt]
    (0,10.5) .. controls (9,10.5) and (10,6.4) .. (15,7.3)
    .. controls (20,8.8) and (25,10.5) .. (30,9.3);
\end{scope}
\node[body] at (84,85) {Sketch an overlay};
\node[signal,text=chSpecifyText] at (1,102) {Specify};
\draw[fill=chSpecify!5,draw=chSpecify!70,line width=.55pt,rounded corners=1.7pt]
  (48,95) rectangle (139,109);
\node[body] at (53,102) {Energy per unit};
\draw[chSpecifyText,line width=.65pt] (129,101) -- (131,103) -- (133,101);
\draw[fRule,line width=.48pt] (1,115) -- (142,115);
\node[label] at (1,124) {Observed during analysis};
\node[signal,text=chEnactText] at (1,137) {Enact};
\node[body] at (48,137) {Filter and zoom on Line B};

\node[label] at (158,26) {Context};
\node[body,font=\ffont{8.1},text=fMuted] at (193,26)
  {Data $\cdot$ view $\cdot$ history $\cdot$ domain $\cdot$ user};
\draw[forward] (250,32) -- (250,41);
\fill[fSoft,rounded corners=2pt] (157,43) rectangle (345,140);
\foreach \y/\component/\role/\reading in {
    55/g/Task or goal/{Did per-unit use rise?},
    74/r/Referents/{Both peak intervals},
    93/o/Operation/{Overlay a baseline},
    113/k/Constraints/{Energy per unit produced}}{
  \node[font=\ffont{10.1},text=fSpine] at (166,\y) {$\component$};
  \node[body,font=\ffont{8.4}\bfseries] at (176,\y) {\role};
  \node[body] at (232,\y) {\reading};}
\foreach \y in {65,84,103}
  \draw[fRule,line width=.35pt] (163,\y) -- (339,\y);
\node[body,font=\ffont{8.5}\bfseries,text=fSpine] at (232,130)
  {Which days are \textquotedblleft normal\textquotedblright?};

\node[label] at (359,26) {If the baseline is shown};
\draw[draw=fRule,line width=.55pt,rounded corners=2pt] (359,36) rectangle (505,76);
\node[body] at (367,47) {Same weeks last cycle};
\fdays{62}{2,3,4,11,12,13}
\draw[forward] (432,78) -- (432,85);
\node[label] at (359,93) {If the rule is editable};
\draw[draw=fSpine!75,line width=.65pt,rounded corners=2pt] (359,103) rectangle (505,140);
\node[body] at (367,114) {Days in the same operating mode};
\fdays{129}{0,3,6,9,13,16}
\draw[forward] (358,130) -- (345.8,130);

\draw[fSpine!65,line width=.75pt] (.5,148) -- (505.5,148);
\draw[draw=fSpine,fill=white,line width=.8pt] (6,159) circle[radius=5.4pt];
\node[number,text=fSpine] at (6,159) {4};
\node[title,font=\ffont{10}\bfseries] at (15.2,159) {Evaluation};
\node[body,font=\ffont{8.7}] at (80,159) {What reference, if any, checks the interpretation?};
\draw[fRule,line width=.55pt] (281,153) -- (281,165);
\node[body,text=fMuted] at (290,159) {For example, ask the analyst which days she meant.};
\end{tikzpicture}%
\endgroup%
}
\caption{The framework applied to the energy-use request in \figref{fig:teaser}. Panels 1--4 are the four questions: what the analyst supplied (\q{1}); how the system interpreted it in context, as the task or goal $g$, referents $r$, operation $o$, and constraints $k$ of Eq.~\ref{eq:intent} (\q{2}); what the analyst can inspect and repair (\q{3}); and what reference checks the interpretation (\q{4}). Here the brush fixes $r$, but \emph{normal operation} leaves $k$ open. Dark cells mark the days each baseline rule selects. Showing the system's rule lets the analyst notice it; making it editable lets her replace it with days in the same operating mode while keeping both intervals and the per-unit measure.}
\label{fig:framework}
\end{figure*}
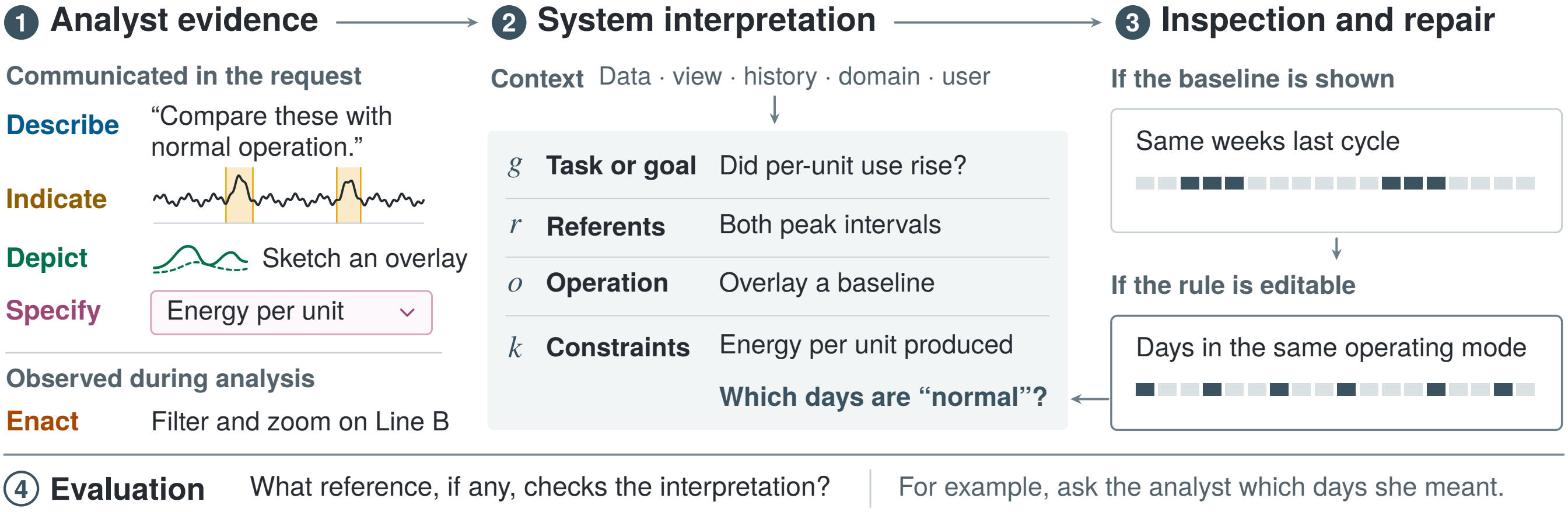

This report follows a request across that gap with four questions, numbered as in the panels of \figref{fig:framework}. \q{1}~What did the analyst supply, and through which channels? \q{2}~How did the system interpret it in context? \q{3}~Which parts of that interpretation can the analyst inspect and repair? \q{4}~Against what reference, such as the analyst's own account or annotators' labels, did a study check the interpretation? \secrefs{sec:enacted}{sec:multimodal} answer \q{1} and \q{2} channel by channel. \secref{sec:acting} takes up \q{3} across channels, and \secref{sec:evaluation} takes up \q{4}.

Related surveys organize the literature by pipeline stage, task, method, or input modality (\secref{sec:related-surveys}).
We instead follow the components of a single request (its goal, referents, operation, and constraints) from the channel that supplied them to what the analyst can inspect and how a study checked them. This lets us compare rule-based, learned, and LLM-based interpreters on the same codes. Of the \nSystems{} systems and studies in our corpus, \nPre{} use rule-based or non-LLM learned interpreters (the \emph{pre-LLM} cohort), \nLLM{} use an LLM in a fixed pipeline or as an agent (the \emph{LLM-based} cohort), and \nEraNone{} are human-interpreted studies. We make three contributions.
\begin{enumerate}[leftmargin=*,itemsep=1pt,topsep=2pt]
  \item A \textbf{framework of multimodal intent} (\figref{fig:framework}, \secref{sec:framework}) that follows a request across the gap, from evidence to interpretation, repair, and evaluation. Five channels carry the evidence: \Describe{} (language), \Indicate{} (pointing and selection), \Depict{} (sketches and examples), \Specify{} (structured input), and \Enact{} (behavior during exploration). An interpretation has a goal, referents (the data a request points to), an operation, and constraints (such as a baseline). We also record the site where a system combines evidence, what the analyst can inspect and repair, and the reference a study used (\secref{sec:eval-measures}).
  \item A \textbf{coded corpus} and \textbf{cohort comparison} of \nSystems{} systems and empirical studies, plus \nBench{} benchmarks (\secref{sec:method}, Appendix~\ref{app:matrix}). \secref{sec:synthesis} gathers where the two cohorts differ and where they do not.
  \item A focused \textbf{research agenda} of five challenges (\secref{sec:agenda}), traced to eight open issues identified at the end of \secrefs{sec:enacted}{sec:evaluation} and paired with tests of progress.
\end{enumerate}

Three findings stand out, and each marks a place where the interpretation gap can go unnoticed or uncorrected. First, \emph{a selection fixes the referent but seldom the comparison standard, and most LLM-based systems that accept one combine evidence mainly in a prompt}. A selection supplies the referent in \nIndRSys{} of the \nIndSys{} systems that accept one, nothing else in \nIndOnlyRSys{}, and a constraint in only \nIndKSys{} (\secref{sec:mm-components}). Where it supplies the referent, pre-LLM systems mostly bind evidence to slots of a predefined operation (\nSlotIndRPre{} of \nIndRPre{}), which can keep a brushed interval tied to its records but limits what can be asked. LLM-based ones mostly combine it in a prompt (\nSerIndR{} of \nIndRLLM{}; \secref{sec:mm-sites}), which admits new operations but leaves the LLM to restate it in the query; only \nLinkIndRLLM{} rely on an explicit link to a phrase or parameter. The split largely follows from the cohort definitions and describes each system's primary site, not the path of each selection.

Second, \emph{LLM-based systems more often show a constraint without a control}. A wrong constraint, such as the baseline behind ``normal,'' still yields a plausible chart, and far more works document defaults than clarifying questions (\nDfltAll{} against \nClarAll{}; \secref{sec:acting-repair}), so the analyst must catch it. We count a constraint as shown when the analyst can see the system's choice, and as editable when a control changes it directly. LLM-based systems show one more often (\nExpKLLM{} of \nLLM{}, against \nExpKPre{} of \nPre{} pre-LLM) but make one editable only somewhat more often (\nEdKLLM{} of \nLLM{}, against \nEdKPre{} of \nPre{}), so \nKShownNoEdLLM{} show one without a control, against \nKShownNoEdPre{} (\secref{sec:acting-repr}): display runs ahead of direct control. Third, \emph{few works check the interpretation against what the analyst meant}. Of the \nSystems{} systems and studies, \nNoMeasAll{} report no reference for the interpretation, and only \nSelfRepMeasAll{} measure agreement with the analyst's own account across requests or participants (\nSelfRepMeasLLM{} of them LLM-based). No own-account check since 2023, measured or not, asks before the analyst has seen the system's reading or result; the \nSelfRepStatedAll{} that asked analysts to state what they meant are all older (\secref{sec:evaluation}). In short, LLM-based systems widen what analysts can ask more than what they can change or what studies check: effort shifts from specifying a request to verifying its reading, where support lags.

\section{Background}
\label{sec:background}

We first examine how visualization research defines intent and how multimodal interfaces combine and ground signals. We then situate the report among related surveys and frameworks.

\subsection{What Visualization Research Means by Intent}
\label{sec:bg-intent}

``Intent'' is used in several senses in the visualization literature. They differ in what is inferred and in what counts as evidence.

\textbf{Intent as task.} Task taxonomies describe the purposes behind visualization use. Amar et al.\ list low-level analytic activities such as retrieving values and finding extremes~\cite{amar2005lowlevel}. Brehmer and Munzner separate \emph{why} a task is performed from \emph{how} it is carried out and \emph{what} it operates on~\cite{brehmer2013tasks}.

\textbf{Intent as interaction purpose.} Yi et al.\ categorize interactions by what users seek to do, such as \emph{select}, \emph{explore}, \emph{encode}, and \emph{filter}~\cite{yi2007interaction}. Dimara and Perin define interaction for visualization as an interplay that involves a data-related intent, at least one action, and a perceived reaction~\cite{dimara2020interaction}.

\textbf{Intent as interest, or as next action.} Behavioral models infer which data items or attributes matter to the analyst~\cite{zhou2021focus,monadjemi2021competing,endert2012semantic}, or predict the interaction the analyst will perform next~\cite{ottley2019follow}. Such predictions support prefetching~\cite{battle2016prefetching} and recommendation, but a prediction does not by itself identify the analyst's purpose.

\textbf{Intent as utterance meaning.} Natural-language interfaces interpret what an utterance asks for in the context of a visualization and a conversation~\cite{setlur2016eviza,hoque2018pragmatics}. Tory and Setlur argue that such systems should respond to what the analyst means, not literally to what was said~\cite{tory2019do}. NL2Vis systems, which translate language into visualizations, often encode the meaning as an executable specification~\cite{narechania2021nl4dv}.

\textbf{Intent as something formed during interaction.} Work on generative AI stresses that users must form intentions before a prompt can express them. Subramonyam et al.\ call this the \emph{gulf of envisioning}~\cite{subramonyam2024envisioning}. Sensemaking models and studies of exploratory analysis likewise describe goals that change as evidence accumulates~\cite{sacha2014knowledge,battle2019characterizing}. On this view, intent is not a fixed hidden variable; clarification can help form it.

These senses are compatible but not interchangeable. A model that predicts the next click, a parser that produces a correct chart specification, and a system that identifies the hypothesis being tested all ``understand intent,'' but at different levels and from different evidence. Our framework therefore makes the level of intent an explicit dimension (\secref{sec:fw-levels}). The last sense, intent that forms during interaction, is not a level but a matter of time. It reappears where a choice is open because the analyst has not yet made it (\secref{sec:acting-repair}) and where an evaluation must decide which version of her intent to score against (\secref{sec:eval-protocol}).

\subsection{Multimodal Interaction and Grounding}
\label{sec:bg-multimodal}
\begin{table*}[t]
\caption{Six surveys and one interface model frame this review (\secref{sec:related-surveys}). The middle column shows how each work organizes its field. The right column asks about one request, such as that in \figref{fig:teaser}, and gives the section that answers it. Counts refer to each work's own corpus.}
\label{tab:related-surveys}
\centering\footnotesize
\setlength{\tabcolsep}{5pt}
\renewcommand{\arraystretch}{1.03}
\begin{tabularx}{\textwidth}{@{}>{\raggedright\arraybackslash}p{0.218\textwidth}YY@{}}
\toprule
\textsf{\textbf{Prior work and corpus}} & \textsf{\textbf{Focus of the cited work}} & \textsf{\textbf{What this report asks}} \\
\midrule
\multicolumn{3}{@{}l}{\textit{Language interfaces and generative AI}} \\
\addlinespace[2pt]
\textbf{Shen et al.} (2023)~\cite{shen2023towards}\newline 57 papers &
Seven stages of language-based visualization, from interpreting a query to presenting a view. &
How does a brush tell the system which peaks ``these'' refers to?~(\secref{sec:mm-indicate}) \\
\addlinespace[1.5pt]
\textbf{Luong \& Nguyen} (2026)~\cite{luong2026}\newline 98 papers &
How systems translate text into charts and handle underspecified queries. &
Can the analyst see which baseline the system chose for ``normal operation''?~(\secref{sec:language-ambiguity}) \\
\addlinespace[1.5pt]
\textbf{Brossier et al.} (2026)~\cite{brossier2026}\newline 48 papers &
Six dimensions of LLM-enabled visualization, including task, interaction modality, and evaluation. &
How does the system combine a selection and a prompt, and what can the analyst edit?~(\secref{sec:mm-sites}) \\
\addlinespace[1.5pt]
\textbf{Shen et al.} (2026)~\cite{shen2026iai}\newline 66 interfaces &
A model of how interface actions augment prompts, with twelve recurring patterns. &
What evidence shows that the system understood the combined instruction?~(\secref{sec:eval-measures}) \\
\midrule
\multicolumn{3}{@{}l}{\textit{Interaction histories, guidance, and adaptation}} \\
\addlinespace[2pt]
\textbf{Xu et al.} (2020)~\cite{xu2020provenance}\newline 105 papers &
Why researchers analyze interaction histories, what they record, and how they analyze them. &
How can an earlier selection resolve a reference in a later question?~(\secref{sec:mm-context}) \\
\addlinespace[1.5pt]
\textbf{Ceneda et al.} (2019)~\cite{ceneda2019review}\newline 53 papers &
How systems guide analysts and how analysts steer systems through direct or indirect actions. &
What tells a system when to offer help and what to suggest?~(\secref{sec:acting-assist}) \\
\addlinespace[1.5pt]
\textbf{Yanez et al.} (2025)~\cite{yanez2025adaptive}\newline 91 papers &
How evidence such as gaze and self-reports informs a user model and guides adaptation. &
When does a choice made for one task carry over to a later request?~(\secref{sec:acting-persist}) \\
\bottomrule
\end{tabularx}
\end{table*}

Multimodal interfaces have combined channels since Bolt's ``Put-that-there,'' in which speech named an operation and pointing supplied its arguments~\cite{bolt1980put}. Oviatt's ``ten myths'' summarize the lessons~\cite{oviatt1999myths}. Users do not always combine modalities when they can, speech and pointing are often not simultaneous, and modalities mostly carry complementary rather than redundant content. In visualization, pen-and-touch studies and systems combining speech with direct manipulation show this division of labor~\cite{walny2012pen,srinivasan2018orko,srinivasan2020inchorus}.

Two frameworks from this literature give us vocabulary. The \emph{CARE properties} describe how modalities relate~\cite{coutaz1995care}. Modalities can be \emph{equivalent}, so that any of them can express the same thing. A modality can be \emph{assigned} to particular functions. Modalities can also be \emph{complementary}, each supplying part of an expression, or \emph{redundant}, each supplying the same information. Nigay and Coutaz describe the levels at which a system fuses modalities, from device events to complete commands and their results~\cite{nigay1993design}. We use the CARE properties to code how channels relate, and we extend the fusion levels to the integration \emph{sites} of current systems (\secref{sec:fw-integration}).

From the psychology of communication, we use Clark's three methods of communicating. People \emph{describe} with symbols such as words, \emph{indicate} by pointing at or placing objects, and \emph{depict} by producing something that resembles what is meant, such as a sketch~\cite{clark2016depicting}. We also use Clark and Brennan's notion of \emph{grounding}: participants work to establish that they have understood each other~\cite{clark1991grounding}. In VA, grounding means that analyst and system agree on what a request refers to and means before the result is trusted. Multimodal and language interfaces can narrow the gulf of execution by letting analysts express a goal more directly~\cite{hutchins1985direct}. Yet a gesture may identify exactly which bars the analyst means while leaving the intended comparison unresolved. That possibility motivates the interpretation gap (\secref{sec:intro}).

\subsection{Related Surveys and Frameworks}
\label{sec:related-surveys}

The surveys in \tabref{tab:related-surveys} organize their literature by axes such as pipeline stage, task, modality, or interaction history. The first group concerns language interfaces. Shen et al.\ organize these interfaces by pipeline stage and discuss how speech, pen, and touch can work together~\cite{shen2023towards}. Luong and Nguyen review work published from 2019 to early 2025 on translating text into visualizations. They identify underspecified queries and the integration of speech, text, and direct interaction as challenges~\cite{luong2026}.

Brossier et al.\ compare visualization tasks by interaction modality and distinguish user evaluation from system evaluation in LLM-enabled visualization~\cite{brossier2026}. Of our \nLLM{} LLM-based systems, \nLLMInBrossier{} appear among their \nBrossierPapers{} papers. For a system that takes both a prompt and a selection, we ask where the two are combined and which inferred choices the analyst can edit. Two systems in both corpora answer differently: InterChat links a selection to the phrase it grounds and lets the analyst edit either, whereas LEVA writes the selection into a prompt and documents no control on the reading it shows~\cite{chen2025interchat,zhao2025leva}. These questions also apply to earlier rule-based interfaces. Shen et al.'s model of \emph{interaction-augmented instruction} describes how interface actions augment prompts across generative AI applications~\cite{shen2026iai}.

Broader surveys cover natural-language interaction from an NLP perspective~\cite{voigt2022why} and AI for visualization~\cite{wu2022ai4vis,ye2024generative,ceccarini2026}. Other surveys start from interaction histories, guidance, or adaptation. Xu et al.\ examine how researchers encode and analyze interaction histories and identify user-intent modeling as an open problem~\cite{xu2020provenance}. Ceneda et al.\ consider how a system guides an analyst and how the analyst steers it, directly or through actions the system interprets~\cite{ceneda2019review}. Yanez et al.\ trace how a model of a person's traits, states, or analysis goals guides changes to a visualization~\cite{yanez2025adaptive}. We add a cross-channel account, before and after LLMs, of which parts of an interpretation analysts can inspect and repair and how studies checked them.

\section{Survey Method}
\label{sec:method}

\subsection{Scope and Inclusion Criteria}
\label{sec:method-scope}

We looked for a documented link from an analyst's input or behavior to a specific interpretation. Three criteria determined eligibility.

\begin{description}[leftmargin=0pt,itemsep=1pt,topsep=2pt,font=\normalfont\bfseries]
  \item[IC1 Visual analysis.] A person uses a visualization to explore or query data, or a benchmark models such a task. We identify the analyst and the data at issue.
  \item[IC2 Interpretation.] Something about the analyst's focus, question, intended operation, or constraints must be resolved from what the analyst says or does. Evidence from any one of the five channels in \secref{sec:fw-channels} can suffice.
  \item[IC3 Evidence.] The primary report documents the link between the signal and its interpretation in a system, technique, human-interpreted prototype, or empirical study. A benchmark must supply the input and a reference for testing a particular reading.
\end{description}

Two boundary cases show where the criteria draw the line. Behavior that the analyst never addressed to the system meets IC2 if the system interprets it: HeedVision qualifies because it maps collaborators' head directions to the regions they attend to~\cite{srinivasan2026heedvision}, whereas a system that only recorded and replayed those movements would not. A benchmark meets IC3 only if its reference tests a particular reading: nvBench~2.0 qualifies because its reference query steps distinguish valid readings of the same question~\cite{luo2025nvbench}, whereas one whose final chart or answer leaves the intended reading unspecified would not. A documented misinterpretation still satisfies IC3, because it links a signal to a reading.

\subsection{Corpus Construction}
\label{sec:method-corpus}

A first pass searched five themes: understanding analyst behavior (\emph{sensemaking}, \emph{analytical reasoning}, \emph{semantic interaction}, \emph{analytic provenance}, \emph{interaction history}); modeling user intent and context (\emph{user modeling}, \emph{intent inference}, \emph{task inference}, \emph{analytic focus}, \emph{context-aware modeling}); guidance and mixed-initiative VA (\emph{visual analytics guidance}, \emph{mixed-initiative interaction}, \emph{adaptive visualization}, \emph{recommendation}); natural-language and multimodal interfaces (\emph{natural language interfaces}, \emph{conversational visualization}, \emph{visualization intent}, \emph{multimodal interaction}); and LLM-enabled and agentic VA (\emph{large language models}, \emph{generative AI}, \emph{agentic visual analytics}, \emph{human--AI collaboration}). It drew on IEEE VIS, IEEE TVCG, IEEE VAST, \mbox{EuroVis}, Computer Graphics Forum, PacificVis, CHI, UIST, and IUI, plus preprints and work beyond visualization. Papers known to the authors brought the seed to \nSeed{}.

A second pass searched broadly with mixed approaches, adding \nSearchAdded{} more: web and Crossref searches by title and keyword (\emph{analytic intent}, \emph{interaction logs}, \emph{gaze}, \emph{speech}, \emph{touch}, \emph{pen}, \emph{sketch}, \emph{ambiguity}, \emph{clarification}, and multi-turn text-to-visualization benchmarks); selected references from surveys of natural-language interfaces~\cite{shen2023towards} and LLM-enabled visualization~\cite{brossier2026}; and \the\numexpr\nVISInCollection-1\relax{} of the \nVISProgramScreened{} entries in the Full Papers and TVCG Papers tracks of \href{https://ieeevis.org/year/2026/program/content/}{IEEE VIS 2026}, all \nVISProgramScreened{} of which we screened (a \nVISInCollection{}th was already in the seed). Adding \nSurveyAdded{} surveys and conceptual papers as background gave \nScreened{} distinct publications. Of these, \nEarlierBackground{} supplied background or had been ruled out, leaving \nCandidates{} candidates to assess. The LLMs named in \secref{sec:method-coding} helped screen records and locate passages relevant to IC1--IC3. We applied the same criteria across venues and revisited primary reports for ambiguous decisions. The authors verified all ten borderline decisions: three works were included, six excluded, and one kept as background. We recorded a reason for each of the \nScreenExcluded{} exclusions. Of the \nCoded{} retained, \nSystems{} report systems or empirical studies and \nBench{} provide benchmarks.

\subsection{Coding}
\label{sec:method-coding}

For each system or study, we used the four questions in \figref{fig:framework} to code what the analyst supplied (\q{1}), how the system interpreted it (\q{2}), what the analyst could inspect or repair (\q{3}), and how the study checked the interpretation (\q{4}). A positive code required evidence in the publication. We recorded the source version and supporting pages for each judgment and cited the published version where available.
Once the coding scheme was fixed, two LLMs (GPT~Astra~6.2 and Claude~Opus~5.5) coded each publication against it and cross-validated each other's output. We then checked every code against the source using a searchable companion, reading uncertain and boundary codes most closely; in \tabref{tab:representative}, for example, we rechecked all 640 cells and corrected only 4. We retain the screening ledger, codebook, coding records with page evidence, and the companion, and will release them with the published report. The framework follows one request, but the codes describe a publication and can draw on several of its use cases: one may show how the analyst supplied a constraint and another how the system showed a default. A row of codes thus records what a system documents, not one request traced through all four questions. We coded the interpreter's mechanism class separately (\secref{sec:method-overview}).
 For each benchmark, we recorded the inputs and current view, the intent level and source of the reference, whether one request had several accepted readings, and whether the evidence spanned multiple utterances or actions.

\textbf{Limitations.} IC3 favors well-documented systems, and the codes record only what each publication documents, so counts of components with no documented display are upper bounds on what systems hide. A count of constraints shown without a control can err either way: an undocumented control inflates it, and an undocumented display deflates it. IC3 also excludes generators that document no resolution step, most of them LLM-based, so the corpus may overstate how often LLM-based systems show their interpretation. Coverage of cognitive user modeling, multimodal NLP, and domain applications is partial. Cohort contrasts describe the corpus, not effects of the interpreter. Cohorts are defined by mechanism, not date: \the\numexpr\nLLMPubTwentyFour+\nLLMPubTwentyFive+\nLLMPubTwentySix\relax{} of the \nLLM{} LLM-based and \nPreRecent{} of the \nPre{} pre-LLM systems appeared from 2024 to 2026, and only \nPreDescRecent{} of those pre-LLM systems accept language, so the corpus cannot separate the interpreter from the period and the channel. Our seed collection emphasized behavioral inference, which may raise the pre-LLM \Enact{} share (\secref{sec:enacted-llm}). Our second finding (\nKShownNoEdLLM{} of \nLLM{} LLM-based against \nKShownNoEdPre{} of \nPre{} pre-LLM show a constraint without a control) narrows but holds without the IEEE VIS 2026 papers (\nKShownNoEdLLMNoVIS{} of \nLLMNoVIS{} against \nKShownNoEdPreNoVIS{} of \nPreNoVIS{}), against pre-LLM systems since 2018 (\nKShownNoEdPreSinceEighteen{} of \nPreSinceEighteen{}), and if a follow-up scoped to one step (\secref{sec:fw-response}) counts as a control (\nKShownNoEdLLMScoped{} of \nLLM{}).

\section{A Framework for Multimodal Intent}
\label{sec:framework}

\figref{fig:framework} follows the energy-use request through the four questions of \secref{sec:intro}. Each question's vocabulary locates part of the interpretation gap. Channels say what evidence the analyst expressed (\q{1}, \secref{sec:fw-channels}); levels and components, which part of a reading can be wrong (\secref{sec:fw-levels}); context and integration sites, what the system adds and whether evidence stays related (\q{2}, \secrefs{sec:fw-context}{sec:fw-integration}); shown and editable components, whether she can notice and fix a misreading (\q{3}, \secref{sec:fw-response}); and evaluation references, whether a study checked the reading (\q{4}, \secref{sec:eval-measures}). \secref{sec:method-overview} defines the two cohorts.

\subsection{Levels of Intent}
\label{sec:fw-levels}
\begin{table*}[t]
\caption{Five channels of intent. Each channel settles part of a request and leaves another part open (last column). The first four are \emph{communicative} and carry inputs directed to the system. Enact draws on \emph{enacted} behavior during exploration. Counts cover all \nSystems{} systems and studies, and each work can contribute to several channel counts; \figref{fig:corpus} restricts them to systems with a computational interpreter. \secref{sec:mm-components} compares the sources of intent components across the \the\numexpr\nPre+\nLLM\relax{} systems with an interpreter.}
\label{tab:channels}
\centering\footnotesize
\setlength{\tabcolsep}{5pt}
\renewcommand{\arraystretch}{1.12}
\begin{tabularx}{\textwidth}{@{}>{\raggedright\arraybackslash}p{0.135\textwidth}>{\raggedright\arraybackslash}p{0.30\textwidth}YY@{}}
\toprule
\textsf{\textbf{Channel (works)}} & \textsf{\textbf{One input from the corpus}} & \textsf{\textbf{What that input conveys}} & \textsf{\textbf{What it leaves open}} \\
\midrule
\Describe{} (\nDescAll{}) & \textbf{Eviza}~\cite{setlur2016eviza} (\secref{sec:language-ambiguity})\newline Ask for large earthquakes in California. & The request names the region and asks for a filter on earthquake size. & What minimum magnitude counts as large? \\
\addlinespace[4pt]
\Indicate{} (\nIndAll{}) & \textbf{Orko}~\cite{srinivasan2018orko} (\secref{sec:mm-indicate})\newline Touch nodes for a follow-up request. & The selection identifies the exact nodes the request concerns. & What should the system do with those nodes? \\
\addlinespace[4pt]
\Depict{} (\nDepAll{}) & \textbf{Qetch}~\cite{mannino2018qetch} (\secref{sec:mm-depict})\newline Sketch a head-and-shoulders pattern. & The sequence of peaks gives the matcher a shape to look for. & Must a match also have the same amplitude? \\
\addlinespace[4pt]
\Specify{} (\nSpeAll{}) & \textbf{Voyager~2}~\cite{wongsuphasawat2017voyager2} (\secref{sec:acting-assist})\newline Add a field to the wildcard shelf. & The chart must include the chosen field. & Which visual encoding should represent that field? \\
\midrule
\Enact{} (\nEnAll{}) & \textbf{Follow the Clicks}~\cite{ottley2019follow} (\secref{sec:enacted-interest})\newline Click locations while exploring a crime map. & The model estimates where the analyst will click next. & What analytical goal motivated those clicks? \\
\bottomrule
\end{tabularx}
\end{table*}

The level of intent determines what a system claims to recover.
\begin{itemize}[leftmargin=*,itemsep=1pt,topsep=2pt]
  \item \textbf{Interest.} The data that matter to the analyst now, such as two intervals with peaks in energy use.
  \item \textbf{Operation.} The view operation that is wanted, such as filtering or overlaying a baseline~\cite{yi2007interaction}.
  \item \textbf{Task.} The type of analysis the operation serves, such as comparing two periods or finding an anomaly~\cite{amar2005lowlevel,brehmer2013tasks}.
  \item \textbf{Goal.} The analyst's question behind the tasks, specific to her problem, such as whether per-unit use rose.

\end{itemize}
We code the task level only when a step recognizes the task apart from the operation, such as task labels, a task classifier, or named subtasks; a prompt that turns a question directly into code does not count. We code the goal level when a step takes, infers, or proposes the question the analysis serves. The two are relative: when an agent decomposes a goal into tasks, each task is the goal of the steps below it~\cite{zhao2025lightva}, so Eq.~\ref{eq:intent} merges them in one component. Task codes appear in both cohorts (\nTaskPre{} of \nPre{} and \nTaskLLM{} of \nLLM{}), goal codes only in LLM-based ones (\nGoalLLM{}). Of these, \nGoalStatedLLM{} take a goal the analyst stated rather than infer one. They show what the interface lets her express, not what a system can infer. In \nGoalNoTaskLLM{}, no task is recognized between goal and operations.

At a given step, a candidate interpretation can be decomposed as
\begin{equation}
 I_t = (g_t,\, r_t,\, o_t,\, k_t),
 \label{eq:intent}
\end{equation}
where $g_t$ is the purpose, a task or goal, $r_t$ the referenced data items or attributes, $o_t$ the requested operation, and $k_t$ the constraints that make the request precise, such as a baseline, a threshold, a normalization, or a tolerance. Here $r_t$, $o_t$, and $g_t$ correspond to the interest, operation, and task or goal levels, and constraints can qualify any level. Each component may be known, unknown, or open to alternatives, and it can be open because the analyst left it unsaid, has not decided, or expects the system to choose (\secref{sec:acting-repair}). In \figref{fig:framework}, the analyst wants to know whether Line~B used more energy per unit during the peaks ($g_t$, a goal served by comparing them with normal operation). The brush identifies the two intervals ($r_t$). She sketches the desired overlay ($o_t$). From a menu, she sets the measure to energy per unit produced ($k_t$). The initial request leaves the choice of baseline days open. The first three components follow Brehmer and Munzner's \emph{why}, \emph{what}, and \emph{how}~\cite{brehmer2013tasks}, and the levels roughly match Gotz and Zhou's action, sub-task, and task tiers~\cite{gotz2009characterizing}.

\subsection{Five Channels of Intent}
\label{sec:fw-channels}

A \emph{channel} is a route by which evidence about intent reaches the system, a communicative function rather than a device: speech can Describe, and a pen can Indicate or Depict. Four \emph{communicative} channels carry signals an analyst directs to the system. Three follow Clark's distinction among describing, indicating, and depicting~\cite{clark2016depicting}, and the fourth uses structured input. The fifth channel draws on \emph{enacted} behavior during exploration. \tabref{tab:channels} gives one corpus input per channel, what it conveys, and what it leaves open. Each channel is strong at one part of a request and weak at another, one reason systems combine them.

\textbf{\Describe{}} conveys intent in natural language, typed or spoken. Language expresses operations, tasks, goals, and abstract constraints (``normalized by output'') at low cost. It is weak at reference: names may not match fields, ``these'' needs an antecedent, and vague terms such as ``high'' or ``normal'' need a standard.

\textbf{\Indicate{}} conveys intent by pointing at or selecting things: clicking marks, brushing a range, or attaching a selected chart element to a prompt. Indication identifies referents precisely when the selection is bound to data. It does not say why they were selected, or whether they are the whole target or a sample of it.

\textbf{\Depict{}} conveys intent by resemblance. An analyst can sketch a pattern, demonstrate a desired encoding by moving marks~\cite{saket2017visualization}, or supply an example image.
A freehand sketch can leave open which differences in level, scale, timing, or noise matter for a match.

\textbf{\Specify{}} conveys intent through structured input addressed to the interpreter: encoding shelves, partial specifications, forms that parameterize a request, or a query language. Specification is exact but requires the analyst to know the interface's vocabulary. Shelves and forms are symbolic, a kind of describing in Clark's terms; we separate them because their vocabulary restricts which bindings the analyst can express. A partial specification can still leave an operation or parameter open. Ordinary operation of the visualization is not \Specify{}, nor is editing a representation the system shows, which we code as repair (\secref{sec:fw-response}).

\textbf{\Enact{}} conveys intent implicitly, through behavior performed to do the analysis: navigation, filtering, hovering, layout manipulation, dwell, and gaze. It is the evidence behind provenance-based inference, semantic interaction, and proactive assistance~\cite{endert2012semantic,ottley2019follow,zhao2026proactiveva}. Its weakness is the reverse of language's: behavior is plentiful but says little about purpose, and it is shaped by what the interface affords.

The same physical action can belong to different channels, so the boundaries need rules. A brush attached to a request (``compare \emph{these}'') is \Indicate{}; the same brush, logged and later used to infer focus, is \Enact{}. Gaze is \Enact{} when read as attention and \Indicate{} when used deliberately as a pointer. A record of earlier interactions is \Enact{} when the system infers intent from the behavior itself, and history context when consulted only to resolve the current request, such as what ``it'' refers to.

\subsection{Context}
\label{sec:fw-context}
\begin{table*}[t]
\caption{Where systems combine evidence to interpret intent, and what the analyst can then check. Each system counts once, at its primary site. \emph{Shown} counts systems that show an interpreted component beyond the final output, and \emph{Editable} those that let the analyst edit one.}
\label{tab:sites}
\centering\footnotesize
\setlength{\tabcolsep}{4pt}
\renewcommand{\arraystretch}{1.1}
\begin{tabularx}{\textwidth}{@{}>{\raggedright\arraybackslash}p{0.235\textwidth}Yrrrr@{}}
\toprule
 & & \multicolumn{2}{c}{\textsf{\textbf{Systems by cohort}}} & \multicolumn{2}{c@{}}{\textsf{\textbf{Access within site}}} \\
\cmidrule(lr){3-4}\cmidrule(l){5-6}
\textsf{\textbf{Integration site}} & \textsf{\textbf{What the analyst sees or can change in one system}} & \textsf{\textbf{Pre-LLM}} & \textsf{\textbf{LLM-based}} & \textsf{\textbf{Shown}} & \textsf{\textbf{Editable}} \\
\midrule
\textbf{Slot binding (B)}\newline Inputs fill the arguments of a predefined operation.
 & \textbf{Orko}~\cite{srinivasan2018orko} (\secref{sec:mm-indicate})\newline A tooltip lists players matching a name. Choosing one changes the query target.
 & \nSiteBPre{} & \nSiteBLLM{} & \nSiteBShown{}/\nSiteBAll{} & \nSiteBEd{}/\nSiteBAll{} \\
\addlinespace[3pt]
\textbf{Representation linking (L)}\newline An explicit link ties part of a request to data or parameters.
 & \textbf{InterChat}~\cite{chen2025interchat} (\secref{sec:mm-sites})\newline Hovering over a selection record highlights its linked phrase. The generated code is editable.
 & \nSiteLPre{} & \nSiteLLLM{} & \nSiteLShown{}/\nSiteLAll{} & \nSiteLEd{}/\nSiteLAll{} \\
\addlinespace[3pt]
\textbf{Serialization (S)}\newline Evidence such as selections or view state is written into a model prompt.
 & \textbf{ProactiveVA}~\cite{zhao2026proactiveva} (\secref{sec:enacted-llm})\newline The analyst accepts the agent's offer to take over, then sees and can adjust the negative profit-ratio filter it applies.
 & \nSiteSPre{} & \nSiteSLLM{} & \nSiteSShown{}/\nSiteSAll{} & \nSiteSEd{}/\nSiteSAll{} \\
\addlinespace[3pt]
\textbf{Native fusion (F)}\newline One model interprets inputs jointly, such as a canvas image and text, or an action sequence.
 & \textbf{VisPilot}~\cite{wen2026exploring} (\secref{sec:mm-depict})\newline Analysts cross out an axis label and write a new concept. The regenerated title shows the mapped field.
 & \nSiteFPre{} & \nSiteFLLM{} & \nSiteFShown{}/\nSiteFAll{} & \nSiteFEd{}/\nSiteFAll{} \\
\addlinespace[3pt]
\textbf{Model update (M)}\newline Actions update model weights or a distribution over hypotheses.
 & \textbf{ForceSPIRE}~\cite{endert2012semantic} (\secref{sec:enacted-interest})\newline Highlighting text changes the layout. The analyst sees the effect; the updated entity weights appear only in a separate viewer~\cite{endert2012sensemaking}.
 & \nSiteMPre{} & \nSiteMLLM{} & \nSiteMShown{}/\nSiteMAll{} & \nSiteMEd{}/\nSiteMAll{} \\
\bottomrule
\end{tabularx}
\end{table*}

Channels are interpreted against context, evidence that is not part of the current request but constrains what it can mean. We code five sources. \textbf{Data} context includes values, schema, and statistics. \textbf{View} context is the state of the visualization, available as \emph{structure} (a specification, filters, selections, or mark-to-data mappings) or as an \emph{image} given to a vision model. A structured selection can carry record identifiers. A screenshot leaves the interpreter to recover the corresponding data. The structure code records the form of the view state, not how much of it the interpreter reads. \textbf{History} context includes earlier \emph{dialogue} turns and earlier \emph{interactions}. \textbf{Domain} context includes knowledge and documents that define terms such as ``normal operation.'' \textbf{User} context describes the individual, such as a learner's role or an analyst's preferences.

An image the analyst draws (Qetch) is \Depict{} evidence; a view an agent inspects (ParaView-MCP) is context~\cite{mannino2018qetch,liu2025paraview}.

\textbf{Scope of reuse.} We record whether an interpretation is used in one \emph{turn}, across steps in an \emph{episode}, or \emph{across sessions or users}. The last category includes preferences learned from other users.

\textbf{Context is not intent.} History context records what the analyst did, not why. Provenance can show that she revisited the two peaks, but not whether she was interested, confused, or forming a new hypothesis. ForceSPIRE, for one, disclaims recovering the intuition behind a highlight~\cite{endert2012semantic}. We therefore code a saved history as context, and as \Enact{} only when the paper documents an inference from it. A model-written session summary is not context but an interpretation. Fed back as memory, it can turn the system's earlier guess, such as a same-weeks baseline she never adopted, into apparent evidence of her intent (\secref{sec:acting-repair}).

\subsection{Integration: How Channels Relate and Where They Meet}
\label{sec:fw-integration}

\textbf{How channels relate.} We apply the CARE properties of equivalence, assignment, complementarity, and redundancy (\secref{sec:bg-multimodal}) to communicative channels~\cite{coutaz1995care}. Of the \nCommMulAll{} works with two or more communicative channels, \nCompAll{} combine them complementarily, \nEquiAll{} offer equivalent channels for some operations, \nAssignAll{} assign operations to particular channels, and none use redundancy. We record the combination of enacted and communicative evidence separately. These codes record what a system supports, not how often analysts combine channels in one request (\secref{sec:mm-indicate}).

\textbf{Where evidence meets.} Building on the fusion levels of Nigay and Coutaz~\cite{nigay1993design}, we call the step where a system combines evidence its \emph{integration site}.
The site changes what the analyst must later check. Consider a request that refers to a selected mark. A parser can use the selection to fill a target slot (\emph{slot binding}), as in unification-based multimodal integration~\cite{johnston1997unification}. An explicit link can tie the selection to a particular phrase (\emph{representation linking}). A prompt can present the selection and the request together and leave their relationship for the model to infer (\emph{serialization}). A prompt can still state the selection exactly, as identifiers or a predicate. What differs is whether its link to the operation is enforced outside the model or left for the model to restate in its query. \tabref{tab:sites} adds native fusion and model update. The \nEraNone{} studies without a computational interpreter have no site.

Sites are not mutually exclusive, so we assign each system one primary site. In InterChat, a vision model describes a freehand drawing. The system then links that description to a phrase in the request~\cite{chen2025interchat}. We code representation linking because this step joins the two channels. We judge the site from the input side: a selection or concept bound to a phrase or parameter before generation is linking; a request that reaches the model only as prompt text is serialization, even if the output is editable.

\def\fIIITotal{115}%
\def\fIIIPre{69}%
\def\fIIILLM{46}%
\def\fIIIComboTotal{20}%
\def\fIIIDescribeOnlyLLM{13}%
\def\fIIIEnactOnlyPre{15}%
\def\fIIIEnactOnlyLLM{1}%
\def\fIIIScale{1.227273}%
\def\fIIIHeaders{%
  \fIIIClass{0}{Rule-based}{48}%
  \fIIIClass{1}{Learned}{21}%
  \fIIIClass{2}{Fixed LLM}{34}%
  \fIIIClass{3}{Agentic}{12}%
}%
\def\fIIICells{%
  \fIIICell{0}{0}{24}{50.0000}{black!90}%
  \fIIICell{0}{1}{7}{33.3333}{black!90}%
  \fIIICell{0}{2}{33}{97.0588}{white}%
  \fIIICell{0}{3}{11}{91.6667}{white}%
  \fIIICell{1}{0}{25}{52.0833}{black!90}%
  \fIIICell{1}{1}{4}{19.0476}{black!90}%
  \fIIICell{1}{2}{20}{58.8235}{black!90}%
  \fIIICell{1}{3}{7}{58.3333}{black!90}%
  \fIIICell{2}{0}{9}{18.7500}{black!90}%
  \fIIICell{2}{1}{6}{28.5714}{black!90}%
  \fIIICell{2}{2}{11}{32.3529}{black!90}%
  \fIIICell{2}{3}{1}{8.3333}{black!90}%
  \fIIICell{3}{0}{21}{43.7500}{black!90}%
  \fIIICell{3}{1}{4}{19.0476}{black!90}%
  \fIIICell{3}{2}{11}{32.3529}{black!90}%
  \fIIICell{3}{3}{1}{8.3333}{black!90}%
  \fIIICell{4}{0}{17}{35.4167}{black!90}%
  \fIIICell{4}{1}{8}{38.0952}{black!90}%
  \fIIICell{4}{2}{4}{11.7647}{black!90}%
  \fIIICell{4}{3}{1}{8.3333}{black!90}%
}%
\def\fIIICombinations{%
  \fIIIColumn{0}{9}{13}{\fIIIDot{0}{chDescribeText}}%
  \fIIIColumn{1}{15}{1}{\fIIIDot{4}{chEnactText}}%
  \fIIIColumn{2}{6}{9}{\fIIIJoin{0}{1}\fIIIDot{0}{chDescribeText}\fIIIDot{1}{chIndicateText}}%
  \fIIIColumn{3}{5}{7}{\fIIIJoin{0}{3}\fIIIDot{0}{chDescribeText}\fIIIDot{1}{chIndicateText}\fIIIDot{3}{chSpecifyText}}%
  \fIIIColumn{4}{1}{5}{\fIIIJoin{0}{2}\fIIIDot{0}{chDescribeText}\fIIIDot{1}{chIndicateText}\fIIIDot{2}{chDepictText}}%
  \fIIIColumn{5}{4}{2}{\fIIIJoin{0}{4}\fIIIDot{0}{chDescribeText}\fIIIDot{1}{chIndicateText}\fIIIDot{4}{chEnactText}}%
  \fIIIColumn{6}{4}{1}{\fIIIDot{2}{chDepictText}}%
  \fIIIColumn{7}{5}{0}{\fIIIJoin{1}{3}\fIIIDot{1}{chIndicateText}\fIIIDot{3}{chSpecifyText}}%
  \fIIIColumn{8}{2}{2}{\fIIIJoin{0}{4}\fIIIDot{0}{chDescribeText}\fIIIDot{4}{chEnactText}}%
  \fIIIColumn{9}{0}{4}{\fIIIJoin{0}{3}\fIIIDot{0}{chDescribeText}\fIIIDot{1}{chIndicateText}\fIIIDot{2}{chDepictText}\fIIIDot{3}{chSpecifyText}}%
  \fIIIColumn{10}{4}{0}{\fIIIJoin{1}{3}\fIIIDot{1}{chIndicateText}\fIIIDot{2}{chDepictText}\fIIIDot{3}{chSpecifyText}}%
  \fIIIColumn{11}{3}{0}{\fIIIJoin{2}{3}\fIIIDot{2}{chDepictText}\fIIIDot{3}{chSpecifyText}}%
  \fIIIColumn{12}{3}{0}{\fIIIJoin{3}{4}\fIIIDot{3}{chSpecifyText}\fIIIDot{4}{chEnactText}}%
  \fIIIColumn{13}{1}{1}{\fIIIJoin{0}{3}\fIIIDot{0}{chDescribeText}\fIIIDot{2}{chDepictText}\fIIIDot{3}{chSpecifyText}}%
  \fIIIColumn{14}{2}{0}{\fIIIJoin{0}{3}\fIIIDot{0}{chDescribeText}\fIIIDot{3}{chSpecifyText}}%
  \fIIIColumn{15}{2}{0}{\fIIIJoin{1}{2}\fIIIDot{1}{chIndicateText}\fIIIDot{2}{chDepictText}}%
  \fIIIColumn{16}{0}{1}{\fIIIJoin{0}{2}\fIIIDot{0}{chDescribeText}\fIIIDot{2}{chDepictText}}%
  \fIIIColumn{17}{1}{0}{\fIIIJoin{0}{4}\fIIIDot{0}{chDescribeText}\fIIIDot{1}{chIndicateText}\fIIIDot{3}{chSpecifyText}\fIIIDot{4}{chEnactText}}%
  \fIIIColumn{18}{1}{0}{\fIIIDot{1}{chIndicateText}}%
  \fIIIColumn{19}{1}{0}{\fIIIDot{3}{chSpecifyText}}%
}%

\begin{table*}[!tp]
\begingroup
\renewcommand{\sfdefault}{qhv}
\centering\fontsize{7.1}{8.6}\selectfont
\setlength{\tabcolsep}{0pt}\renewcommand{\arraystretch}{1.06}
\caption{Rows follow the section that uses each work as a worked example; columns map onto \q{1}--\q{4} (\figref{fig:framework}). The 16 rows cover all five integration sites, five evaluation references, and seven constraint sources. Each name links to that example. A filled dot (\yes) marks a documented feature and a pale dot (\no) marks missing evidence. Era gives the mechanism class: \matrixerakey{}. An open square (\textcolor{black!60}{$\square$}) means no computational interpreter. Appendix~\ref{app:matrix} lists all \nSystems{} works (\tabref{tab:matrix}).}
\label{tab:representative}
\begin{tabular}{@{}>{\raggedright\arraybackslash}p{120pt}@{\hspace{2pt}}>{\raggedleft\arraybackslash}p{14pt}@{\hspace{3pt}}>{\centering\arraybackslash}p{11pt}@{\hspace{2.5pt}}>{\centering\arraybackslash}p{6.9pt}@{}>{\centering\arraybackslash}p{6.9pt}@{}>{\centering\arraybackslash}p{6.9pt}@{}>{\centering\arraybackslash}p{6.9pt}@{}>{\centering\arraybackslash}p{6.9pt}@{}>{\centering\arraybackslash}p{6.9pt}@{\hspace{6pt}}>{\centering\arraybackslash}p{6.9pt}@{}>{\centering\arraybackslash}p{6.9pt}@{}>{\centering\arraybackslash}p{6.9pt}@{}>{\centering\arraybackslash}p{6.9pt}@{}>{\centering\arraybackslash}p{6.9pt}@{}>{\centering\arraybackslash}p{6.9pt}@{}>{\centering\arraybackslash}p{6.9pt}@{\hspace{6pt}}>{\centering\arraybackslash}p{6.9pt}@{}>{\centering\arraybackslash}p{6.9pt}@{}>{\centering\arraybackslash}p{6.9pt}@{}>{\centering\arraybackslash}p{6.9pt}@{\hspace{6pt}}>{\centering\arraybackslash}p{6.9pt}@{}>{\centering\arraybackslash}p{6.9pt}@{}>{\centering\arraybackslash}p{6.9pt}@{}>{\centering\arraybackslash}p{6.9pt}@{}>{\centering\arraybackslash}p{6.9pt}@{\hspace{6pt}}>{\centering\arraybackslash}p{6.9pt}@{}>{\centering\arraybackslash}p{6.9pt}@{}>{\centering\arraybackslash}p{6.9pt}@{}>{\centering\arraybackslash}p{6.9pt}@{\hspace{6pt}}>{\centering\arraybackslash}p{6.9pt}@{}>{\centering\arraybackslash}p{6.9pt}@{}>{\centering\arraybackslash}p{6.9pt}@{}>{\centering\arraybackslash}p{6.9pt}@{}>{\centering\arraybackslash}p{6.9pt}@{\hspace{6pt}}>{\centering\arraybackslash}p{6.9pt}@{\hspace{6pt}}>{\centering\arraybackslash}p{10pt}@{\hspace{3pt}}>{\centering\arraybackslash}p{19.5pt}@{\hspace{3pt}}>{\centering\arraybackslash}p{15pt}@{\hspace{3pt}}>{\centering\arraybackslash}p{14pt}@{\hspace{1pt}}>{\centering\arraybackslash}p{20pt}@{}}
\toprule
& & & \multicolumn{6}{c}{\makebox[0pt][c]{\textbf{Channel}}} & \multicolumn{7}{c}{\makebox[0pt][c]{\textbf{Context}}} & \multicolumn{4}{c}{\makebox[0pt][c]{\textbf{Level}}} & \multicolumn{5}{c}{\makebox[0pt][c]{\textbf{Integration}}} & \multicolumn{4}{c}{\makebox[0pt][c]{\textbf{Ambiguity}}} & \multicolumn{5}{c}{\makebox[0pt][c]{\textbf{Response}}} & \makebox[0pt][c]{\textbf{Ev.}} & \makebox[0pt][c]{\textbf{Site}} & \makebox[0pt][c]{\textbf{Meas.}} & \multicolumn{2}{c}{\textbf{Rep.}} & \textbf{$k$} \\
\cmidrule(lr){4-9}\cmidrule(lr){10-16}\cmidrule(lr){17-20}\cmidrule(lr){21-25}\cmidrule(lr){26-29}\cmidrule(lr){30-34}\cmidrule(lr){38-39}\cmidrule(lr){40-40}
Work & Year & Era & \rotatebox{90}{Tx} & \rotatebox{90}{Sp} & \rotatebox{90}{In} & \rotatebox{90}{De} & \rotatebox{90}{Sf} & \rotatebox{90}{En} & \rotatebox{90}{Da} & \rotatebox{90}{Vs} & \rotatebox{90}{Vi} & \rotatebox{90}{Hd} & \rotatebox{90}{Hi} & \rotatebox{90}{Do} & \rotatebox{90}{Us} & I & O & T & G & \rotatebox{90}{Eq} & \rotatebox{90}{As} & \rotatebox{90}{Co} & \rotatebox{90}{Re} & \rotatebox{90}{IE} & \rotatebox{90}{Df} & \rotatebox{90}{Al} & \rotatebox{90}{Cl} & \rotatebox{90}{Pr} & \rotatebox{90}{Ex} & \rotatebox{90}{Rc} & \rotatebox{90}{St} & \rotatebox{90}{Pa} & \rotatebox{90}{Ms} & \rotatebox{90}{Hs} & & & Sh & Ed & from \\
\midrule
\multicolumn{40}{@{}l}{\textit{Intent from enacted behavior (Sec.~\ref{sec:enacted})}}\\
\mbox{\hyperlink{work.endert2012semantic}{ForceSPIRE}}~\cite{endert2012semantic} & 12 & \textcolor{eraRule}{\rule{5pt}{5pt}} & \dotc{chDescribe} & \no & \dotc{chIndicate} & \no & \no & \dotc{chEnact} & \yes & \yes & \no & \no & \yes & \no & \no & \yes & \no & \no & \no & \no & \yes & \no & \no & \yes & \no & \no & \no & \no & \yes & \no & \yes & \no & \no & \no & \textsf{M} & \textsf{\no} & \textsf{\no} & \textsf{\no} & \textsf{\no} \\
\mbox{\hyperlink{work.ottley2019follow}{Follow the Clicks}}~\cite{ottley2019follow} & 19 & \textcolor{eraLearned}{\rule{5pt}{5pt}} & \no & \no & \no & \no & \no & \dotc{chEnact} & \no & \yes & \no & \no & \yes & \no & \no & \yes & \no & \no & \no & \no & \no & \no & \no & \no & \no & \no & \no & \yes & \no & \no & \no & \no & \no & \yes & \textsf{M} & \textsf{B} & \textsf{\no} & \textsf{\no} & \textsf{\no} \\
\mbox{\hyperlink{work.dou2009reasoning}{Dou et al.}}~\cite{dou2009reasoning} & 09 & \textcolor{black!60}{$\square$} & \no & \no & \no & \no & \no & \dotc{chEnact} & \yes & \yes & \no & \no & \yes & \no & \no & \yes & \no & \yes & \no & \no & \no & \no & \no & \no & \no & \no & \no & \no & \no & \no & \no & \no & \no & \yes & \textsf{--} & \textsf{S} & \textsf{\no} & \textsf{\no} & \textsf{\no} \\
\mbox{\hyperlink{work.gotz2009behavior}{Gotz \& Wen}}~\cite{gotz2009behavior} & 09 & \textcolor{eraRule}{\rule{5pt}{5pt}} & \no & \no & \no & \no & \no & \dotc{chEnact} & \yes & \yes & \no & \no & \yes & \no & \no & \yes & \no & \yes & \no & \no & \no & \no & \no & \no & \no & \no & \no & \no & \yes & \yes & \no & \yes & \no & \yes & \textsf{B} & \textsf{\no} & \textsf{k} & \textsf{k} & \textsf{E} \\
\mbox{\hyperlink{work.zhao2026proactiveva}{ProactiveVA}}~\cite{zhao2026proactiveva} & 26 & \textcolor{eraAgentic}{\rule{5pt}{5pt}} & \no & \no & \no & \no & \no & \dotc{chEnact} & \yes & \yes & \no & \no & \yes & \no & \no & \yes & \yes & \yes & \no & \no & \no & \no & \no & \no & \no & \no & \no & \no & \yes & \yes & \no & \yes & \yes & \yes & \textsf{S} & \textsf{SP} & \textsf{rokg} & \textsf{k} & \textsf{Y} \\
\addlinespace[1.5pt]
\multicolumn{40}{@{}l}{\textit{Intent in language (Sec.~\ref{sec:language})}}\\
\mbox{\hyperlink{work.sun2010articulate}{Articulate}}~\cite{sun2010articulate} & 10 & \textcolor{eraLearned}{\rule{5pt}{5pt}} & \dotc{chDescribe} & \dotc{chDescribe} & \no & \no & \no & \no & \yes & \yes & \no & \no & \no & \no & \no & \yes & \yes & \yes & \no & \no & \no & \no & \no & \no & \yes & \no & \no & \no & \yes & \no & \no & \no & \no & \yes & \textsf{B} & \textsf{S} & \textsf{\no} & \textsf{\no} & \textsf{\no} \\
\mbox{\hyperlink{work.gao2015datatone}{DataTone}}~\cite{gao2015datatone} & 15 & \textcolor{eraRule}{\rule{5pt}{5pt}} & \dotc{chDescribe} & \dotc{chDescribe} & \dotc{chIndicate} & \no & \no & \dotc{chEnact} & \yes & \yes & \no & \yes & \yes & \no & \yes & \yes & \yes & \yes & \no & \no & \no & \yes & \no & \yes & \yes & \yes & \no & \no & \yes & \no & \no & \no & \no & \yes & \textsf{B} & \textsf{P} & \textsf{rok} & \textsf{rok} & \textsf{DCY} \\
\addlinespace[1.5pt]
\multicolumn{40}{@{}l}{\textit{Composing intent across channels (Sec.~\ref{sec:multimodal})}}\\
\mbox{\hyperlink{work.srinivasan2018orko}{Orko}}~\cite{srinivasan2018orko} & 18 & \textcolor{eraRule}{\rule{5pt}{5pt}} & \dotc{chDescribe} & \dotc{chDescribe} & \dotc{chIndicate} & \no & \dotc{chSpecify} & \no & \yes & \yes & \no & \yes & \yes & \no & \no & \yes & \yes & \no & \no & \yes & \no & \yes & \no & \no & \yes & \yes & \no & \no & \yes & \yes & \no & \no & \no & \yes & \textsf{B} & \textsf{AP} & \textsf{rok} & \textsf{rok} & \textsf{DS} \\
\mbox{\hyperlink{work.mannino2018qetch}{Qetch}}~\cite{mannino2018qetch} & 18 & \textcolor{eraRule}{\rule{5pt}{5pt}} & \no & \no & \no & \dotc{chDepict} & \dotc{chSpecify} & \no & \yes & \no & \no & \no & \no & \no & \no & \yes & \no & \no & \no & \no & \no & \yes & \no & \no & \yes & \yes & \no & \no & \yes & \yes & \no & \no & \no & \yes & \textsf{B} & \textsf{SA} & \textsf{r} & \textsf{\no} & \textsf{PSY} \\
\mbox{\hyperlink{work.bromley2026here}{Proximity Semantics}}~\cite{bromley2026here} & 26 & \textcolor{eraLLM}{\rule{5pt}{5pt}} & \dotc{chDescribe} & \no & \dotc{chIndicate} & \dotc{chDepict} & \dotc{chSpecify} & \no & \yes & \no & \yes & \no & \no & \no & \no & \yes & \yes & \no & \no & \no & \yes & \yes & \no & \no & \yes & \no & \no & \no & \yes & \no & \no & \no & \no & \yes & \textsf{F} & \textsf{\no} & \textsf{\no} & \textsf{\no} & \textsf{DISY} \\
\mbox{\hyperlink{work.zhang2026dava}{DAVA}}~\cite{zhang2026dava} & 26 & \textcolor{eraLLM}{\rule{5pt}{5pt}} & \dotc{chDescribe} & \no & \dotc{chIndicate} & \no & \dotc{chSpecify} & \no & \yes & \yes & \no & \no & \yes & \yes & \no & \yes & \no & \no & \yes & \no & \no & \yes & \no & \no & \no & \no & \no & \no & \yes & \yes & \no & \no & \no & \yes & \textsf{S} & \textsf{\no} & \textsf{\no} & \textsf{\no} & \textsf{SY} \\
\addlinespace[1.5pt]
\multicolumn{40}{@{}l}{\textit{Representing, repairing, and acting on intent (Sec.~\ref{sec:acting})}}\\
\mbox{\hyperlink{work.shahriari2026nexo}{NEXO}}~\cite{shahriari2026nexo} & 26 & \textcolor{eraLLM}{\rule{5pt}{5pt}} & \dotc{chDescribe} & \no & \no & \no & \no & \no & \yes & \yes & \no & \no & \no & \no & \no & \yes & \yes & \yes & \no & \no & \no & \no & \no & \no & \no & \no & \no & \no & \yes & \no & \no & \no & \no & \yes & \textsf{S} & \textsf{P} & \textsf{rokg} & \textsf{rokg} & \textsf{D} \\
\mbox{\hyperlink{work.zhou2026provagt}{PROVA-GT}}~\cite{zhou2026provagt} & 26 & \textcolor{eraAgentic}{\rule{5pt}{5pt}} & \dotc{chDescribe} & \no & \dotc{chIndicate} & \no & \no & \no & \yes & \yes & \no & \yes & \yes & \yes & \no & \yes & \yes & \no & \yes & \no & \no & \yes & \no & \no & \yes & \no & \no & \no & \yes & \yes & \yes & \no & \yes & \yes & \textsf{S} & \textsf{\no} & \textsf{rok} & \textsf{\no} & \textsf{DY} \\
\addlinespace[1.5pt]
\multicolumn{40}{@{}l}{\textit{Evaluating intent understanding (Sec.~\ref{sec:evaluation})}}\\
\mbox{\hyperlink{work.bian2021deepsi}{DeepSI}}~\cite{bian2021deepsi} & 21 & \textcolor{eraLearned}{\rule{5pt}{5pt}} & \no & \no & \no & \dotc{chDepict} & \no & \no & \yes & \yes & \no & \no & \no & \no & \no & \yes & \no & \no & \no & \no & \no & \no & \no & \no & \no & \no & \no & \no & \yes & \no & \yes & \no & \no & \no & \textsf{M} & \textsf{U} & \textsf{\no} & \textsf{\no} & \textsf{\no} \\
\mbox{\hyperlink{work.dash2026poseforge}{PoseForge}}~\cite{dash2026poseforge} & 26 & \textcolor{eraLLM}{\rule{5pt}{5pt}} & \dotc{chDescribe} & \dotc{chDescribe} & \dotc{chIndicate} & \dotc{chDepict} & \dotc{chSpecify} & \no & \yes & \yes & \no & \yes & \no & \yes & \no & \yes & \yes & \no & \no & \yes & \no & \yes & \no & \no & \no & \no & \no & \no & \yes & \yes & \no & \no & \no & \yes & \textsf{S} & \textsf{S} & \textsf{rk} & \textsf{\no} & \textsf{DSC} \\
\mbox{\hyperlink{work.chen2025interchat}{InterChat}}~\cite{chen2025interchat} & 25 & \textcolor{eraLLM}{\rule{5pt}{5pt}} & \dotc{chDescribe} & \dotc{chDescribe} & \dotc{chIndicate} & \dotc{chDepict} & \no & \no & \yes & \yes & \yes & \yes & \yes & \no & \no & \yes & \yes & \no & \no & \yes & \no & \yes & \no & \no & \yes & \no & \no & \no & \yes & \no & \no & \no & \no & \yes & \textsf{L} & \textsf{A} & \textsf{rok} & \textsf{rok} & \textsf{DPY} \\
\bottomrule
\end{tabular}
\par\smallskip
{\footnotesize
\begin{tabularx}{\textwidth}{@{}Y@{\hspace{9pt}}Y@{\hspace{9pt}}Y@{}}
\textbf{Channel.} \Describe{} (\textsf{Tx} text, \textsf{Sp} speech), \Indicate{} (\textsf{In}), \Depict{} (\textsf{De}), \Specify{} (\textsf{Sf}), \Enact{} (\textsf{En}).
\par\smallskip
\textbf{Context.} \textsf{Da} data, \textsf{Vs} view structure, \textsf{Vi} view image, \textsf{Hd} dialogue history, \textsf{Hi} interaction history, \textsf{Do} domain knowledge, \textsf{Us} user information.
\par\smallskip
\textbf{Intent level.} \textsf{I} interest, \textsf{O} operation, \textsf{T} task, \textsf{G} goal.
\par\smallskip
\textbf{Site (where evidence meets).} \textsf{B} slot binding, \textsf{L} representation linking, \textsf{S} serialization, \textsf{F} native fusion, \textsf{M} model update, -- no computational interpreter.
&
\textbf{Integration (how channels relate).} \textsf{Eq} equivalent channels, \textsf{As} assigned roles, \textsf{Co} complementary inputs, \textsf{Re} redundant inputs (\nRedunAll{} in the corpus), \textsf{IE} enacted and communicative evidence combined.
\par\smallskip
\textbf{Ambiguity.} \textsf{Df} defaults, \textsf{Al} alternatives or widgets, \textsf{Cl} clarification, \textsf{Pr} graded alternative readings.
\par\smallskip
\textbf{Response.} \textsf{Ex} change a view or answer a question, \textsf{Rc} recommend, guide, or retrieve evidence, \textsf{St} steer a model, \textsf{Pa} proactive help, \textsf{Ms} multistep execution.
&
\textbf{Evaluation (Ev.).} \textsf{Hs} human study.
\par\smallskip
\textbf{Evaluation reference (Meas.).} \textsf{S} analyst's own account, \textsf{A} annotation, \textsf{P} perceived understanding, \textsf{B} behavior prediction, \textsf{U} simulated feedback.
\par\smallskip
\textbf{Representation (Rep.).} \textsf{Sh} shown beyond the final output, \textsf{Ed} editable. The letters denote referents ($r$), operation ($o$), constraints ($k$), and task or goal ($g$).
\par\smallskip
\textbf{Constraint source ($k$ from).} \textsf{D} Describe, \textsf{I} Indicate, \textsf{P} Depict, \textsf{S} Specify, \textsf{E} Enact, \textsf{C} context, \textsf{Y} system. \\
\bottomrule[.35pt]
\end{tabularx}}
\endgroup

\par\medskip
\begingroup
\centering
\ifpdf\pdfinterwordspaceon\fi%
\resizebox{\textwidth}{!}{
\begingroup%
\newcommand{\fIIIfont}[1]{\fontfamily{qhv}\fontseries{m}\fontshape{n}\fontsize{#1}{#1}\selectfont}%
\definecolor{fIIIInk}{HTML}{252B30}%
\definecolor{fIIISpine}{HTML}{3B5360}%
\definecolor{fIIIMuted}{HTML}{53626B}%
\definecolor{fIIIRule}{HTML}{C6D0D4}%
\definecolor{fIIISoft}{HTML}{F2F5F6}%
\input{figure3-data}%
\def\fIIIrow#1{62+13.5*(#1)}%
\def\fIIIclassx#1{63+40*(#1)}%
\newcommand{\fIIIClass}[3]{%
  \node[class title] at ({\fIIIclassx{#1}},37.5) {#2};
  \node[small label] at ({\fIIIclassx{#1}},48) {n = #3};}%
\newcommand{\fIIICell}[5]{%
  \fill[fIIISpine!#4] ({\fIIIclassx{#2}-19},{\fIIIrow{#1}-6.2})
             rectangle ({\fIIIclassx{#2}+19},{\fIIIrow{#1}+6.2});
  \node[value,text=#5] at ({\fIIIclassx{#2}},{\fIIIrow{#1}}) {#3};}%
\newcommand{\fIIIJoin}[2]{%
  \draw[fIIIMuted,line width=.75pt] (0,{\fIIIrow{#1}}) -- (0,{\fIIIrow{#2}});}%
\newcommand{\fIIIDot}[2]{\fill[#2] (0,{\fIIIrow{#1}}) circle[radius=2.65pt];}%
\newcommand{\fIIIColumn}[4]{%
  \begin{scope}[shift={({232+(#1+.5)*273/\fIIIComboTotal},0)}]
    \edef\fIIIsum{\the\numexpr#2+#3\relax}%
    \fill[fIIISpine] (-3.7,52) rectangle (3.7,{52-\fIIIScale*\fIIIsum});
    \node[count total] at (0,{46-\fIIIScale*\fIIIsum}) {\fIIIsum};
    \foreach \r in {0,...,4}{\fill[fIIIRule] (0,{\fIIIrow{\r}}) circle[radius=.9pt];}
    #4
    \node[count] at (0,133.5) {#2};
    \node[count] at (0,145.5) {#3};
  \end{scope}}%
\begin{tikzpicture}[x=1pt,y=-1pt,text=fIIIInk,
  every node/.style={inner sep=0pt,outer sep=0pt},line cap=round,
  title/.style={anchor=west,font=\fIIIfont{10}\bfseries},
  class title/.style={font=\fIIIfont{7.8}\bfseries},
  small label/.style={font=\fIIIfont{7.6},text=fIIIMuted},
  value/.style={font=\fIIIfont{8.7}},
  count total/.style={font=\fIIIfont{8}\bfseries},
  count/.style={font=\fIIIfont{8}}]
\path[use as bounding box] (0,0) rectangle (506,152);
\fill[white] (0,0) rectangle (506,152);
\node[title] at (0,7) {(a) Channel use by mechanism};
\node[title] at (225,7) {(b) Exact channel combinations};
\node[class title] at (83,21.5) {Pre-LLM};
\node[class title] at (163,21.5) {LLM-based};
\draw[fIIIRule,line width=.55pt] (44,27.5) -- (120,27.5) (126,27.5) -- (202,27.5);
\fIIIHeaders
\foreach \name/\colorname/\row in {
  Describe/chDescribeText/0,Indicate/chIndicateText/1,Depict/chDepictText/2,
  Specify/chSpecifyText/3,Enact/chEnactText/4}{
  \node[anchor=west,font=\fIIIfont{8.6}\bfseries,text=\colorname] at (1,{\fIIIrow{\row}}) {\name};}
\fIIICells
\foreach \r in {0,2,4}{
  \fill[fIIISoft] (204,{\fIIIrow{\r}-6.2}) rectangle (505,{\fIIIrow{\r}+6.2});}
\draw[fIIIRule,line width=.45pt] (232,52) -- (505,52);
\draw[fIIIRule,line width=.45pt] (232,125.5) -- (505,125.5);
\fIIICombinations
\node[anchor=east,small label] at (227,133.5) {Pre-LLM (\fIIIPre)};
\node[anchor=east,small label] at (227,145.5) {LLM-based (\fIIILLM)};
\node[anchor=west,small label] at (1,139.5) {Class share};
\node[anchor=east,small label] at (59,139.5) {0\%};
\foreach \i/\share in {0/0,1/25,2/50,3/75,4/100}{
  \fill[fIIISpine!\share] ({64+8*\i},136.5) rectangle ++(8,6);}
\draw[fIIIRule,line width=.45pt] (64,136.5) rectangle (104,142.5);
\node[anchor=west,small label] at (109,139.5) {100\%};
\end{tikzpicture}%
\endgroup%
}%
\ifpdf\pdfinterwordspaceoff\fi

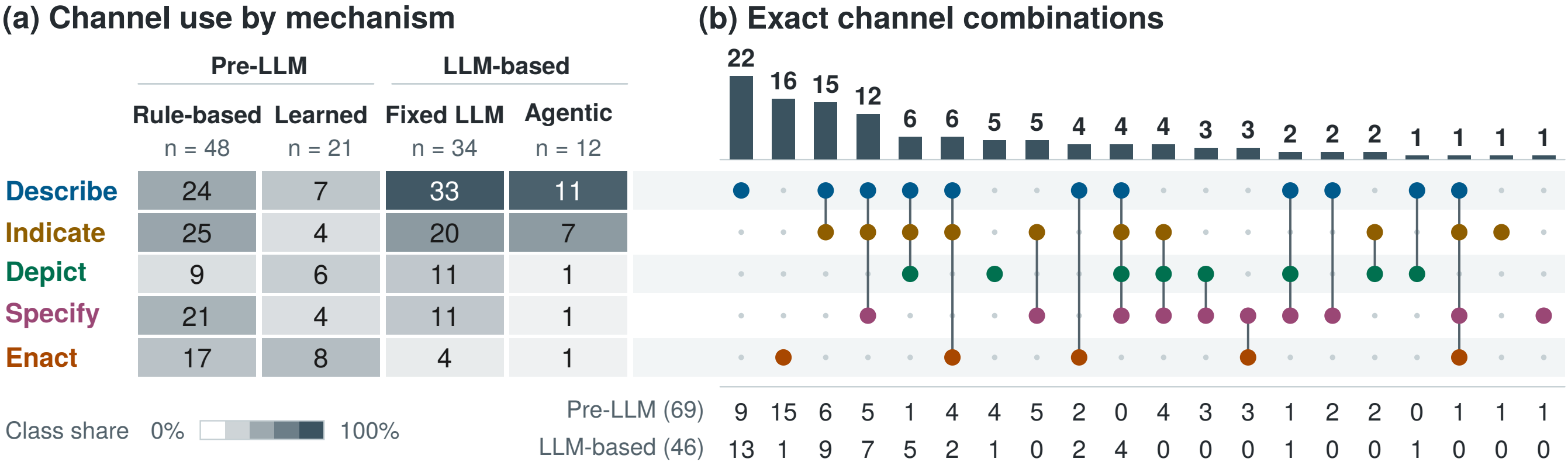
\captionof{figure}{Channels in the \fIIITotal{} reviewed systems with a computational interpreter. LLM-based systems center on language; \Enact{} alone is almost entirely pre-LLM. (a) Cells count systems using each channel, and a system can appear in several rows. Darker shading marks a larger share of the class above the column. (b) Dots identify each of the \fIIIComboTotal{} exact channel sets. Each system counts toward one bar.}
\label{fig:corpus}
\endgroup
\end{table*}

\subsection{\texorpdfstring{Inspecting and Repairing an Interpretation}{Inspecting and Repairing an Interpretation}}
\label{sec:fw-response}

An interpretation becomes consequential when the system acts on it.
We ask which components of Eq.~\ref{eq:intent} the system \emph{shows} beyond the final output, and which the analyst can \emph{edit}. Showing is how we code whether the analyst can inspect a component (Sh), and editing whether she can repair it directly (Ed), which requires a control on the shown component. A new prompt does not count, because it can change components the analyst meant to keep (\secref{sec:language-conversation}); a follow-up scoped to one step, as in Data Formulator~2, narrows that risk but still passes through the model. Sh and Ed thus record documented capabilities, not whether analysts notice a misreading or repair it successfully (\secref{sec:acting-repr}). A component arrives \emph{through a channel} when one of the five channels supplies it, rather than context or a system default. A plotted baseline curve is final output: it shows the result of a rule, not the rule. In \figref{fig:framework}, the label \emph{Same weeks last cycle} shows the constraint itself (Sh), and letting her switch to days in the same operating mode makes it editable (Ed).

A system may handle ambiguity through defaults, alternatives, clarification, or graded alternative readings. For an assistant that executes several steps, we also record what the analyst approved.

\subsection{\texorpdfstring{Two Cohorts and the Corpus at a Glance}{Two Cohorts and the Corpus at a Glance}}
\label{sec:method-overview}

The title's contrast between systems before and after LLMs rests on one code: the \emph{mechanism class} of the component that resolves intent. It is \textbf{rule}-based (grammars, heuristics, deterministic hit testing), \textbf{learned} (statistical or machine-learned models without LLMs), \textbf{LLM} (language or multimodal models in a fixed pipeline), or \textbf{agentic} (LLMs that plan and execute several steps and observe the results). The first two classes form the \emph{pre-LLM} cohort and the last two the \emph{LLM-based} cohort. Generative pretrained language models count as LLMs, and fine-tuned encoders such as BERT as learned. A learned speech recognizer followed by a fixed grammar counts as rule-based when the grammar resolves the request, and so does a system whose LLM only words the output of a rule-based resolver, as in InkSight~\cite{lin2024inksight}.

Appendix~\ref{app:matrix} lists all \nSystems{} systems and empirical studies. Of these, \nRule{} are rule-based, \nLearned{} learned, \nLLMonly{} use an LLM in a fixed pipeline, and \nAgentic{} are agentic, giving \nPre{} pre-LLM and \nLLM{} LLM-based systems. The other \nEraNone{} are studies without a computational interpreter. We call all \nSystems{} publications \emph{systems and studies} or \emph{works}, and the \the\numexpr\nPre+\nLLM\relax{} with a computational interpreter \emph{systems}. Of the \nLLM{} LLM-based systems, \the\numexpr\nLLM-\nLLMNoVIS\relax{} come from IEEE VIS 2026, where we screened all \nVISProgramScreened{} Full and TVCG papers, so cohort sizes do not measure growth.

\figref{fig:corpus} summarizes the channel codes by cohort. In both cohorts, many systems support two or more communicative channels (\nCommMulPre{} of \nPre{} and \nCommMulLLM{} of \nLLM{}), which can serve as alternatives or contribute to the same request. Almost every LLM-based system accepts language: \nDescLLM{} of the \nLLM{} take typed or spoken language, and \fIIIDescribeOnlyLLM{} use it as their sole documented channel.

\section{Intent From Enacted Behavior}
\label{sec:enacted}

We begin with \Enact{}, the one channel that needs no request: it draws on actions performed in the course of analysis. What can behavior that the analyst never addressed to the system reveal about her intent (\q{1} and \q{2} for \Enact{})? The reviewed work suggests a good deal about her \emph{interest} and much less about her \emph{purpose}. Filtering and zooming in \figref{fig:teaser} suggest that the analyst is attending to Line~B. These actions leave open whether she is checking production volume, investigating a fault, or preparing to explain the pattern to a colleague. We move from inferring interest and tasks to showing behavior back to the analyst and to LLM-based systems.

\subsection{Inferring Interest and Focus}
\label{sec:enacted-interest}

One use of enacted evidence is to infer which documents, attributes, or regions matter to an analyst. In \hypertarget{work.endert2012semantic}{ForceSPIRE}, a reader's highlight raises the weights of a phrase's entities. Typed searches and annotations also affect the weights. Dropping a document onto a pinned one identifies a pair whose shared entities should gain weight (together, the enacted, written, and indicated inputs in \tabref{tab:representative}). The layout shows the effect of the updated weights. The original paper illustrates the update in a use case~\cite{endert2012semantic}. A separate study of ForceSPIRE compared the model's five highest-weighted entities with the five named by each of six graduate-student participants in debriefing. The overlap was 47\%~\cite{endert2012sensemaking}. Dis-Function, DeepVA, DeepSI, and NeuralSI learn only from arrangements that analysts deliberately construct to convey similarity, as when an analyst moves two sets of points to show their relative distance~\cite{brown2012disfunction,bian2020deepva,bian2021deepsi,bian2024neuralsi}. We code these demonstrations as \Depict{} but discuss them here because they update the same kind of model. Even when weights are visible, their link to the analyst's reason for moving a point can stay unclear.

Other models infer interest from interaction logs without a spatial metaphor, and their evaluations use references that support different claims. \hypertarget{work.ottley2019follow}{Follow the Clicks} uses a particle filter to update a distribution over the analyst's focus after each click on a crime map. Across its search tasks, the 100 most likely points contained the next click 92--97\% of the time~\cite{ottley2019follow}. Competing Models treats exploration as Bayesian model selection and keeps alive several hypotheses about which attributes matter~\cite{monadjemi2021competing}. Ha et al.\ compared these approaches on common traces. Predicting the next interaction proved much harder on open-ended Boardrooms exploration than on the constrained crime-map searches~\cite{ha2023unified}. Knowing where a person will click next is one possible reference for attention. Zhou et al.\ instead paused a clinical-data exploration and asked 24 participants which concepts they were investigating. A focus model based on decaying concept weights recovered about nine in ten self-reported concepts on average~\cite{zhou2021focus}.

Gaze provides a further example. A gaze sample locates only a small screen region that may hold several close marks, so Alam and Jianu combine proximity to the gaze point with the state of the visualization and the preceding target to estimate which data object the viewer is looking at~\cite{alam2017gaze}. HeedVision estimates attention to regions of a shared immersive view from the direction of each collaborator's head~\cite{srinivasan2026heedvision}. Apparent agreement about where to look can help collaborators coordinate, but it provides weaker evidence that both are trying to answer the same question.

These models differ in how they treat uncertainty. Competing Models can assign appreciable probability to several sets of attributes after a short sequence of clicks. A system that reports the most likely explanation alone loses that information.

\subsection{Inferring Tasks and Strategies}
\label{sec:enacted-task}

Inferring a \emph{task} or \emph{goal} requires relating a sequence of actions to the purpose it might serve. \hypertarget{work.dou2009reasoning}{Dou et al.}\ gave semantic-level interaction logs of ten analysts investigating financial transactions to human coders with log-analysis tools. The coders recovered 60\% of the analysts' strategies, 60\% of their methods, and 79\% of their findings, as judged against think-aloud accounts~\cite{dou2009reasoning}. \hypertarget{work.gotz2009behavior}{Gotz and Wen} inferred tasks from repeated actions. When an analyst inspects bridges with structural problems in several states, the system carries that condition into a recommended comparison. The query panel shows the inferred constraint and lets the analyst edit it ($k$ under Sh and Ed in \tabref{tab:representative}). In a 20-user study, the detector fired in 41 of 60 enabled trials. Users accepted a view change in 36 of the 41 trials~\cite{gotz2009behavior}. Acceptance shows that a suggestion was useful, not that the system recovered the analyst's strategy.

The granularity of the trace matters. Kodagoda et al.\ trained classifiers to recover sensemaking activities associated with fitting data into explanatory frames. In one of two studies, no classifier significantly outperformed an uninformed baseline~\cite{kodagoda2017machine}. Gathani et al.\ applied seven task taxonomies expressed as grammars to three log datasets. Low-level operations could be labeled, but some taxonomies mapped nearly all records to the same category~\cite{gathani2022grammar}. Holter et al.\ collected mouse traces during exploration of projections and tested recognition of seven assigned subtasks. When two to five subtask traces were concatenated, predicting the active task from the sequence observed so far proved harder than classifying a complete, isolated trace~\cite{holter2026interaction}. Together these studies locate a limit that provenance research has long noted~\cite{xu2020provenance}. A trace can preserve every action that the interface defines while omitting the distinction between two purposes behind it. When two purposes leave the same trace, no interpreter can separate them: the limit lies in the evidence, not the model.

\subsection{Showing Behavior Back to the Analyst}
\label{sec:enacted-reflect}

When a trace cannot separate purposes, a system can instead return an inference about attention to the person best placed to interpret it. HARVEST extracts concepts from the action trail leading to a view or note and uses them to retrieve earlier notes, views, and concepts related to the current line of inquiry~\cite{shrinivasan2009connecting}. The analyst's own note can supply a reason that the actions alone would leave ambiguous, and the analyst judges whether the earlier and present inquiries concern the same question. Lumos estimates which data points and attributes received emphasis, then shows the observed distribution against a target distribution the analyst can configure~\cite{narechania2022lumos}. The comparison can show that some attributes received little attention even when there are too many interactions to inspect.

The analyst remains responsible for judging whether attending mostly to one group reflects a legitimate priority or a narrowing of exploration. Showing the distribution lets her judge this without a model inferring a goal its evidence cannot establish.

\subsection{Enacted Evidence in LLM-Based Systems}
\label{sec:enacted-llm}

Behavior is rare as evidence in the LLM-based cohort. Enacted evidence appears in \nEnPre{} of the \nPre{} pre-LLM systems but only \nEnLLM{} of the \nLLM{} LLM-based systems, a contrast our seed collection may inflate (\secref{sec:method-coding}). In the examples below, LLM-based systems that read behavior turn it into a stated hypothesis. \hypertarget{work.zhao2026proactiveva}{ProactiveVA} summarizes repeated hovers and view changes for an LLM. In one business analysis, the agent suggested filtering for negative profit ratios and applied the filter. The analyst then called the filter correct and these cases a priority~\cite{zhao2026proactiveva}. Thus the behavior supplies evidence of a task, and the system supplies the proposed constraint. In VIS-ReAct, the model reads changes across states of a sensemaking workspace and states the inferred intent before revising a report. The authors leave open whether this inference matches the analyst's intent~\cite{tang2025agentic}. A deliberate demonstration can also yield a verbal hypothesis. Liu et al.\ ask analysts to group example documents to convey a desired relation. An LLM describes that relation and uses it to reshape a projection~\cite{liu2026llmaugmented}. Analysts can inspect the relation and its inclusion criteria.

\textbf{What changes when the interpretation can be named?} A verbal hypothesis can be compared with another, shown to the analyst, or carried into the next request. Its evidential basis remains the original interaction. A pause may still mean difficulty, careful reading, or an interruption. Two participants in ProactiveVA's study reported that the agent failed to connect a previous interaction with their present intent~\cite{zhao2026proactiveva}. The competing hypotheses maintained by earlier probabilistic models suggest a useful evaluation. At the moment help is offered, ask which alternatives remained plausible and whether the user endorsed the purpose the agent chose.

\begin{takeaway}[Finding and open issue in interpreting enacted behavior]
\small
\textbf{Finding.} A trace shows what an analyst attends to more than why. An LLM can state the purpose it infers, which makes the guess checkable but no better supported. Only \nEnSelf{} of the \nEnAll{} systems and studies that read behavior use the analyst's own account as a reference.
\begin{issuelist}
  \item[\issueanchor{1}] \textbf{How much purpose does a trace reveal?} Behavior can leave several purposes plausible, and a stated request could decide between them. Of the \nSystems{} systems and studies, \nImpExpAll{} combine enacted evidence with a communicative channel (\nImpExpLLM{} LLM-based). Evaluating how often the stated request changes the inferred purpose would show what the combination adds.
\end{issuelist}
\end{takeaway}

\section{Intent in Language}
\label{sec:language}

What does language add that behavior cannot, and what does it leave open (\q{1} and \q{2} for \Describe{})? With \Describe{}, an analyst can state a purpose that would be difficult to recover from behavior (\secref{sec:enacted}). Yet an utterance can state an analytical task clearly while leaving its referent or comparison standard unresolved. In \figref{fig:teaser}, ``compare'' names the task, ``these'' refers to something outside the utterance, and ``normal'' requires a standard of comparison. LLMs widen what can be asked, but a fluent answer can hide the default that resolved such a choice. We follow an utterance from its representation in labels, specifications, or code, through ambiguity and conversation, to what LLMs changed and how analysts repair a misreading.

\subsection{From Utterance to a Representation of Intent}
\label{sec:language-spec}

Natural-language interfaces differ in what they produce from an utterance, and that product is their representation of intent. \hypertarget{work.sun2010articulate}{Articulate} accepts a spoken or typed query. A learned classifier identifies its purpose, a command binds the attributes and operation, and design rules choose a chart. In the study, eight participants identified the purpose of each query they issued, providing a reference for the classifier's reading (Meas.~S in \tabref{tab:representative})~\cite{sun2010articulate}. Eviza extended a predefined grammar at run time with rules derived from the data in the visualization and mapped questions about an existing view to analytical operations~\cite{setlur2016eviza}. NL4DV made the representation reusable. It outputs a JSON analytic specification of the inferred attributes, tasks, and candidate Vega-Lite visualizations, including ambiguities for downstream applications to handle~\cite{narechania2021nl4dv}. Kim et al.\ address a closely related problem in questions about charts. A phrase such as ``the red bars'' refers to marks by a visual attribute, which has to be translated through the chart's encoding into data fields and values before the question can be answered~\cite{kim2020answering}.

A task label identifies the kind of request the system recognized. A structured specification can also identify the fields, filters, aggregations, and encodings it chose.

\subsection{Underspecification and Ambiguity}
\label{sec:language-ambiguity}

Analytical utterances routinely omit what the system needs. ``Show me sales'' names neither aggregation nor grouping, ``large'' needs a threshold, and a word may match several columns. Three approaches recur in the language literature.

\textbf{Inferring defaults.} Setlur et al.\ complete underspecified utterances using data semantics, syntactic constraints, and ranking rules. If a field is missing, field popularity in the data source can help rank the alternatives. Such defaults keep interaction fluent. A two-month deployment establishes that people can work with the interface, but the chosen field is still a guess~\cite{setlur2019inferencing}. Hearst et al.\ examine what people expect of vague modifiers~\cite{hearst2019toward}, and Sentifiers maps such words to a field and range the analyst can adjust~\cite{setlur2020sentifiers}. A missing comparison standard is similar: a sensible-looking default for ``normal operation'' can go unnoticed even when it answers a different question from hers.

\textbf{Exposing alternatives.} In \hypertarget{work.gao2015datatone}{DataTone}, an analyst clicks a region's bar and asks for a breakdown by category and year. The selection supplies the referent and the words supply the operation. Widgets let the analyst change an inferred field or value. DataTone uses these corrections, and defaults left unchanged, to rank readings of later queries. In a 16-participant comparison, 14 participants preferred it to a commercial interface~\cite{gao2015datatone}. In Eviza, a request for large earthquakes brings up a slider for changing the minimum magnitude~\cite{setlur2016eviza}. The analyst can resolve one choice without guessing how to rephrase the entire utterance. A default left unchanged, however, may have escaped notice.

\textbf{Treating interpretations as a set.} nvBench~2.0 constructs ambiguous queries with several defensible readings and records the interpretation path to each resulting visualization~\cite{luo2025nvbench}. In the chart-generation portion of Text2Analysis, a request may omit an axis field or chart type, and each such request comes with a recommended list of completions drawn from analyses already recorded for the same table. The field withheld matters: among requests whose generated code ran, GPT-4 passed 86\% of clear chart-generation requests, but only 61\% with the x-axis field missing and 41\% with the y-axis field missing~\cite{he2024text2analysis}. These benchmarks concern which readings a question permits. Establishing which of those readings a particular analyst actually intended requires a different reference (\secref{sec:eval-measures}).

\subsection{Conversation and Context}
\label{sec:language-conversation}

In analysis, utterances form conversations, so a system must decide which parts of earlier turns still apply. Many things an analyst says provide context for a request. In a corpus of people talking to a human expert through a visualization display, Kumar et~al.\ found that about 15\% of utterances were directly actionable requests. The rest supplied context, including the goals behind the requests~\cite{kumar2016articulate}. In Evizeon, Hoque et al.\ applied pragmatics, the study of how context shapes meaning, so that follow-up utterances could omit information, refer back, and continue or shift the focus of the conversation. Eight of nine participants in their open-exploration condition relied on the system's memory of earlier turns~\cite{hoque2018pragmatics}. In a Wizard-of-Oz study, Tory and Setlur varied how a human operator inferred meaning and retained earlier context. Participants' expectations about which fields and filters should carry forward accounted for some mismatches~\cite{tory2019do}. \mbox{Mitra} et al.\ made this carry-over explicit in NL4DV's conversation manager: a follow-up adds, removes, or replaces parts of the specification and can branch from an earlier turn~\cite{mitra2022facilitating}.

Interpreting intent across turns remains difficult even with learned models. Luna infers visualization intent, expressed as attributes and filters, from the current utterance, schema, and previous intent. On 349 turns from 103 test conversations, opening turns included, exact-match accuracy was 57.3\% when the correct previous intent was supplied and 54.6\% when the model's own earlier predictions were cascaded~\cite{li2024inferring}. Supplying the correct earlier intent thus removed little of the error. When Hong and Crisan replayed chart conversations, the agents sometimes dropped variables from earlier turns or mishandled an explicit request to ``start over.'' In AI Threads, analysts can open a thread on a chart so that follow-up edits use that chart's history~\cite{hong2023aithreads}. Scaffolds such as Sneak Pique's autocompletions and Snowy's recommended utterances also help form what analysts ask~\cite{setlur2020sneakpique,srinivasan2021snowy}, so an analyst's pick shows what she adopted, not a recovered intention.

\subsection{\texorpdfstring{What LLMs Changed in Language Interfaces}{What LLMs Changed in Language Interfaces}}
\label{sec:language-llm}

LLM-based systems extend these interfaces in several ways. First, they can decompose a loosely phrased request into visualization choices. ChartGPT splits a request into choices about columns, filters, aggregation, chart type, and encoding. An analyst can inspect the intermediate steps and change the year threshold inferred for a request about recent films~\cite{tian2025chartgpt}. NL4DV-LLM keeps the structured output of the earlier rule-based toolkit but produces it by prompting. On 740 queries across three datasets, the authors counted 87\% of its outputs correct with GPT-4, against 64\% for the rule-based toolkit, crediting an output when its specification captured the query's intent and its chart included everything asked for~\cite{sah2024generating}. The common representation makes this comparison informative. Because the authors judged the outputs, the score reflects their reading of each query, not what its writer meant.

Second, \emph{code} represents intent far more often in LLM-based systems (\nCodeLLM{} of the \nLLM{}, against \nCodePre{} of the \nPre{} pre-LLM systems). Code can express operations that a grammar designer did not anticipate. Yet not every analyst can read it, and a wrong aggregation may produce a plausible chart.
XNLI showed how a rule-based interface mapped a query to attributes, tasks, and encodings, and let analysts correct filter fields, operators, and values~\cite{feng2024xnli}. WaitGPT applies a related idea to analysis code. A graph shows the program's operations and lets analysts monitor and steer them~\cite{xie2024waitgpt}. An analyst who cannot check a whole program may still notice that a filter ran after an aggregation, not before.

Third, fluent generation can obscure the old problems of reference and vague standards. A parser that stops because a field is missing gives the analyst an opportunity to supply it. A model that silently chooses a field can deliver an apparently complete answer, so her task shifts from supplying the field to noticing the choice, and we hypothesize that some mistaken defaults will be harder to notice in that case. The reviewed works offer no matched comparison of error detection across interpreter types.

\subsection{Repairing Intent Through Language}
\label{sec:language-repair}

A follow-up request can correct a misunderstanding or express a change of mind after seeing the result. If the analyst rejects the same-weeks baseline proposed in \figref{fig:framework} and asks for days in the same operating mode, the system should change the baseline and retain both selected intervals and the per-unit measure (\secref{sec:acting-repair}). DataTone's widgets and the add, remove, and replace operations in NL4DV's conversational extension show how the representation can isolate that change~\cite{gao2015datatone,mitra2022facilitating}. Clarification can also repair a reference before the system answers. The oldest language interface in our corpus already did so: Cox et al.'s 2001 dialogue manager asks about each query parameter a question leaves open (``Do you mean organizations or locations?'')~\cite{cox2001multimodal}. NL4DV's chatbot lists the fields an ambiguous word such as ``medals'' could mean and renders the chart only after she has chosen~\cite{mitra2022facilitating}.

\emph{Who's That Player?} tested repair of spoken queries about reconstructed soccer clips. The interface can display the player, spatial region, time window, and metric that it inferred. In scenarios deliberately constructed to produce a mismatch, participants shown that display used explicit repair language in 38\% of cases, a lower bound that omits rephrasing~\cite{lee2026whosthatplayer}. The authors attribute the rest mainly to the cost of spoken correction and call for direct controls on each displayed cue. Some repair happened without a control, but showing a misreading did not make it cheap to fix.

\begin{takeaway}[Finding and open issue in interpreting language]
\small
\textbf{Finding.} Language states operations and goals directly but often leaves referents and comparison standards open; generated code (\nCodeLLM{} of \nLLM{} LLM-based vs.\ \nCodePre{} of \nPre{} pre-LLM) widens what can be asked but settles them in a form not every analyst can read.
\begin{issuelist}
  \item[\issueanchor{2}] \textbf{Which parts of an earlier request still apply?} Evaluations of follow-ups should score separately the change the analyst asked for and the commitments the system carried forward. A correct new filter can accompany an unintended change of measure or comparison group~\cite{li2024inferring,hong2023aithreads}.
\end{issuelist}
\end{takeaway}

\section{Composing Intent Across Channels}
\label{sec:multimodal}

When language leaves a referent or standard open (\secref{sec:language-ambiguity}), can another channel supply it (\q{1}, \q{2}), and can the analyst still check that contribution after the system acts? Each channel tends to settle a different component, while the integration site affects whether the contribution stays visible. We take \Indicate{}, \Depict{}, and \Specify{} in turn, add context, then compare components and sites.

\subsection{Describing and Indicating: Grounding Reference}
\label{sec:mm-indicate}

The canonical combination pairs a spoken or typed operation with a pointing gesture, in VA often a selection bound to data.

\textbf{Pre-LLM systems.} In \hypertarget{work.srinivasan2018orko}{Orko}, touching nodes can identify the targets of a subsequent spoken request for connections, and the parser fills the target and operation slots from complementary channels joined by slot binding. Requests that relied on such context were rarer than the authors expected: only two participants issued them, both after applying a country filter from a dropdown. When speech recognition failed, one participant double-tapped a node for its connections. This alternative route shows equivalence (Eq). If a name matches several players, a tooltip lists them, and choosing one updates the query~\cite{srinivasan2018orko}.

Timing matters most on a changing display. Kumar et al.\ combined speech, pointing, and a record of displayed views. Given annotated gesture targets and every tracked view as a candidate, the system resolved 83.6\% of references offline~\cite{kumar2022reference}. A pointing gesture refers to the objects available when the analyst speaks.

\textbf{LLM-based systems.} InterChat links referring phrases to records of what was selected or drawn. Data-bound selections supply exact objects or ranges, and freer drawings are interpreted by a vision model.
\secref{sec:eval-measures} reports how researchers judged its interpretations~\cite{chen2025interchat}. In TailVis, clicking a mark exposes its values and lets the analyst choose whether an edit applies to the mark, the marks sharing a field value, or all marks~\cite{song2026tailvis}. Graphy separates pointing from asking. A blind reader selects a mark on a tactile chart, confirms it, then asks a spoken question about it~\cite{reinders2026graphy}.

A reference can still change between selection and execution. Nexus gives the model a figure's data and specification. Its SQL captured a selection's filtering logic in 79.8\% of generated follow-ups, but a brushed interval can be mapped to a list of discrete values~\cite{wang2026figures}. A range predicate and such a list agree on the visible marks but can diverge once records are added or aggregation changes. In a 12-person within-subject study, the baseline condition required typing a circled region's ranges or having a model read a screenshot, and most errors fell there~\cite{wang2026figures}.

\subsection{Depicting: Shapes, Sketches, and Demonstrations}
\label{sec:mm-depict}

A sketch leaves open which of its features matter, so a matcher's tolerances are themselves an interpretation of intent. A sketch of two peaks may express their order, height, or separation.

\textbf{Pre-LLM systems.} QuerySketch reads a partial trajectory in a graph of stock-price changes; no way to inspect or change the matching metric is documented~\cite{wattenberg2001sketching}. In \hypertarget{work.mannino2018qetch}{Qetch}, an analyst sketches a head-and-shoulders pattern (\Depict{}). The matcher ordinarily tolerates scale changes. Adding an amplitude range (\Specify{}) constrains which matches qualify (\tabref{tab:representative} lists three sources of $k$: the specified bound, the relative placement of several sketches, and the matcher's default tolerances). Qetch's targeted-search test used known regions (an annotation reference). In exploratory search, 16 people rated each top-ten match to their own sketch after seeing it (the analyst's own account)~\cite{mannino2018qetch}. ShapeSearch offers natural language and a query language as alternatives to the sketch and exposes its parsed query for correction~\cite{siddiqui2020shapesearch}. A demonstration can express an operation as well as a search target. In VisExemplar, moving a few points suggests a mapping that might explain the new positions, and the system proposes, ranks, and previews transformations that fit~\cite{saket2017visualization}.

\textbf{LLM-based systems.} In VisPilot, adding sketches and selections to prompts reduced first-pass mismatches on complex charts. In one case, experts crossed out an x-axis label and wrote ``Creativity.'' VisPilot mapped the concept to through balls in the soccer data~\cite{wen2026exploring}. In their \hypertarget{work.bromley2026here}{Proximity Semantics} study, Bromley et al.\ observed how people bind an annotation to its intended feature. Seventeen of 20 participants used spatial proximity; a typical strategy placed a label near a region and called it ``this'' or ``here.'' In their prototype, a vision-language model reads the words and marks together in the annotated image (native fusion); in the map example, a cross-out marks the region to exclude. In the separate sketch matcher, the analyst sets how closely trends must align in time. Language, indication, and specification thus all supply constraints. The study reports how people placed annotations but not how often the model found the intended region~\cite{bromley2026here}.

ShapeTalk keeps two processing paths. Its normalized sketch matcher can recover a rise while discarding the absolute level. Saying ``high'' can restore that requirement, provided the threshold inferred by the language model agrees with the analyst's. In 103 structured trials, the authors identified 27 operations whose first result missed the intended pattern. Fourteen involved the thresholds used for text queries~\cite{sun2026shapetalk}. Showing the inferred predicates lets the analyst fix the threshold directly. Otherwise one might keep redrawing a shape whose geometry the system already understood.

\subsection{Describing and Specifying: From Language to Structure}
\label{sec:mm-specify}

A third family combines natural language with analyst-supplied structure. Data Formulator separates what is easy to specify from what is easy to describe. Analysts drag fields onto encoding shelves and describe new data concepts in natural language~\cite{wang2024dataformulator}. Data Formulator~2 restates the combined input as the fields to compute and keeps the history of transformations as branching threads~\cite{wang2025dataformulator2}. Across the corpus, \Specify{} appears in \nSpePre{} of \nPre{} pre-LLM and \nSpeLLM{} of \nLLM{} LLM-based systems. It supplies constraints in \nSpeKPre{} and \nSpeKLLM{}, respectively. In the LLM-based cohort, language supplies a constraint in \nKDescLLM{} systems and the system itself in \nKSysLLM{} (\figref{fig:components}a), against \nKDescPre{} and \nKSysPre{} pre-LLM systems. More LLM-based systems receive a constraint in words, where a vague term needs a standard, so showing it matters more (\issueref{4}).

A Specify-like control can serve a different role. DynaVis generates a persistent widget from a language request so the analyst can fine-tune the edit. In a 24-participant comparison, people needed fewer language commands and rated their intent as better understood with the widgets~\cite{vaithilingam2024dynavis}. The request sets the operation, and the widget shows an inferred parameter for repair.

\subsection{Requests in Context: Behavior, History, and the View}
\label{sec:mm-context}

\def\fIVTotal{115}%
\def\fIVPreTotal{69}%
\def\fIVLLMTotal{46}%
\def\fIVKInputShown{28}%
\def\fIVKOtherShown{3}%
\def\fIVIndTotal{56}%
\def\fIVIndR{53}%
\def\fIVIndOnlyR{41}%
\def\fIVDepTotal{27}%
\def\fIVDepK{8}%
\def\fIVDepShownK{13}%
\def\fIVRows{%
  \fIVCohort{Pre-LLM (\fIVPreTotal{} systems)}{0}%
  \begin{scope}[shift={(0,{\fIVrow{0}{0}})}]%
    \fIVComponent{g}{Task or goal}%
    \fIVCell{0}{8}{11.594203}{black}%
    \fIVCell{1}{0}{0.000000}{black}%
    \fIVCell{2}{1}{1.449275}{black}%
    \fIVCell{3}{1}{1.449275}{black}%
    \fIVCell{4}{7}{10.144928}{black}%
    \fIVCell{5}{1}{1.449275}{black}%
    \fIVCell{6}{3}{4.347826}{black}%
    \fIVCell{7}{53}{76.811594}{black}%
    \fIVVisibility{16}{4}{12}{4}%
  \end{scope}%
  \begin{scope}[shift={(0,{\fIVrow{0}{1}})}]%
    \fIVComponent{r}{Referents}%
    \fIVCell{0}{31}{44.927536}{black}%
    \fIVCell{1}{27}{39.130435}{black}%
    \fIVCell{2}{13}{18.840580}{black}%
    \fIVCell{3}{17}{24.637681}{black}%
    \fIVCell{4}{20}{28.985507}{black}%
    \fIVCell{5}{28}{40.579710}{black}%
    \fIVCell{6}{14}{20.289855}{black}%
    \fIVCell{7}{4}{5.797101}{black}%
    \fIVVisibility{64}{47}{17}{48}%
  \end{scope}%
  \begin{scope}[shift={(0,{\fIVrow{0}{2}})}]%
    \fIVComponent{o}{Operation}%
    \fIVCell{0}{27}{39.130435}{black}%
    \fIVCell{1}{4}{5.797101}{black}%
    \fIVCell{2}{5}{7.246377}{black}%
    \fIVCell{3}{11}{15.942029}{black}%
    \fIVCell{4}{2}{2.898551}{black}%
    \fIVCell{5}{2}{2.898551}{black}%
    \fIVCell{6}{30}{43.478261}{black}%
    \fIVCell{7}{28}{40.579710}{black}%
    \fIVVisibility{39}{25}{14}{25}%
  \end{scope}%
  \begin{scope}[shift={(0,{\fIVrow{0}{3}})}]%
    \fIVComponent{k}{Constraints}%
    \fIVCell{0}{24}{34.782609}{black}%
    \fIVCell{1}{5}{7.246377}{black}%
    \fIVCell{2}{4}{5.797101}{black}%
    \fIVCell{3}{21}{30.434783}{black}%
    \fIVCell{4}{1}{1.449275}{black}%
    \fIVCell{5}{9}{13.043478}{black}%
    \fIVCell{6}{25}{36.231884}{black}%
    \fIVCell{7}{28}{40.579710}{black}%
    \fIVVisibility{38}{26}{12}{28}%
  \end{scope}%
  \fIVCohort{LLM-based (\fIVLLMTotal{} systems)}{1}%
  \begin{scope}[shift={(0,{\fIVrow{1}{0}})}]%
    \fIVComponent{g}{Task or goal}%
    \fIVCell{0}{23}{50.000000}{black}%
    \fIVCell{1}{0}{0.000000}{black}%
    \fIVCell{2}{1}{2.173913}{black}%
    \fIVCell{3}{0}{0.000000}{black}%
    \fIVCell{4}{3}{6.521739}{black}%
    \fIVCell{5}{0}{0.000000}{black}%
    \fIVCell{6}{11}{23.913043}{black}%
    \fIVCell{7}{20}{43.478261}{black}%
    \fIVVisibility{25}{15}{10}{16}%
  \end{scope}%
  \begin{scope}[shift={(0,{\fIVrow{1}{1}})}]%
    \fIVComponent{r}{Referents}%
    \fIVCell{0}{36}{78.260870}{black}%
    \fIVCell{1}{26}{56.521739}{black}%
    \fIVCell{2}{9}{19.565217}{black}%
    \fIVCell{3}{5}{10.869565}{black}%
    \fIVCell{4}{5}{10.869565}{black}%
    \fIVCell{5}{29}{63.043478}{black}%
    \fIVCell{6}{15}{32.608696}{black}%
    \fIVCell{7}{0}{0.000000}{black}%
    \fIVVisibility{44}{35}{9}{36}%
  \end{scope}%
  \begin{scope}[shift={(0,{\fIVrow{1}{2}})}]%
    \fIVComponent{o}{Operation}%
    \fIVCell{0}{31}{67.391304}{black}%
    \fIVCell{1}{3}{6.521739}{black}%
    \fIVCell{2}{6}{13.043478}{black}%
    \fIVCell{3}{4}{8.695652}{black}%
    \fIVCell{4}{0}{0.000000}{black}%
    \fIVCell{5}{3}{6.521739}{black}%
    \fIVCell{6}{32}{69.565217}{black}%
    \fIVCell{7}{2}{4.347826}{black}%
    \fIVVisibility{33}{25}{8}{29}%
  \end{scope}%
  \begin{scope}[shift={(0,{\fIVrow{1}{3}})}]%
    \fIVComponent{k}{Constraints}%
    \fIVCell{0}{32}{69.565217}{black}%
    \fIVCell{1}{5}{10.869565}{black}%
    \fIVCell{2}{4}{8.695652}{black}%
    \fIVCell{3}{7}{15.217391}{black}%
    \fIVCell{4}{1}{2.173913}{black}%
    \fIVCell{5}{10}{21.739130}{black}%
    \fIVCell{6}{23}{50.000000}{black}%
    \fIVCell{7}{8}{17.391304}{black}%
    \fIVVisibility{35}{28}{7}{31}%
  \end{scope}%
}%

\begin{figure*}[t]
\centering
\ifpdf\pdfinterwordspaceon\fi%
\resizebox{\textwidth}{!}{\providecommand{\dy}[1]{#1}%
\begingroup%
\newcommand{\fIVfont}[1]{\fontfamily{qhv}\fontseries{m}\fontshape{n}\fontsize{#1}{#1}\selectfont}%
\definecolor{fIVInk}{HTML}{252B30}%
\definecolor{fIVSpine}{HTML}{3B5360}%
\definecolor{fIVMuted}{HTML}{53626B}%
\definecolor{fIVRule}{HTML}{C6D0D4}%
\definecolor{fIVPale}{HTML}{D7E0E4}%
\definecolor{fIVSoft}{HTML}{F2F5F6}%
\input{figure4-data}%
\def\fIVrow#1#2{58+69*(#1)+13*(#2)}%
\def\fIVcx#1{\ifcase#1 75\or109\or139\or169\or197\or231\or264\or302\fi}%
\def\fIVhalf#1{\ifcase#1 16.5\or15.5\or13.5\or14.5\or12\or16\or15.5\or18.5\fi}%
\newcommand{\fIVComponent}[2]{%
  \node[anchor=west,font=\fIVfont{8.6}\itshape] at (1,0) {#1};
  \node[anchor=west,font=\fIVfont{8.2}] at (10,0) {#2};}%
\newcommand{\fIVCell}[4]{%
  \fill[fIVSpine!#3] ({\fIVcx{#1}-\fIVhalf{#1}},-6)
             rectangle ({\fIVcx{#1}+\fIVhalf{#1}},6);
  \node[value,text=#4] at ({\fIVcx{#1}},0) {#2};}%
\newcommand{\fIVVisibility}[4]{%
  \node[value] at (343,0) {#1};
  \node[value] at (369,0) {#2};
  \node[value] at (439,0) {#3};
  \node[value,font=\fIVfont{8.5}\bfseries] at (480,0) {#4};
  \ifnum#1>0\relax
    \pgfmathsetmacro{\fIVsplit}{378+50*#2/#1}%
    \ifnum#2>0\relax\fill[fIVSpine] (378,-3.4) rectangle (\fIVsplit,3.4);\fi
    \ifnum#3>0\relax\fill[fIVPale] (\fIVsplit,-3.4) rectangle (428,3.4);\fi
  \fi}%
\newcommand{\fIVCohort}[2]{%
  \node[anchor=west,font=\fIVfont{8.5}\bfseries] (cohort) at (1,{\fIVrow{#2}{0}-11.5}) {#1};
  \draw[fIVRule,line width=.45pt] ([xshift=5pt]cohort.east) -- (505,{\fIVrow{#2}{0}-11.5});
  \fill[fIVSoft] (0,{\fIVrow{#2}{3}-6}) rectangle (505,{\fIVrow{#2}{3}+6});}%
\begin{tikzpicture}[x=1pt,y=-1pt,text=fIVInk,line cap=butt,
  every node/.style={inner sep=0pt,outer sep=0pt},
  title/.style={anchor=west,font=\fIVfont{9.9}\bfseries},
  group head/.style={font=\fIVfont{7.7}\bfseries},
  col head/.style={font=\fIVfont{7.65}\bfseries},
  small label/.style={font=\fIVfont{7.6},text=fIVMuted},
  value/.style={font=\fIVfont{8.5}}]
\path[use as bounding box] (0,0) rectangle (506,174);
\fill[white] (0,0) rectangle (506,174);
\node[title] at (0,7) {(a) Sources of each intent component};
\node[anchor=west,small label] at (189,7) {Cohort share};
\node[anchor=east,small label] at (250,7) {0\%};
\foreach \i/\share in {0/0,1/25,2/50,3/75,4/100}{
  \fill[fIVSpine!\share] ({254+6*\i},4) rectangle ++(6,6);}
\draw[fIVRule,line width=.4pt] (254,4) rectangle (284,10);
\node[anchor=west,small label] at (289,7) {100\%};
\node[title] at (331,7) {(b) Is the interpretation shown?};
\node[group head] at (134,22) {Channels};
\node[group head] at (248,22) {Other sources};
\node[group head] at (395,22) {With channel input};
\node[group head] at (480,22) {Whole cohort};
\draw[fIVRule,line width=.5pt] (58.5,28) -- (209,28) (215,28) -- (279.5,28)
   (332,28) -- (455,28) (460,28) -- (505,28);
\node[anchor=west,col head] at (1,35.5) {Component};
\foreach \i/\name/\ink in {
  0/Describe/chDescribeText,1/Indicate/chIndicateText,2/Depict/chDepictText,
  3/Specify/chSpecifyText,4/Enact/chEnactText,5/Context/fIVInk,6/System/fIVInk}{
  \node[col head,text=\ink] at ({\fIVcx{\i}},35.5) {\name};}
\node[col head] at (302,25.5) {No source};
\node[col head] at (302,35.5) {reported};
\node[col head] at (343,35.5) {Total};
\fill[fIVSpine] (357,33.4) rectangle ++(4.2,4.2);
\node[anchor=west,col head] at (364,35.5) {Shown};
\fill[fIVPale] (408,33.4) rectangle ++(4.2,4.2);
\node[anchor=west,col head] at (415,35.5) {Not reported};
\node[col head] at (480,35.5) {Shown};
\fIVRows
\end{tikzpicture}%
\endgroup%
}%
\ifpdf\pdfinterwordspaceoff\fi
\caption{Where each intent component comes from and whether its interpretation is shown in \fIVTotal{} systems with a computational interpreter. (a)~Cells count systems. Shading gives the share of the cohort, and sources can overlap. (b) Bars split systems with channel input by whether the paper documents a display of the interpreted component beyond the final output. In the tinted $k$ rows, \nKInputHiddenLLM{} of \nKAnyChanLLM{} LLM-based and \nKInputHiddenPre{} of \nKAnyChanPre{} pre-LLM systems receive a constraint through a channel but have no documented display of it; for \nKSpecOnlyHiddenLLM{} and \nKSpecOnlyHiddenPre{} of them the only channel is a structured control, which keeps the value on screen. The rightmost column also counts components shown from context or the system.}
\label{fig:components}
\end{figure*}

\textbf{What context contributes.} Data (\nDataAll{} systems and studies) and structured view state (\nStructAll{}) are the most common sources of context. A source matters for the role it plays: context can resolve a reference, complete an omitted field, supply a constraint, or suggest a task. Across the corpus, \nDomAll{} systems and studies use domain context. In \nDomKAll{} of these, context contributes a constraint. UrbanTrace fixes how measures may be aggregated and infers from an affordability objective that lower rent is favorable, and the analyst can inspect and adjust the weights it assigns~\cite{castelo2026urbantrace}. Each role can also mislead: a constraint carried forward may be one she has dropped.

\textbf{Requests and behavior.} Interaction history is consulted by \nHistLLM{} of the \nLLM{} LLM-based systems, far more often than behavior is used to infer intent (\secref{sec:enacted-llm}). A saved selection can resolve a current reference even if its purpose was never inferred. Intelligent Drill-Down also converts earlier brushes and clicks into predicates to propose a task hypothesis and a next view~\cite{zheng2026intelligent}.

\hypertarget{work.zhang2026dava}{DAVA} shows how history can enter a multimodal request. In a case study, an artist selects a cluster of Marian paintings (\Indicate{}), asks whether stylistic variation reflects individual artists or historical influences (\Describe{}), and chooses a disciplinary perspective (\Specify{}). The agents receive these inputs with a summary of prior activity in a prompt (serialization). The selected paintings remain highlighted, but the paper documents no separate display or editor for the agents' inferred focus. Experts judged the quality of the art interpretations, which supplies no reference for the inferred focus (pale dots in \tabref{tab:representative})~\cite{zhang2026dava}.

\textbf{The view as evidence.} In this corpus, \nImgLLM{} LLM-based and \nImgPre{} pre-LLM systems use an image of the view as context. ParaView-MCP lets an agent inspect the rendered viewport before deciding what to try next, yet on some occasions it oscillated between wrong color\-maps despite seeing each result~\cite{liu2025paraview}. Pixels preserve what a list of records omits, the appearance of the view. A structured selection preserves what pixels omit, the records behind a mark.

\subsection{Which Channel Supplies Which Component}
\label{sec:mm-components}

\figref{fig:components} traces which channel supplies which component across the \fIVTotal{} systems with a computational interpreter. \Indicate{} supplies a referent in \fIVIndR{} of the \fIVIndTotal{} systems that support it. In \fIVIndOnlyR{} of the \fIVIndTotal{} it supplies nothing else, and in only \nIndKSys{} a constraint. Indication thus specializes in reference and mostly leaves the comparison standard to words, a structured control, a default, or context. What a channel leaves open, no interpreter can recover from it alone; a second channel helps where it settles that component.

Each row of \figref{fig:components}b asks how many systems that receive a component through a channel show an interpretation of that component. Counts are per publication (\secref{sec:method-coding}), so the input and the display need not come from the same request. We single out constraints because a wrong baseline or threshold still yields a plausible chart that hides the error. A value set in a structured control stays visible there. Among systems that receive a constraint in words, a selection, a sketch, or behavior, \nKInterpHiddenPre{} of \nKInterpChanPre{} pre-LLM and \nKInterpHiddenLLM{} of \nKInterpChanLLM{} LLM-based systems document no display.

Showing the interpreted constraint lets the analyst check it: in PhenoFlow, a clinician can inspect the cohort query built from \mbox{``elderly''} and change its age default~\cite{kim2025phenoflow}.

\subsection{Where Integration Happens}
\label{sec:mm-sites}

\begin{figure*}[t]
\centering
\ifpdf\pdfinterwordspaceon\fi%
\resizebox{\textwidth}{!}{
\providecommand{\dy}[1]{#1}%
\begingroup%
\newcommand{\epfont}[1]{\fontfamily{qhv}\fontseries{m}\fontshape{n}\fontsize{#1}{#1}\selectfont}%
\definecolor{epInk}{HTML}{252B30}%
\definecolor{epSpine}{HTML}{3B5360}%
\definecolor{epMuted}{HTML}{53626B}%
\definecolor{epRule}{HTML}{C6D0D4}%
\definecolor{epBand}{HTML}{EFF3F4}%
\definecolor{epDay}{HTML}{CCD5D9}%
\newcommand{\epstage}[3]{%
  \fill[epSpine] (#1,8) circle[radius=5.5pt];
  \node[font=\epfont{8.2}\bfseries,text=white] at (#1,8) {#2};
  \node[heading] (epstage#2) at (#1+9,8) {#3};}%
\newcommand{\epband}[4]{\fill[epBand] (#1,#3) rectangle (#2,#4);}%
\newcommand{\epchange}[3]{\draw[epSpine,line width=1.35pt,line cap=butt] (#1,#2) -- (#1,#3);}%
\newcommand{\epdays}[2]{%
  \begin{scope}[shift={(#1,75.5)},x=4.7pt,y=-1pt]
    \foreach \i in {0,...,17} \fill[epDay] (\i,0) rectangle ++(.82,4);
    \foreach \i in {#2} \fill[epSpine] (\i,0) rectangle ++(.82,4);
  \end{scope}}%
\newcommand{\eptrace}[2]{%
  \begin{scope}[shift={(#1,127)},x=1.18pt,y=1.70pt]
    \foreach \lo/\hi in {24/33,#2/69}{
      \fill[chIndicate!23] (\lo,0) rectangle (\hi,12);}
    \ifnum#2<61\relax
      \fill[chIndicate!47] (#2,0) rectangle (61,12);
    \fi
    \draw[epRule,line width=.36pt] (0,6) -- (90,6);
    \foreach \t in {24,33,#2,69}
      \draw[chIndicateText,line width=.48pt] (\t,0) -- (\t,12);
    \ifnum#2<61\relax
      \draw[chIndicateText,line width=.55pt,dash pattern=on 1.3pt off 1.1pt] (61,0) -- (61,12);
    \fi
    \draw[epInk,line width=.76pt,samples=361,domain=0:90,smooth]
      plot (\x,{5+.9*sin(deg(\x*.7))+.5*sin(deg(\x*2.3))
        +4.2*exp(-((\x-28.5)^2)/9)+3.4*exp(-((\x-65)^2)/8)});
    \draw[epMuted,line width=.40pt] (0,0) -- (90,0);
  \end{scope}}%
\begin{tikzpicture}[x=1pt,y=-1pt,text=epInk,line cap=round,line join=round,
  every node/.style={inner sep=0pt,outer sep=0pt},
  heading/.style={anchor=west,font=\epfont{10.0}\bfseries},
  label/.style={anchor=west,font=\epfont{8.25}\bfseries},
  body/.style={anchor=west,font=\epfont{8.55}},
  value/.style={anchor=west,font=\epfont{8.7}},
  code/.style={anchor=west,font=\epfont{9.9}\itshape,text=epSpine},
  forward/.style={-{Stealth[length=3.1pt,width=2.9pt]},draw=epSpine!70,line width=.60pt}]
\path[use as bounding box] (0,0) rectangle (506,178);
\fill[white] (0,0) rectangle (506,178);

\node[label,text=epMuted] at (1,8) {Turn};
\node[label,text=epMuted] at (1,36) {Analyst input};
\node[heading] (epadopted) at (74,8) {Initial state};
\node[label,text=epMuted] at (75,24.5) {Initial request};
\node[body] at (75,37) {\textquotedblleft Compare these with};
\node[body] at (75,48) {normal operation.\textquotedblright};

\epstage{185}{1}{Constraint repair}
\node[label,text=chDescribeText] at (182,24.5) {Describe};
\node[body,text=chDescribeText] at (182,37) {\textquotedblleft Use days in the same};
\node[body,text=chDescribeText] at (182,48) {operating mode.\textquotedblright};

\epstage{293}{2}{Reference repair}
\node[label,text=chIndicateText] at (290,24.5) {Indicate};
\node[body,text=chIndicateText] at (290,37) {Extend the second brush};
\node[body,text=chIndicateText] at (290,48) {to include the lead-in.};

\epstage{401}{3}{Goal revision}
\node[label,text=chDescribeText] at (398,24.5) {Describe};
\node[body,text=chDescribeText] at (398,37) {\textquotedblleft What caused the};
\node[body,text=chDescribeText] at (398,48) {two peaks?\textquotedblright};

\draw[forward] ([xshift=4pt]epadopted.east) -- (176.5,8);
\draw[forward] ([xshift=5pt]epstage1.east) -- (284.5,8);
\draw[forward] ([xshift=5pt]epstage2.east) -- (392.5,8);
\draw[epRule,line width=.60pt] (1,56) -- (505,56);

\node[code] at (1,81) {k};
\draw[epMuted,line width=.52pt] (12,69) -- (9.5,69) -- (9.5,93) -- (12,93);
\node[label] at (16,69) {Baseline};
\epband{74}{176.5}{61}{82.5}
\epband{180}{505}{61}{82.5}
\epchange{180.7}{61}{82.5}
\node[value] at (79,68.2) {Same weeks last cycle};
\epdays{79}{2,3,4,11,12,13}
\node[value] at (186,68.2) {Same-mode days};
\epdays{186}{0,3,6,9,13,16}
\node[label] at (16,92.8) {Measure};
\epband{74}{505}{86}{99}
\node[value] at (79,92.5) {Energy per unit produced};

\node[code] at (1,117.5) {r};
\node[label] at (16,117.5) {Referents};
\epband{74}{284.5}{104.5}{131.5}
\epband{288}{505}{104.5}{131.5}
\epchange{288.7}{104.5}{131.5}
\node[value] at (79,117.5) {Both peak intervals};
\eptrace{173}{61}
\node[value] at (294,112) {First interval retained};
\node[value] at (294,123.5) {Second starts earlier};
\eptrace{394}{56}

\node[code] at (1,147) {g};
\node[label] at (16,147) {Task or goal};
\epband{74}{392.5}{136}{158}
\epband{396}{505}{136}{158}
\epchange{396.7}{136}{158}
\node[value] at (79,147) {Check whether energy use per unit rose};
\node[value] at (402,142.4) {Explain both peaks};
\node[body,font=\epfont{8.0},text=epMuted] at (402,152.7) {Use overlay as evidence};

\node[code] at (1,169.8) {o};
\node[label] at (16,169.8) {Operation};
\epband{74}{392.5}{162}{177}
\node[value] at (79,169.5) {Overlay observed and baseline curves};
\node[anchor=east,font=\epfont{8.0},text=epMuted] at (386,169.5) {Rerun after each repair};
\draw[epSpine,line width=.65pt,dash pattern=on 2.4pt off 1.8pt]
  (396.5,162.4) rectangle (504.7,176.6);
\node[value] at (402,169.5) {Still to be chosen};
\end{tikzpicture}%
\endgroup%
}%
\ifpdf\pdfinterwordspaceoff\fi
\caption{A repair episode traced through the components of Eq.~\ref{eq:intent}. Starting from the baseline the system proposed in \figref{fig:framework} (the same weeks of the previous cycle), the analyst replaces it with days in the same operating mode ($k$), extends interval~2 to include the lead-in ($r$), and asks what caused the peaks ($g$). A repair should change its component and any that depend on it; the rest carry forward. Bands span turns that share a value. Dark squares mark baseline days. On Line~B's daily energy trace, the dashed edge marks the former start of interval~2.}
\label{fig:episode}
\end{figure*}
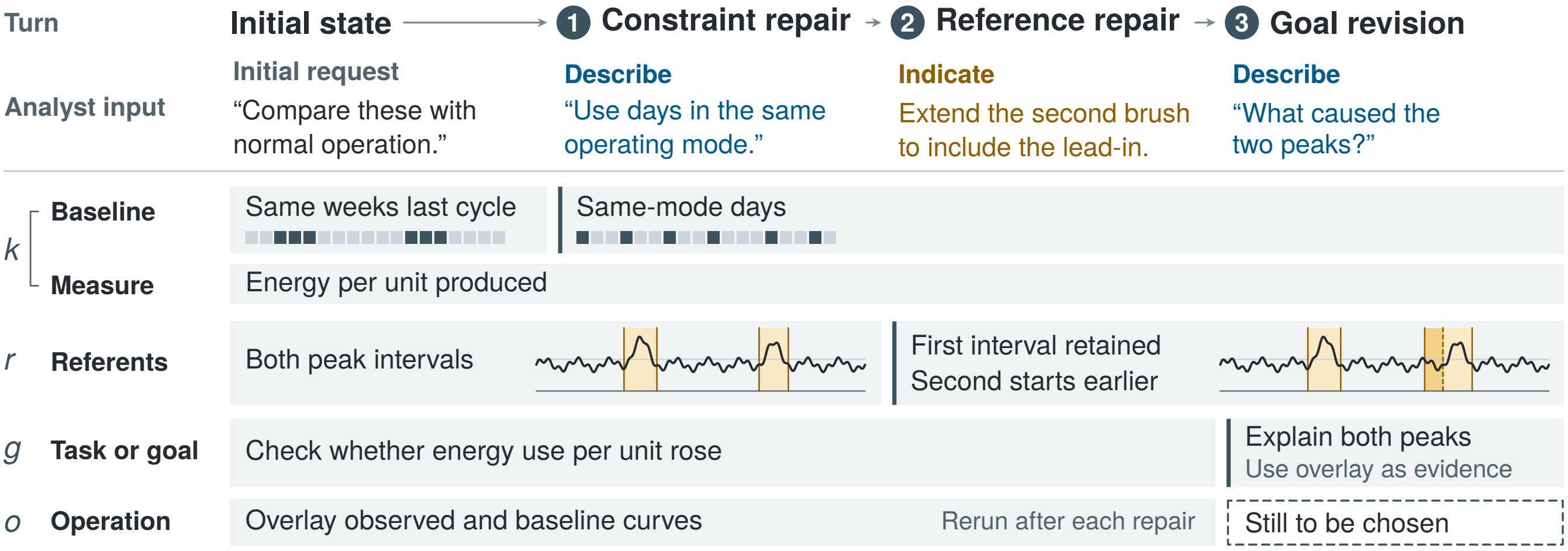

The most common sites in \tabref{tab:sites} are slot binding among pre-LLM systems (\nSiteBPre{} of \nPre{}) and serialization among LLM-based systems (\nSiteSLLM{} of \nLLM{}). The same holds where a selection supplies the referent (\nSlotIndRPre{} of \nIndRPre{} and \nSerIndR{} of \nIndRLLM{}; \nLinkIndRLLM{} LLM-based systems link and \nFusIndRLLM{} fuse natively). The site is coded once per system (\secref{sec:method-coding}), so the counts do not show where each selection goes. Serialization presupposes a model that reads a prompt, so this split largely reflects how the cohorts are defined. A prompt can state a selection exactly (\secref{sec:fw-integration}). What differs is who carries the selection into the query: a predefined operation, which limits what can be asked, or the model, which must restate it there. A selection can fail at three points: the system registers the wrong marks, the interpreter drops or alters them in the query, or the computation ignores them. Graphy lets its user confirm the first, Nexus measures the second, and the third is \issueref{3}.

All \nSiteLAll{} works that use representation linking are LLM-based and show at least one interpreted component (\nSiteLEd{} also let the analyst edit one), so an LLM pipeline need not give up explicit bindings.

In InterChat, the analyst can inspect the link between a selection and a phrase before checking the generated code; in 100 task executions, the authors separate misread intent, such as a drawn trend read too broadly, from code errors~\cite{chen2025interchat}.

\begin{takeaway}[Finding and open issues in composing intent across channels]
\small
\textbf{Finding.} A selection fixes the referent (\Indicate{} supplies it in \fIVIndR{} of the \fIVIndTotal{} systems that accept one, and nothing else in \fIVIndOnlyR{}) but seldom the comparison standard (a constraint in only \nIndKSys{}). Most LLM-based systems that accept one combine evidence mainly in a prompt.
\begin{issuelist}
  \item[\issueanchor{3}] \textbf{Does a selection reach the result?} The site codes describe each system, not where its selections go (\secref{sec:mm-sites}). Tracing the selected records through a filter or aggregation would show whether they reach the result.
  \item[\issueanchor{4}] \textbf{Can the analyst inspect and change the comparison standard?} Of the \nExpKLLM{} LLM-based systems that show an interpreted constraint, \nKShownNoEdLLM{} document no control to change it, and \nKInterpHiddenLLM{} of the \nKInterpChanLLM{} that receive one in words, a selection, a sketch, or behavior doc\-ument no display.
\end{issuelist}
\end{takeaway}

\section{Representing, Repairing, and Acting on Intent}
\label{sec:acting}

\secrefs{sec:enacted}{sec:multimodal} answered \q{1} and \q{2} channel by channel. This section takes up \q{3} across channels: what can the analyst inspect and repair in a system's interpretation, and so close the interpretation gap? LLM-based systems more often show a constraint, and more often show one without a control. We follow the interpretation as it is represented, repaired, acted on, authorized, and kept across sessions.

\subsection{Representations of Intent}
\label{sec:acting-repr}

The corpus spans task labels~\cite{sun2010articulate}, queries and specifications~\cite{narechania2021nl4dv,mitra2022facilitating}, executable code, and latent weights or embeddings, which can express similarity without revealing its definition~\cite{endert2012semantic,bian2021deepsi}. It also includes constraint sets, such as ShapeTalk's shape predicates~\cite{sun2026shapetalk}, and plans or graphs that relate tasks to the analyst's question~\cite{zhao2025lightva,lee2026videe,jianu2025mind}.

The rightmost column of \figref{fig:components} counts systems that show each component, whatever its source. LLM-based systems show the task or goal more often (\nExpGLLM{} of \nLLM{}, against \nExpGPre{} of \nPre{} pre-LLM systems), sometimes by decomposing it into steps. Most systems show at least one component (\nVisLLM{} of \nLLM{} LLM-based and \nVisPre{} of \nPre{} pre-LLM), but no more than half of each cohort allows editing (\nEditLLM{} of \nLLM{} and \nEditPre{} of \nPre{}). An interpreted constraint is shown in \nExpKLLM{} of the \nLLM{} LLM-based and \nExpKPre{} of the \nPre{} pre-LLM systems, but editable in only \nEdKLLM{} of those \nExpKLLM{}, against \nEdKPre{} of those \nExpKPre{}. Thus \nKShownNoEdLLM{} LLM-based systems show one without a control, against \nKShownNoEdPre{} pre-LLM systems. The gap is smaller among language interfaces (\nKShownNoEdDescLLM{} of \nDescLLM{} against \nKShownNoEdDescPre{} of \nDescPre{}; further checks in \secref{sec:method-coding}). Such a constraint can still be noticed and corrected with a new request; what is missing is efficient correction~\cite{amershi2019guidelines}, a way to change only that constraint. Nor does a display ensure that an error is noticed, or a control that it is fixed (\secref{sec:language-repair}): Sh and Ed record capabilities, not outcomes. A displayed plan can still omit a constraint: a plan that lists ``compute a baseline, overlay the curves'' says nothing about the baseline days. HiLSVA's plan instead lists its isovalues, editable before approval~\cite{ai2026hilsva}.

In \hypertarget{work.shahriari2026nexo}{NEXO}, a typed graph question becomes an editable specification. Its fields bind the comparison task ($g$), named entities ($r$), aggregation ($o$), and a limit such as neighborhood depth ($k$) to the graph query. Changing any field reruns the query without another language-model call (all four components under Sh and Ed in \tabref{tab:representative})~\cite{shahriari2026nexo}.

\subsection{Ambiguity, Clarification, and Repair}
\label{sec:acting-repair}

\figref{fig:episode} follows two repairs, to the baseline ($k_t$) and to interval~2 ($r_t$), and a change of goal. Recomputing the overlay ($o_t$) after the second requires the baseline adopted in the first. Components depend on each other, so a repair should update the changed component and what depends on it and preserve the rest. After the goal changes ($g_t$), the latest overlay provides evidence for the new investigation, whose next step is open.

Across the corpus, systems handle uncertainty in several ways. They infer defaults (\nDfltAll{} works), show alternatives or widgets (\nAltsAll{}), ask the analyst to resolve an ambiguity (\nClarAll{}; \nClarPre{} pre-LLM and \nClarLLM{} LLM-based), or grade alternative readings (\nProbAll{}; \nProbLLM{} LLM-based). The responses can overlap. Another \nAuxAmbOnlyAll{} works document only an editable representation, an undo, or a confidence display, and \nNoAmbAll{} document no ambiguity handling of any kind.
Asking exacts a cost too. The mixed-initiative principle of weighing the value of acting against the cost of interrupting applies to clarification~\cite{horvitz1999mixed}. HiLSVA asks only below a confidence threshold and caps how many questions it asks per task~\cite{ai2026hilsva}.

\textbf{Why a component is open.} The analyst may have a choice in mind but not express it (\emph{unexpressed}), not yet have made one (\emph{unformed}; the gulf of envisioning~\cite{subramonyam2024envisioning}), or expect the system to choose (\emph{delegated}), as when she leaves a field to Voyager~2's wildcards (\secref{sec:acting-assist}). Asking recovers an unexpressed choice, alternatives help her form one, and a shown default serves a delegated one. A silent default treats all three as delegated. Helping her form a choice is thus part of modeling her intent.

\textbf{Interpretation states.} We propose distinguishing \emph{candidate}, \emph{adopted}, and \emph{superseded} interpretations to track adoption over time (\secref{sec:intro}). A candidate is a provisional interpretation proposed by either participant. Adoption records the analyst's current working commitment, and supersession records that a candidate or commitment has been replaced. In the example, the system's same-weeks rule was a candidate the analyst never adopted, yet it still explains how the first overlay was produced. Once she adopts same-mode days, the superseded rule's record shows which earlier results to rerun. DataTone re-ranks later interpretations by remembered corrections~\cite{gao2015datatone}, whereas Data Formulator~2 retains branching threads that the analyst can revisit~\cite{wang2025dataformulator2}: remembering a correction and preserving an alternative are different policies.

\subsection{From Interpretation to Assistance}
\label{sec:acting-assist}

\textbf{Guidance.} Guidance systems differ in which level of intent they can take as known. Voyager~2 treats the open parts of a partial specification as wildcards and recommends views that complete it~\cite{wongsuphasawat2017voyager2}. In a Wizard-of-Oz study, even human guides sometimes could not tell what analysts wanted, and analysts ignored suggestions that did not fit their task~\cite{sperrle2025wizard}.

\textbf{Proactive assistance.} ProactiveVA decides \emph{when} to help from pauses and repeated actions before deciding \emph{what} to suggest~\cite{zhao2026proactiveva}. An interruption can arrive at the wrong moment even if the operation is useful. An analyst may also welcome help and decline the proposed analysis. Recording both responses can distinguish a timing error from a mistaken reading of the task.

\textbf{Agentic execution.} LightVA recursively decomposes an analytical goal into tasks and exposes an editable task flow~\cite{zhao2025lightva}. VIDEE separates decomposition, execution, and evaluation in text analytics. An analyst can inspect competing plans, change a step, or override a score before the chosen plan is compiled~\cite{lee2026videe}. A readable plan does not by itself show whether the executor applied it to the intended records. Inspecting each step's inputs and outputs, as VIDEE allows, can help the analyst distinguish an error in interpreting the goal from an execution error.

\subsection{Authority and Control}
\label{sec:acting-authority}

An interpretation of intent does not by itself authorize an action. Among the \nActingAll{} multistep systems, approval is recorded for the plan or individual actions in \nApprPlanAll{}, and through a bounded delegation in \nApprScopeAll{}. The remaining \nApprNoneAll{} document no approval step. In \hypertarget{work.zhou2026provagt}{PROVA-GT}, an expert sees which qualitative code the agent has targeted ($r$) and its proposed split ($o$). Through the chat, she redirects the split of ``Trust Crisis'' into two named concepts and asks the agent to remove unrelated codes. The resulting proposal card shows a similarity threshold the agent chose itself ($k$) and offers only Confirm or Cancel, with no control on any component (\tabref{tab:representative}). Confirming approves both the write to the codebook and a threshold she never set~\cite{zhou2026provagt}. HiLSVA asks for plan approval and can pause again before a consequential action~\cite{ai2026hilsva}.

\textbf{Four judgments.} These examples suggest separating four judgments that systems often merge: whether the analyst has \emph{adopted} an interpretation, \emph{delegated} a capability, or \emph{approved} a particular execution, and whether the result is \emph{adequate} to the question. Confidence that an analyst wants two groups compared cannot establish permission to alter the underlying labels.

\subsection{Persistence Across Sessions}
\label{sec:acting-persist}

Most of the \nSystems{} systems and studies use earlier interpretations across steps in an episode (\nEpiAll{}, including wider reuse). Only \nCrossAll{} document reuse across sessions or users, including \nCrossLLM{} LLM-based systems. A correction in today's comparison might apply to the next turn, to other analyses of the same dataset, or to the person's work across datasets. In a HARVEST case study, an analyst returned a week later and revised four earlier notes that the system recommended~\cite{shrinivasan2009connecting}. Setlur et al.\ reuse evidence at the population level when they rank possible fields by popularity across users of a data source~\cite{setlur2019inferencing}. The two differ: an analyst's own choice is a commitment she can withdraw, a population prior only a default she can override. VIST5 distinguishes the current view and recent turns from a long-term store of input--action examples that the system retrieves for similar requests; users can submit corrected specifications as future examples~\cite{voigt2023vist5}.
A system could show which previous choice supplied a default, when it was adopted, and which results would change if the analyst withdrew it.

\begin{takeaway}[Finding and open issues in repairing and acting on intent]
\small
\textbf{Finding.} LLM-based systems show an interpreted constraint more often (\nExpKLLM{} of \nLLM{} vs.\ \nExpKPre{} of \nPre{} pre-LLM) but make one editable only somewhat more often (\nEdKLLM{} of \nLLM{} vs.\ \nEdKPre{} of \nPre{}); \nKShownNoEdLLM{} show one without a control, against \nKShownNoEdPre{} pre-LLM. Correcting such a constraint then takes a new request, which can change components the analyst meant to keep.

\begin{issuelist}
  \item[\issueanchor{5}] \textbf{Can analysts edit the task or goal a system shows?} Only \nEdGLLM{} of the \nExpGLLM{} LLM-based systems that show it allow editing.
  \item[\issueanchor{6}] \textbf{When should a system interrupt?} Clarification appears in \nClarAll{} of \nSystems{} systems and studies, and \nApprNoneAll{} of \nActingAll{} multistep systems document no approval step. Comparing policies means weighing the cost of asking against the cost of a mistaken action.
  \item[\issueanchor{7}] \textbf{What should carry over to later sessions or other users?} Only \nCrossAll{} works document such reuse. Can analysts see which earlier choice supplied a default, and withdraw it?
\end{issuelist}
\end{takeaway}

\section{Evaluating Intent Understanding}
\label{sec:evaluation}

The fourth question (\q{4}) asks against what reference a study checked the system's interpretation. Over 40\% of the works report no reference (\nNoMeasAll{} of \nSystems{}), and only \nSelfRepMeasAll{} measure agreement with the analyst's own account. A system can produce a useful chart after misreading the initial request if the analyst corrected a field, relaxed a constraint, or changed the question along the way. A final chart records the result and cannot distinguish these histories.

\subsection{What the Reviewed Works Measure}
\label{sec:eval-measures}

\textbf{Three constructs.} We separate three that evaluations often merge. \emph{Interpretation correctness} asks whether the system's interpretation matches what the analyst meant, that is, whether an interpretation gap remains. \emph{Interaction quality} asks whether the analyst could express intent, notice a misunderstanding, and repair it at acceptable cost. \emph{Outcome} asks whether the analysis was faster, more complete, or more valid. Task time cannot separate them: checking a baseline takes time but may prevent a misleading comparison.

To measure interpretation correctness, a study needs a \emph{reference}: an account of what the request meant from outside the system under test. The five references in \tabref{tab:representative} are common approaches, not equivalent ground truths: each lets something different stand in for the analyst's intent, and one publication can use several.
\begin{itemize}[leftmargin=*,itemsep=1pt,topsep=2pt]
  \item \emph{The analyst's own account} (\textsf{S}, \nSelfRepAll{} works) compares an inference with what the analyst reports or confirms, as when inferred focus is compared with self-reports~\cite{zhou2021focus}.
  \item \emph{Annotation} (\textsf{A}, \nAnnotAll{} works) compares an interpretation with a reference assigned by others, as when Luna is evaluated on labeled conversations~\cite{li2024inferring}.
  \item \emph{Perceived understanding} (\textsf{P}, \nPercAll{} works) asks people to rate how well the system understood them or how appropriate its responses were. DynaVis asks participants to rate whether the system understood their intent~\cite{vaithilingam2024dynavis}.
  \item \emph{Behavior prediction} (\textsf{B}, \nBehPredAll{} works) tests predicted next actions or selections, such as the marks an analyst will visit~\cite{ottley2019follow}.
  \item \emph{Simulated feedback} (\textsf{U}, \nSimulAll{} works) uses a prescribed grouping or simulated analyst~\cite{liu2026llmaugmented}. In \hypertarget{work.bian2021deepsi}{DeepSI}, the simulated analyst groups documents by class label, and the test scores how well the updated projection recovers those groups~\cite{bian2021deepsi}.
\end{itemize}

The analyst's own account is the closest test of what she meant; annotation tests an interpretation against what other people take the request to mean. Studies that assign the target fix the intended reading by design: they test the reading, not intent that forms during open-ended analysis. Accounts given afterward can also rationalize. Perceived understanding captures interaction quality as people experience it. Behavior prediction tests whether actions are predictable, not what purpose they serve, and simulated feedback tests recovery of an intent the researchers prescribed.
In \nSelfRepStatedAll{} works, analysts stated what they meant, as in self-reports, think-aloud, or expected responses. In the other \nSelfRepConfAll{}, including all \nSelfRepLLM{} LLM-based works, they confirmed, rated, or corrected a specific reading or result after seeing it. Such a check cannot separate what they meant from what they accept once shown~\cite{subramonyam2024envisioning}. Before 2023, \nSelfRepStatedAll{} of the \nSelfRepBeforeTwentyThree{} own accounts were stated; none of the \nSelfRepSinceTwentyThree{} since then was. Of the \nSelfRepAll{}, only \nSelfRepMeasAll{} measure agreement across requests or participants (3 since 2023; \nSelfRepMeasLLM{} LLM-based, both from IEEE VIS 2026). The other \nSelfRepAnecAll{} rest on isolated remarks or unreported ratings, as in PhenoFlow, where a clinician confirmed one inferred cohort definition~\cite{kim2025phenoflow}. In \hypertarget{work.dash2026poseforge}{PoseForge}, a coach can describe a correction, demonstrate it by dragging a joint, or enter a displacement. In a separate test, two cricket experts judged the parsed corrections for 50 of their own requests (own account, \textsf{S}). The parser found the intended joint in 47 and a plausible magnitude in 37~\cite{dash2026poseforge}.

The moment a stated account is collected matters too. Tory and Setlur asked what participants expected before the response appeared~\cite{tory2019do}, whereas the ForceSPIRE study used entities named in debriefing. In the clinical-data study, periodic pauses localized the self-reports in time (both in \secref{sec:enacted-interest}), although asking after every action would change the activity~\cite{zhou2021focus}. Such an account is thus no ground truth: stating an intent can shape one still forming.

Human studies appear in \nStudyAll{} of the \nSystems{} publications. Among the \nStudyN{} that report a sample size, the median is \nMedianParticipants{} participants per publication. Of the \nMM{} works that support language and either indication or depiction, \nMMSelf{} report an own-account or annotation reference for at least one interpretation. In \hypertarget{work.chen2025interchat}{InterChat}, ten participants performed assigned tasks. The researchers judged each interpretation as correct, partially correct, or incorrect (\textsf{A} under Meas.\ in \tabref{tab:representative}). Adding manipulation raised the mean interpretation score for complex tasks and lowered it slightly for simple ones. Task time and final answer correctness were scored separately~\cite{chen2025interchat}.

\subsection{Benchmarks and Datasets}
\label{sec:eval-bench}

\begin{table*}[t]
\caption{Evaluation references in the \nBench{} reviewed resources, grouped by the question each helps answer (\secref{sec:eval-bench}). No resource combines several channels, a current view, and more than one accepted reading. \emph{Current view} is the chart state given to the interpreter.}
\label{tab:benchmarks}
\centering\footnotesize
\setlength{\tabcolsep}{4pt}
\renewcommand{\arraystretch}{1.08}
\begin{tabularx}{\textwidth}{@{}>{\raggedright\arraybackslash}p{0.166\textwidth}>{\raggedright\arraybackslash}p{0.153\textwidth}>{\raggedright\arraybackslash}p{0.123\textwidth}Y>{\raggedright\arraybackslash}p{0.154\textwidth}@{}}
\toprule
\textsf{\textbf{Resource}} & \textsf{\textbf{Input over time}} & \textsf{\textbf{Current view}} & \textsf{\textbf{What supplies the reference?}} & \textsf{\textbf{Other readings}} \\
\midrule
\multicolumn{5}{@{}l}{\textit{What does the analyst express?}} \\
\addlinespace[1.5pt]
\textbf{Quda}~\cite{fu2020quda}\newline 2020, preprint & Text\newline One request & None & \emph{Task.} Analysts write each query for an assigned task, then label every task it involves. Paraphrases inherit those labels. & None labeled \\
\addlinespace[3pt]
\textbf{NLV corpus}~\cite{srinivasan2021nlv}\newline 2021 & Text\newline One or more utterances & None & \emph{Operation.} Authors supply a target chart and code which details participants express. & None labeled \\
\midrule
\multicolumn{5}{@{}l}{\textit{What does interaction history contribute?}} \\
\addlinespace[1.5pt]
\textbf{ChartDialogs}~\cite{shao2020chartdialogs}\newline 2020 & Text\newline Dialogue turns & Specification and image & \emph{Operation.} A crowd operator's plot update gives one reference specification change. The input joins the instruction and any clarification turns since the previous update. & None labeled \\
\addlinespace[3pt]
\textbf{Ha et al.}~\cite{ha2023unified}\newline 2023 & Interaction logs\newline Action sequence & Marks and their attributes & \emph{Interest.} Logs give the next action. Assigned task attributes or researchers' coding of selections identify which attributes received attention. & None labeled \\
\midrule
\multicolumn{5}{@{}l}{\textit{Which alternative readings count as correct?}} \\
\addlinespace[1.5pt]
\textbf{Text2Analysis}~\cite{he2024text2analysis}\newline 2024, charts only & Text\newline One request & None & \emph{Operation.} An LLM helps rewrite queries. Existing annotated chart results supply compatible completions. & Other fields or chart types \\
\addlinespace[3pt]
\textbf{nvBench 2.0}~\cite{luo2025nvbench}\newline 2025 & Text\newline One request & None & \emph{Operation.} A solver enumerates valid charts. An LLM writes queries, and reviewers check flagged cases. & Other selections, transformations, encodings or chart types \\
\bottomrule
\end{tabularx}
\end{table*}

\begin{table*}[!t]
\caption{Cohort shares for the features compared in \secrefs{sec:framework}{sec:evaluation}. Cohorts differ most in what analysts supplied and how systems interpreted it (\q{1}--\q{2}), and by at most 6 points in the three \q{4} rows shown. The table covers \the\numexpr\nPre+\nLLM\relax{} systems with a computational interpreter. Each publication counts at most once per row and may appear in several rows. Indented rows use their parent row's count as the denominator. Shares are descriptive: cohort is confounded with period and channel (\secref{sec:method-coding}), and site and multistep rows largely follow from its definition.}
\label{tab:synthesis}
\centering\footnotesize
\renewcommand{\arraystretch}{1.0}
\definecolor{synInk}{HTML}{304C58}
\definecolor{synLight}{HTML}{83919A}
\definecolor{synGrid}{HTML}{CBD2D5}
\newcommand{\synunit}{1.17pt}
\newcommand{\synhead}[1]{\textsf{\textbf{#1}}}
\newcommand{\synaxis}{%
  \begin{tikzpicture}[x=\synunit,y=1pt,baseline=0pt]
    \path[use as bounding box] (-3,-1) rectangle (103,6);
    \foreach \tick in {0,50,100}{
      \node[font=\footnotesize,inner sep=0pt,anchor=base] at (\tick,0) {\tick\%};}
  \end{tikzpicture}}
\tikzset{
  syn pre/.style={circle,draw=synInk,fill=white,line width=.8pt,minimum size=4.45pt,inner sep=0pt,outer sep=0pt},
  syn llm/.style={diamond,fill=synInk,minimum size=4.55pt,inner sep=0pt,outer sep=0pt}}
\newcommand{\synkey}[1]{\tikz[baseline=-2.4pt]{\node[syn #1] at (0,0) {};}}
\newcommand{\synplot}[4]{%
  \begin{tikzpicture}[x=\synunit,y=1pt,baseline=-2.5pt]
    \path[use as bounding box] (-3,-4.1) rectangle (103,4.1);
    \foreach \tick in {0,50,100}{\draw[synGrid,line width=.4pt] (\tick,-4.0)--(\tick,4.0);}
    \ifnum#2>0\relax\coordinate (pre) at ({100*#1/#2},1.35);\fi
    \ifnum#4>0\relax\coordinate (llm) at ({100*#3/#4},-1.35);\fi
    \ifnum#2>0\relax
      \ifnum#4>0\relax\draw[synLight,line width=.85pt] (pre |- 0,0)--(llm |- 0,0);\fi
      \node[syn pre] at (pre) {};
    \fi
    \ifnum#4>0\relax\node[syn llm] at (llm) {};\fi
  \end{tikzpicture}}
\newcommand{\synpercent}[2]{\textbf{\ifnum#2>0\relax\the\numexpr#1*100/#2\relax\%\else--\fi}}
\newcommand{\synsection}[2]{\hyperref[#2]{#1~(Sec.~\ref*{#2})}}
\newcommand{\synissue}[2]{\hyperlink{openissue.#2}{#1~(\issue{#2})}}
\newcommand{\synrow}[7][\synsection]{%
  & \leavevmode#1{#2}{#3} & (#4/#5) & \synpercent{#4}{#5}
  & \synplot{#4}{#5}{#6}{#7} & \synpercent{#6}{#7} & (#6/#7) \\}
\newcommand{\synchild}[1]{\hspace*{0.95em}#1}
\newcommand{\syngroup}[3]{\multirow[t]{#1}{79pt}{\raggedright\q{#2}~\textbf{#3}}}
\begin{tabularx}{\textwidth}{@{}p{79pt}@{\hspace{8pt}}Y@{\hspace{6pt}}r@{\hspace{4pt}}r@{\hspace{11pt}}c@{\hspace{11pt}}r@{\hspace{4pt}}l@{}}
\toprule
\synhead{Review question} & \leavevmode\synhead{Documented feature}
& \multicolumn{2}{@{}c@{\hspace{11pt}}}{\synkey{pre}~\synhead{Pre-LLM}} & \synaxis
& \multicolumn{2}{@{}c@{}}{\synkey{llm}~\synhead{LLM-based}} \\
\midrule
\syngroup{3}{1}{What did analysts supply?}
\synrow{\Describe{} via speech or text}{sec:method-overview}{\nDescPre}{\nPre}{\nDescLLM}{\nLLM}
\synrow{\Enact{} via observed behavior}{sec:enacted-llm}{\nEnPre}{\nPre}{\nEnLLM}{\nLLM}
\synrow{\Specify{} supplies a constraint}{sec:mm-specify}{\nSpeKPre}{\nPre}{\nSpeKLLM}{\nLLM}
\midrule
\syngroup{5}{2}{How was the request interpreted?}
\synrow{Primary site is slot binding}{sec:mm-sites}{\nSiteBPre}{\nPre}{\nSiteBLLM}{\nLLM}
\synrow{Primary site is prompt serialization}{sec:mm-sites}{\nSiteSPre}{\nPre}{\nSiteSLLM}{\nLLM}
\synrow{Interprets an analytical goal}{sec:fw-levels}{\nGoalPre}{\nPre}{\nGoalLLM}{\nLLM}
\synrow{\synchild{Analyst stated that goal}}{sec:fw-levels}{\nGoalStatedPre}{\nGoalPre}{\nGoalStatedLLM}{\nGoalLLM}
\synrow{Represents intent in code}{sec:language-llm}{\nCodePre}{\nPre}{\nCodeLLM}{\nLLM}
\midrule
\syngroup{8}{3}{What could analysts inspect, repair, or authorize?}
\synrow{Shows the interpreted task or goal}{sec:acting-repr}{\nExpGPre}{\nPre}{\nExpGLLM}{\nLLM}
\synrow[\synissue]{\synchild{Analyst can edit it}}{5}{\nEdGPre}{\nExpGPre}{\nEdGLLM}{\nExpGLLM}
\synrow{Shows an interpreted constraint}{sec:acting-repr}{\nExpKPre}{\nPre}{\nExpKLLM}{\nLLM}
\synrow{Documents a control on a constraint}{sec:acting-repr}{\nEdKPre}{\nPre}{\nEdKLLM}{\nLLM}
\synrow{Shows a constraint without a control}{sec:acting-repr}{\nKShownNoEdPre}{\nPre}{\nKShownNoEdLLM}{\nLLM}
\synrow{Grades alternative readings}{sec:acting-repair}{\nProbPre}{\nPre}{\nProbLLM}{\nLLM}
\synrow{Asks the analyst for clarification}{sec:acting-repair}{\nClarPre}{\nPre}{\nClarLLM}{\nLLM}
\synrow{Executes multiple steps}{sec:acting-authority}{\nMstepPre}{\nPre}{\nMstepLLM}{\nLLM}
\midrule
\syngroup{3}{4}{Which reference was used?}
\synrow{No evaluation reference reported}{sec:evaluation}{\nNoMeasPre}{\nPre}{\nNoMeasLLM}{\nLLM}
\synrow{Uses the analyst's own account}{sec:eval-measures}{\nSelfRepPre}{\nPre}{\nSelfRepLLM}{\nLLM}
\synrow{Measures agreement with that account}{sec:eval-measures}{\nSelfRepMeasPre}{\nPre}{\nSelfRepMeasLLM}{\nLLM}
\bottomrule
\end{tabularx}
\end{table*}
\begin{table*}[t]
\caption{Five research challenges (\chal{1}--\chal{5}) arising from the eight open issues (\issue{1}--\issue{8}). Each row shows what the reviewed studies establish and proposes a test of the remaining question. Challenge and issue numbers link to their discussions.}
\label{tab:agenda}
\centering\footnotesize
\setlength{\tabcolsep}{5pt}
\renewcommand{\arraystretch}{1.1}
\begin{tabularx}{\textwidth}{@{}>{\raggedright\arraybackslash}p{0.232\textwidth}YY@{}}
\toprule
\textsf{\textbf{Challenge and open issues}} & \textsf{\textbf{Evidence from the reviewed work}} & \textsf{\textbf{Proposed test of progress}} \\
\midrule
\chalref{1}~\textbf{Ground referents and constraints}\newline \issueref{3}, \issueref{4}
 & Nexus's SQL kept a selection's filtering logic in most follow-ups but can turn a brushed interval into a value list~\cite{wang2026figures}. ShapeTalk exposes the predicates parsed from a description and the thresholds the model inferred for them~\cite{sun2026shapetalk}.
 & Add records or change the aggregation, then compare the selected records with those contributing to the result. Seed a wrong baseline and count how often analysts fix it with a display alone and with a control. \\
\addlinespace[5pt]
\chalref{2}~\textbf{Calibrate inferences from behavior and requests}\newline \issueref{1}
 & Competing Models retains several hypotheses about interest~\cite{monadjemi2021competing}. Zhou et al.\ check inferred focus against analysts' reports~\cite{zhou2021focus}.
 & Replay the same traces with and without a stated request. Compare the model's confidence with how often it matches the purpose analysts state. \\
\addlinespace[5pt]
\chalref{3}~\textbf{Show the interpretation and decide when to ask or act}\newline \issueref{5}, \issueref{6}
 & DataTone shows alternative readings~\cite{gao2015datatone}. NEXO lets analysts edit inferred fields~\cite{shahriari2026nexo}. PROVA-GT seeks approval before writing changes~\cite{zhou2026provagt}.
 & Show one reading as intent components, a plan, or code. For each clarification policy, count errors that reach execution and questions asked per task. \\
\addlinespace[5pt]
\chalref{4}~\textbf{Carry corrections across steps and sessions}\newline \issueref{2}, \issueref{7}
 & Data Formulator~2 preserves branches analysts can revisit~\cite{wang2025dataformulator2}. VIST5 retrieves stored input--action examples for similar requests~\cite{voigt2023vist5}.
 & Have the analyst withdraw a baseline. Check which other choices survive the correction and how often the withdrawn baseline returns in a later session. \\
\addlinespace[5pt]
\chalref{5}~\textbf{Check interpretations against analyst intent}\newline \issueref{8}
 & Among the \nSystems{} systems and studies, \nSelfRepMeasAll{} measure agreement with analysts' own accounts. Both benchmarks that credit alternatives take one text query without a current view (\tabref{tab:benchmarks}).
 & Record acceptable interpretations when the analyst makes the request. Remove one channel at a time and score the task or goal, referents, operation, and constraints separately. \\
\bottomrule
\end{tabularx}
\end{table*}

\tabref{tab:benchmarks} groups the \nBench{} resources by what their references test, from what the analyst expresses to which readings count as correct.

\textbf{What does the analyst express?} In Quda, analysts write queries for assigned low-level tasks and then label each query with every task it involves~\cite{fu2020quda}.
 In the NLV corpus, participants see a chart and write the request they would use to create it, sometimes in a sequence of utterances. At evaluation, those utterances go to the interpreter and the chart supplies the reference. The authors also record which fields, encodings, and aggregations participants mention, making it possible to distinguish an explicit choice from one the interpreter has to infer~\cite{srinivasan2021nlv}.

\textbf{What does interaction history contribute?} In ChartDialogs, a human operator updates the plot in response to each instruction. The plot specification, its image, and the exchange since the last update form the model's context. Even so, adding the image gave no significant exact-match gain with the best-performing tokenization~\cite{shao2020chartdialogs}. Ha et al.\ replay action logs from four exploration datasets and test next-action predictions against what the analyst did. To test which attributes received disproportionate attention, they use the assigned task in a directed search or researchers' coding of participants' selections~\cite{ha2023unified}.

\textbf{Which alternative readings count as correct?} For chart-generation requests that omit a field or chart type, Text2Analysis credits compatible completions drawn from existing annotated outputs (\secref{sec:language-ambiguity})~\cite{he2024text2analysis}. In nvBench~2.0, one utterance can support different choices of data, transformations, encodings, or chart types. A solver enumerates their valid charts~\cite{luo2025nvbench}.

Only ChartDialogs supplies an image of the current view, and it records one reference update per plot update, which can follow several clarification turns. The \nBenchQueryAlt{} resources that credit several readings both take a single text request. Kumar et al.'s test (\secref{sec:mm-indicate}) pairs speech and pointing with a changing display, but with one target per referring expression~\cite{kumar2022reference}. Evaluating several readings of a request that combines language with a selection remains open.

\subsection{Toward Evaluating Multimodal Intent}
\label{sec:eval-protocol}

The analyst in \figref{fig:framework} can change which days define normal operation. How could a study test whether the system's original baseline matched what she meant when she made the request?

\textbf{Episodes with contextual transitions.} Save the utterance, brushed intervals, sketch, and view at the time of the request. Pair ``compare these'' with different selections or aggregations, and perform the same selection for different purposes. Record previous commitments to distinguish valid reuse from a stale assumption.

\textbf{Sets of defensible interpretations.} Before revealing a result, ask which comparison days would count as normal, allowing several answers or none, so the reference records whether she had one reading in mind, accepted several, or had formed none. Record the system's chosen intervals and baseline, then score the components of Eq.~\ref{eq:intent} separately, noting which she stated and which the system inferred. If she accepts same-mode weekdays or all same-mode days and the system keeps both brushed intervals but uses the same weeks of the last cycle, the referent is right and the constraint wrong. If she had no preference, the test is whether the system showed its choice or asked.

\textbf{Channel and context ablation.} Remove, delay, shuffle, or contradict one source of evidence at a time. Keeping the utterance fixed while varying the brush tests reference binding. Holding the brush fixed while changing the earlier dialogue tests whether a comparison rule carries forward. An oracle condition that supplies the correct selection can distinguish failure to capture a gesture from failure to interpret it. State in advance what result would count against adding a channel.

\textbf{Repair and authority alongside success.} Record what the analyst had to re-express, which dependent results were rerun, and any action beyond the delegated scope. Measure clarification by the consequential uncertainty it removes and the effort to answer it.

\begin{takeaway}[Finding and open issue in evaluating intent understanding]
\small
\textbf{Finding.} The analyst's own account is the closest test of what she meant, yet only \nSelfRepMeasAll{} of \nSystems{} systems and studies measure agreement with it across requests or participants, and over 40\% (\nNoMeasAll{}) report no reference for the interpretation. Every own-account check since 2023 comes after the system's output, so none separates intent from acceptance.
\begin{issuelist}
  \item[\issueanchor{8}] \textbf{Is the interpretation checked against what the analyst meant?} No reviewed benchmark combines several channels, the current view, and more than one accepted reading of the request.
\end{issuelist}
\end{takeaway}

\section{\texorpdfstring{Before and After LLMs}{Before and After LLMs}}
\label{sec:synthesis}

\tabref{tab:synthesis} compares the two cohorts on the four questions. They differ most in what analysts supply and how the request is interpreted (\q{1}--\q{2}).
Evaluation differs least: the cohorts are close on whether a study reports any reference for the interpretation (\nNoMeasPre{} of \nPre{} and \nNoMeasLLM{} of \nLLM{} report none) and whether it checks the analyst's own account. In short, LLM-based systems widen what analysts can ask (language, \the\numexpr\nDescLLM*100/\nLLM\relax\% against \the\numexpr\nDescPre*100/\nPre\relax\%; code, \the\numexpr\nCodeLLM*100/\nLLM\relax\% against \the\numexpr\nCodePre*100/\nPre\relax\%) more than what they can change (a control on a constraint, \the\numexpr\nEdKLLM*100/\nLLM\relax\% against \the\numexpr\nEdKPre*100/\nPre\relax\%), and studies check no more often. We read this as a shift of effort from specifying to verifying: a prompt accepts requests no grammar anticipated and fills what the analyst left open, so she must check how it was filled. Flexible expression does not by itself close the interpretation gap. The comparison is between interpreter mechanisms in this corpus, not a measured change over time (\secref{sec:method-coding}).

\textbf{What differs in expression and interpretation (\q{1}--\q{2}).} Nearly every LLM-based system accepts language, and few read behavior (\secref{sec:enacted-llm}). Where evidence meets also changes what the analyst must verify. Slot binding, the most common pre-LLM site, can keep a brush tied to the selected records. Most LLM-based systems serialize evidence into a prompt, where the LLM must carry it into the query. The \nSiteLLLM{} that use representation linking keep the binding explicit (\secref{sec:mm-sites}). In LLM-based systems, language supplies a constraint in \nKDescLLM{}, the system in \nKSysLLM{}, and structured controls in only \nSpeKLLM{} (\secref{sec:mm-specify}).
Only LLM-based systems interpret a goal (\nGoalLLM{} of \nLLM{}), but in \nGoalStatedLLM{} the analyst stated it (\secref{sec:fw-levels}), which shows what she can now express more than what systems infer.

\textbf{Inspection differs more than evaluation (\q{3}--\q{4}).} LLM-based systems more often show a constraint (\nExpKLLM{} of \nLLM{}, against \nExpKPre{} of \nPre{}) and the task or goal (\nExpGLLM{} of \nLLM{}, against \nExpGPre{} of \nPre{}) but document a control on only \nEdKLLM{} of the \nExpKLLM{} and \nEdGLLM{} of the \nExpGLLM{} (\secref{sec:acting-repr}, \issueref{5}). Clarification and own-account checks are uncommon in both cohorts, but no LLM-based check asked analysts to state what they meant, as \nSelfRepStatedPre{} of the \nSelfRepPre{} pre-LLM checks did, all before 2023 (\secref{sec:eval-measures}).

\textbf{Uncertainty and authority.} Graded readings are rare: \nProbPre{} pre-LLM systems, \nProbEnPre{} of which read behavior~\cite{monadjemi2021competing}, and \nProbLLM{} LLM-based system~\cite{lee2026whosthatplayer}. Of the \nActingAll{} multistep systems, all agentic by definition, \nApprNoneAll{} document no approval step (\secref{sec:acting-authority}).

\section{Research Agenda}
\label{sec:agenda}

The eight open issues in \secrefs{sec:enacted}{sec:evaluation} share one theme: the system's interpretation is often hard to inspect, repair, or check against what the analyst meant. Together with what both cohorts lack (\secref{sec:synthesis}), they motivate the five challenges in \tabref{tab:agenda}, which lists evidence and a test for each. By the four states of \secref{sec:intro}, \chalref{1}--\chalref{2} concern what the evidence can establish, \chalref{3}--\chalref{4} how an interpretation is adopted and kept, and \chalref{5} how it is checked against what was intended.

\begingroup
\clubpenalties 2 10000 0\relax 
\textbf{\chalanchor{1}~Ground referents and constraints.} A brush can identify a set of records precisely, yet a prompt leaves the LLM to carry them into the query (\issueref{3}). The word ``normal'' leaves the baseline open, and a brush seldom settles it, yet \nKShownNoEdLLM{} of the \nExpKLLM{} LLM-based systems that show a constraint document no control to change it (\issueref{4}). In ZipLine, a second selected subgraph can replace the rest of the graph as the baseline~\cite{vink2026zipline}. Which bindings should survive a change of aggregation? When an analyst names and brushes the same interval, can the two signals reveal a mismatch? Which comparison standards can a second selection or domain context supply? Because a model can read one request differently across runs, or name a referent the data lack, tests should repeat requests.

\textbf{\chalanchor{2}~Calibrate inferences from behavior and requests.} Few LLM-based systems read behavior (\nEnLLM{} of \nLLM{}), and only \nProbLLM{} of the \nLLM{} grades alternative readings, within a single turn (\secref{sec:synthesis}). A trace can show what an analyst explored while leaving the purpose open (\issueref{1}).
Competing Models retains several hypotheses when the trace does not distinguish them~\cite{monadjemi2021competing}. Assistants such as ProactiveVA and Intelligent Drill-Down risk treating an abandoned inquiry as current~\cite{zhao2026proactiveva,zheng2026intelligent}. When should behavior change the interpretation of a request, and when should the system ask the analyst to confirm an inferred interest? What can each channel establish, and when do two channels leave a single reading? Inferring purpose from gaze or logs also calls for the analyst's consent.

\textbf{\chalanchor{3}~Show the interpretation and decide when to ask or act.} LLM-based systems show the interpreted task or goal ($g$) more often than pre-LLM systems, yet only \nEdGLLM{} of the \nExpGLLM{} that show it let analysts edit it (\issueref{5}). A visible plan may still leave a baseline implicit (\secref{sec:acting-repr}). Do analysts catch errors earlier with the components of Eq.~\ref{eq:intent} than with a plan or code? Which decisions can be delegated in advance and which need approval in context (\issueref{6})? Asking presumes an answer: an unformed choice needs alternatives, a delegated one a shown default (\secref{sec:acting-repair}). Can a system tell them apart?

\textbf{\chalanchor{4}~Carry corrections across steps and sessions.} Most LLM-based systems carry an interpretation across steps (\nEpiLLM{} of \nLLM{}), yet follow-ups remain difficult even with earlier context~\cite{li2024inferring,hong2023aithreads}. A correction should update dependent results and keep other commitments (\issueref{2}). A baseline tried on one branch is not a preference for later sessions (\issueref{7}). Memory could label candidate, adopted, and superseded interpretations (\secref{sec:acting-repair}) and separate observed actions from model summaries (\secref{sec:fw-context}). After a goal change, what should be kept, summarized, or invalidated?

\textbf{\chalanchor{5}~Check interpretations against analyst intent.} Brossier et al.\ find no benchmark for interaction with LLM-based visualization~\cite{brossier2026}, and Luong and Nguyen call for several valid charts per query~\cite{luong2026}. A multimodal benchmark could also pair changes in context with component-level references, then vary one channel or context source at a time (\secref{sec:eval-protocol}). Its references should record one intended reading, several acceptable ones, or an unformed part. Asking analysts what they meant when making the request and again after repair can separate a misunderstanding from a change of mind (\issueref{8}). For which operations does another channel help enough to justify the effort? Do interpretation scores predict whether analysts notice errors and reach more valid conclusions?
\par\endgroup

\section{Conclusion}
\label{sec:conclusion}

A brush can identify two peaks more precisely than words, yet leave open which days should count as normal.
A predefined slot can preserve a selection while limiting the operations available; a prompt can describe a new operation but leaves the LLM to carry a selection into the query it writes. LLM-based systems in this corpus more often show a constraint, such as the baseline behind ``normal,'' without a control to change it. Few studies measure agreement with the analyst's own account, and a final chart cannot show whether the system read the request correctly or the analyst fixed it.

We suggest three practices for designers and evaluators. First, keep a selection as a reference to records, whatever the integration site, so the analyst can trace it through filters and aggregation; representation linking shows that an LLM pipeline can keep such a binding explicit. Second, show the constraints that decide the answer, such as a baseline, threshold, or tolerance, as objects the analyst can edit rather than as text in a plan or code; where repair must go through language, scope it to the component it concerns. Third, check an interpretation component by component against what the analyst says she meant before she sees the system's reading, and report interpretation correctness separately from interaction quality and outcome. LLM-based systems accept a wider range of requests and, we argue, move the analyst's effort from specifying to verifying. Modeling multimodal intent is thus more than translating inputs into operations: a system must establish what the evidence supports, mark what remains open, help the analyst form what she has not decided, and let her see and fix what it understood before she adopts it. Studies must check that reading against what she meant.

\section*{Acknowledgments}
This research is supported in part by the National Science Foundation under Grant No.~IIS-2427770, and CITRIS and the Banatao Institute at the University of California. GPT Astra~6.2 and Claude Opus~5.5 assisted with screening and coding (\secref{sec:method-coding}); in writing, they helped edit for clarity and language. The authors verified all codes and are responsible for the content.

\clearpage
\newcommand{\etalchar}[1]{$^{#1}$}

\onecolumn
\appendix
\setlength{\intextsep}{6pt plus 1pt minus 1pt}
\section{Reading the Coded Corpus}
\label{app:matrix}

\tabref{tab:matrix} extends \tabref{tab:representative} to all \nSystems{} systems and studies. A filled dot (\yes) marks a documented feature and a pale dot (\no) marks missing evidence. Several codes can apply to one work. The last row totals the works marked in each dot column. \tabref{tab:benchmarks} lists the benchmarks.

\begingroup
\setlength{\multicolsep}{5pt}
\begin{multicols}{2}
\raggedcolumns
\setlength{\parindent}{0pt}
\setlength{\parskip}{3pt}
\textbf{Work, Year, and Era.} Year gives the two-digit publication year. Era gives the interpreter's mechanism class (\matrixerakey). An open square (\textcolor{black!60}{$\square$}) means no computational interpreter. After a name, $^{*}$ marks a preprint, workshop paper, or extended abstract.

\textbf{Channel and Context.} \Describe{} uses text (Tx) or speech (Sp). In, De, Sf, and En mark \Indicate{}, \Depict{}, \Specify{}, and \Enact{}. Context includes data (Da), view structure (Vs) or image (Vi), dialogue (Hd) or interaction history (Hi), domain knowledge (Do), and user information (Us).

\textbf{Level, Integration, and Site.} I, O, T, and G mark the levels a system interprets: interest, operation, task, and goal. The \hyperref[sec:fw-integration]{CARE} codes mark equivalent channels (Eq), assigned roles (As), complementary inputs (Co), or redundant inputs (Re). IE marks enacted and communicative evidence used together. Site records how evidence is combined (\tabref{tab:sites}). B is slot binding, L representation linking, S serialization, F native fusion, and M model update. A dash means no computational interpreter.

\textbf{Ambiguity and Response.} Df marks defaults, Al alternatives or widgets, Cl clarification, and Pr graded alternative readings. Responses include executing a view change or answering (Ex), recommending, guiding, or retrieving evidence (Rc), steering a model (St), offering help proactively (Pa), and multistep execution (Ms).

\columnbreak
\textbf{Evaluation (Ev.) and References (Meas.).} Hs marks a human study (lab, crowd, field, expert, or Wizard of Oz). Meas.\ identifies the evidence used to assess intent. S denotes the analyst's own account or confirmation, A an annotation, P perceived understanding, B behavior prediction, and U simulated feedback.

\textbf{Representation (Rep.).} Sh lists interpreted components shown beyond the final output, and Ed those the analyst can edit. The letters denote referents ($r$), operation ($o$), constraints ($k$), and task or goal ($g$).

\textbf{Constraint Source ($k$ from).} Constraints can come from Describe (D), Indicate (I), Depict (P), Specify (S), Enact (E), context (C), or the system (Y). In Qetch, \textsf{PSY} joins the relative placement of several sketches, a specified amplitude bound, and the matcher's default tolerances (\secref{sec:mm-depict}).

\textbf{Works Behind Three Counts.} A selection (In) supplies the referent in every system that accepts one except TimeSearcher, \mbox{VizAssist}, and WaitGPT (\secrefs{sec:mm-components}{sec:mm-sites}). Of the works marked \textsf{S} under Meas., \nSelfRepMeasAll{} measure agreement across requests or participants: Dou et al., Articulate, the ForceSPIRE study, Kodagoda et~al., Qetch, Tory \& Setlur, Zhou et al., Wall et al.\ (2022), XNLI, \mbox{DeepConnect}, and PoseForge. Analysts stated what they meant in the first eight of these except Qetch, and in Setlur \& Tory (\secref{sec:eval-measures}).
\end{multicols}
\endgroup

\begin{table*}[!htp]
\renewcommand{\sfdefault}{qhv}
\centering\fontsize{7.1}{9.7}\selectfont
\setlength{\tabcolsep}{0pt}\renewcommand{\arraystretch}{1.06}
\caption{All \nSystems{} systems and empirical studies, grouped by the first of Secs.~5--9 that cites each work (or, for works not cited there, by their channels) and ordered by year. Section numbers link to the discussions.}\label{tab:matrix}
\begin{tabular}{@{}>{\raggedright\arraybackslash}p{120pt}@{\hspace{2pt}}>{\raggedleft\arraybackslash}p{14pt}@{\hspace{3pt}}>{\centering\arraybackslash}p{11pt}@{\hspace{2.5pt}}>{\centering\arraybackslash}p{6.9pt}@{}>{\centering\arraybackslash}p{6.9pt}@{}>{\centering\arraybackslash}p{6.9pt}@{}>{\centering\arraybackslash}p{6.9pt}@{}>{\centering\arraybackslash}p{6.9pt}@{}>{\centering\arraybackslash}p{6.9pt}@{\hspace{6pt}}>{\centering\arraybackslash}p{6.9pt}@{}>{\centering\arraybackslash}p{6.9pt}@{}>{\centering\arraybackslash}p{6.9pt}@{}>{\centering\arraybackslash}p{6.9pt}@{}>{\centering\arraybackslash}p{6.9pt}@{}>{\centering\arraybackslash}p{6.9pt}@{}>{\centering\arraybackslash}p{6.9pt}@{\hspace{6pt}}>{\centering\arraybackslash}p{6.9pt}@{}>{\centering\arraybackslash}p{6.9pt}@{}>{\centering\arraybackslash}p{6.9pt}@{}>{\centering\arraybackslash}p{6.9pt}@{\hspace{6pt}}>{\centering\arraybackslash}p{6.9pt}@{}>{\centering\arraybackslash}p{6.9pt}@{}>{\centering\arraybackslash}p{6.9pt}@{}>{\centering\arraybackslash}p{6.9pt}@{}>{\centering\arraybackslash}p{6.9pt}@{\hspace{6pt}}>{\centering\arraybackslash}p{6.9pt}@{}>{\centering\arraybackslash}p{6.9pt}@{}>{\centering\arraybackslash}p{6.9pt}@{}>{\centering\arraybackslash}p{6.9pt}@{\hspace{6pt}}>{\centering\arraybackslash}p{6.9pt}@{}>{\centering\arraybackslash}p{6.9pt}@{}>{\centering\arraybackslash}p{6.9pt}@{}>{\centering\arraybackslash}p{6.9pt}@{}>{\centering\arraybackslash}p{6.9pt}@{\hspace{6pt}}>{\centering\arraybackslash}p{6.9pt}@{\hspace{6pt}}>{\centering\arraybackslash}p{10pt}@{\hspace{3pt}}>{\centering\arraybackslash}p{19.5pt}@{\hspace{3pt}}>{\centering\arraybackslash}p{15pt}@{\hspace{3pt}}>{\centering\arraybackslash}p{14pt}@{\hspace{1pt}}>{\centering\arraybackslash}p{20pt}@{}}
\toprule
& & & \multicolumn{6}{c}{\makebox[0pt][c]{\textbf{Channel}}} & \multicolumn{7}{c}{\makebox[0pt][c]{\textbf{Context}}} & \multicolumn{4}{c}{\makebox[0pt][c]{\textbf{Level}}} & \multicolumn{5}{c}{\makebox[0pt][c]{\textbf{Integration}}} & \multicolumn{4}{c}{\makebox[0pt][c]{\textbf{Ambiguity}}} & \multicolumn{5}{c}{\makebox[0pt][c]{\textbf{Response}}} & \makebox[0pt][c]{\textbf{Ev.}} & \makebox[0pt][c]{\textbf{Site}} & \makebox[0pt][c]{\textbf{Meas.}} & \multicolumn{2}{c}{\textbf{Rep.}} & \textbf{$k$} \\
\bottomrule
\end{tabular}
\end{table*}
\clearpage
\begin{table*}[!htp]
\renewcommand{\sfdefault}{qhv}
\centering\fontsize{7.1}{9.7}\selectfont
\setlength{\tabcolsep}{0pt}\renewcommand{\arraystretch}{1.06}
\renewcommand{\theHtable}{\arabic{table}.part2}\addtocounter{table}{-1}\caption{Coded systems and studies (continued). Appendix~\ref{app:matrix} gives the column key.}
\begin{tabular}{@{}>{\raggedright\arraybackslash}p{120pt}@{\hspace{2pt}}>{\raggedleft\arraybackslash}p{14pt}@{\hspace{3pt}}>{\centering\arraybackslash}p{11pt}@{\hspace{2.5pt}}>{\centering\arraybackslash}p{6.9pt}@{}>{\centering\arraybackslash}p{6.9pt}@{}>{\centering\arraybackslash}p{6.9pt}@{}>{\centering\arraybackslash}p{6.9pt}@{}>{\centering\arraybackslash}p{6.9pt}@{}>{\centering\arraybackslash}p{6.9pt}@{\hspace{6pt}}>{\centering\arraybackslash}p{6.9pt}@{}>{\centering\arraybackslash}p{6.9pt}@{}>{\centering\arraybackslash}p{6.9pt}@{}>{\centering\arraybackslash}p{6.9pt}@{}>{\centering\arraybackslash}p{6.9pt}@{}>{\centering\arraybackslash}p{6.9pt}@{}>{\centering\arraybackslash}p{6.9pt}@{\hspace{6pt}}>{\centering\arraybackslash}p{6.9pt}@{}>{\centering\arraybackslash}p{6.9pt}@{}>{\centering\arraybackslash}p{6.9pt}@{}>{\centering\arraybackslash}p{6.9pt}@{\hspace{6pt}}>{\centering\arraybackslash}p{6.9pt}@{}>{\centering\arraybackslash}p{6.9pt}@{}>{\centering\arraybackslash}p{6.9pt}@{}>{\centering\arraybackslash}p{6.9pt}@{}>{\centering\arraybackslash}p{6.9pt}@{\hspace{6pt}}>{\centering\arraybackslash}p{6.9pt}@{}>{\centering\arraybackslash}p{6.9pt}@{}>{\centering\arraybackslash}p{6.9pt}@{}>{\centering\arraybackslash}p{6.9pt}@{\hspace{6pt}}>{\centering\arraybackslash}p{6.9pt}@{}>{\centering\arraybackslash}p{6.9pt}@{}>{\centering\arraybackslash}p{6.9pt}@{}>{\centering\arraybackslash}p{6.9pt}@{}>{\centering\arraybackslash}p{6.9pt}@{\hspace{6pt}}>{\centering\arraybackslash}p{6.9pt}@{\hspace{6pt}}>{\centering\arraybackslash}p{10pt}@{\hspace{3pt}}>{\centering\arraybackslash}p{19.5pt}@{\hspace{3pt}}>{\centering\arraybackslash}p{15pt}@{\hspace{3pt}}>{\centering\arraybackslash}p{14pt}@{\hspace{1pt}}>{\centering\arraybackslash}p{20pt}@{}}
\toprule
& & & \multicolumn{6}{c}{\makebox[0pt][c]{\textbf{Channel}}} & \multicolumn{7}{c}{\makebox[0pt][c]{\textbf{Context}}} & \multicolumn{4}{c}{\makebox[0pt][c]{\textbf{Level}}} & \multicolumn{5}{c}{\makebox[0pt][c]{\textbf{Integration}}} & \multicolumn{4}{c}{\makebox[0pt][c]{\textbf{Ambiguity}}} & \multicolumn{5}{c}{\makebox[0pt][c]{\textbf{Response}}} & \makebox[0pt][c]{\textbf{Ev.}} & \makebox[0pt][c]{\textbf{Site}} & \makebox[0pt][c]{\textbf{Meas.}} & \multicolumn{2}{c}{\textbf{Rep.}} & \textbf{$k$} \\
\bottomrule
\end{tabular}
\end{table*}
\clearpage
\begin{table*}[!htp]
\renewcommand{\sfdefault}{qhv}
\centering\fontsize{7.1}{9.7}\selectfont
\setlength{\tabcolsep}{0pt}\renewcommand{\arraystretch}{1.06}
\renewcommand{\theHtable}{\arabic{table}.part3}\addtocounter{table}{-1}\caption{Coded systems and studies (continued). Appendix~\ref{app:matrix} gives the column key.}
\begin{tabular}{@{}>{\raggedright\arraybackslash}p{120pt}@{\hspace{2pt}}>{\raggedleft\arraybackslash}p{14pt}@{\hspace{3pt}}>{\centering\arraybackslash}p{11pt}@{\hspace{2.5pt}}>{\centering\arraybackslash}p{6.9pt}@{}>{\centering\arraybackslash}p{6.9pt}@{}>{\centering\arraybackslash}p{6.9pt}@{}>{\centering\arraybackslash}p{6.9pt}@{}>{\centering\arraybackslash}p{6.9pt}@{}>{\centering\arraybackslash}p{6.9pt}@{\hspace{6pt}}>{\centering\arraybackslash}p{6.9pt}@{}>{\centering\arraybackslash}p{6.9pt}@{}>{\centering\arraybackslash}p{6.9pt}@{}>{\centering\arraybackslash}p{6.9pt}@{}>{\centering\arraybackslash}p{6.9pt}@{}>{\centering\arraybackslash}p{6.9pt}@{}>{\centering\arraybackslash}p{6.9pt}@{\hspace{6pt}}>{\centering\arraybackslash}p{6.9pt}@{}>{\centering\arraybackslash}p{6.9pt}@{}>{\centering\arraybackslash}p{6.9pt}@{}>{\centering\arraybackslash}p{6.9pt}@{\hspace{6pt}}>{\centering\arraybackslash}p{6.9pt}@{}>{\centering\arraybackslash}p{6.9pt}@{}>{\centering\arraybackslash}p{6.9pt}@{}>{\centering\arraybackslash}p{6.9pt}@{}>{\centering\arraybackslash}p{6.9pt}@{\hspace{6pt}}>{\centering\arraybackslash}p{6.9pt}@{}>{\centering\arraybackslash}p{6.9pt}@{}>{\centering\arraybackslash}p{6.9pt}@{}>{\centering\arraybackslash}p{6.9pt}@{\hspace{6pt}}>{\centering\arraybackslash}p{6.9pt}@{}>{\centering\arraybackslash}p{6.9pt}@{}>{\centering\arraybackslash}p{6.9pt}@{}>{\centering\arraybackslash}p{6.9pt}@{}>{\centering\arraybackslash}p{6.9pt}@{\hspace{6pt}}>{\centering\arraybackslash}p{6.9pt}@{\hspace{6pt}}>{\centering\arraybackslash}p{10pt}@{\hspace{3pt}}>{\centering\arraybackslash}p{19.5pt}@{\hspace{3pt}}>{\centering\arraybackslash}p{15pt}@{\hspace{3pt}}>{\centering\arraybackslash}p{14pt}@{\hspace{1pt}}>{\centering\arraybackslash}p{20pt}@{}}
\toprule
& & & \multicolumn{6}{c}{\makebox[0pt][c]{\textbf{Channel}}} & \multicolumn{7}{c}{\makebox[0pt][c]{\textbf{Context}}} & \multicolumn{4}{c}{\makebox[0pt][c]{\textbf{Level}}} & \multicolumn{5}{c}{\makebox[0pt][c]{\textbf{Integration}}} & \multicolumn{4}{c}{\makebox[0pt][c]{\textbf{Ambiguity}}} & \multicolumn{5}{c}{\makebox[0pt][c]{\textbf{Response}}} & \makebox[0pt][c]{\textbf{Ev.}} & \makebox[0pt][c]{\textbf{Site}} & \makebox[0pt][c]{\textbf{Meas.}} & \multicolumn{2}{c}{\textbf{Rep.}} & \textbf{$k$} \\
\bottomrule
\end{tabular}
\end{table*}


\begin{thebibliography}{\uppercase{HSNEA26}}

\bibitem[ADW26]{ai2026hilsva}
\textsc{Ai K., Do P.~P., Wang C.}:
\newblock {HiLSVA}: Design and evaluation of a human-in-the-loop agentic system
  for scientific visualization.
\newblock \emph{IEEE Transactions on Visualization and Computer Graphics (in
  press)} (2026).
\newblock IEEE VIS 2026.

\bibitem[AES05]{amar2005lowlevel}
\textsc{Amar R., Eagan J., Stasko J.}:
\newblock Low-level components of analytic activity in information
  visualization.
\newblock In \emph{IEEE Symposium on Information Visualization (InfoVis 2005)}
  (2005), pp.~111--117.
\newblock \href {https://doi.org/10.1109/INFVIS.2005.1532136}
  {\path{doi:10.1109/INFVIS.2005.1532136}}.

\bibitem[AJ17]{alam2017gaze}
\textsc{Alam S.~S., Jianu R.}:
\newblock Analyzing eye-tracking information in visualization and data space:
  From where on the screen to what on the screen.
\newblock \emph{IEEE Transactions on Visualization and Computer Graphics 23}, 5
  (2017), 1492--1505.
\newblock \href {https://doi.org/10.1109/TVCG.2016.2535340}
  {\path{doi:10.1109/TVCG.2016.2535340}}.

\bibitem[AWV{\etalchar{*}}19]{amershi2019guidelines}
\textsc{Amershi S., Weld D., Vorvoreanu M., Fourney A., Nushi B., Collisson P.,
  Suh J., Iqbal S., Bennett P.~N., Inkpen K., Teevan J., Kikin-Gil R., Horvitz
  E.}:
\newblock Guidelines for human-{AI} interaction.
\newblock In \emph{Proceedings of the 2019 CHI Conference on Human Factors in
  Computing Systems (CHI)} (2019), pp.~1--13.
\newblock \href {https://doi.org/10.1145/3290605.3300233}
  {\path{doi:10.1145/3290605.3300233}}.

\bibitem[BCS16]{battle2016prefetching}
\textsc{Battle L., Chang R., Stonebraker M.}:
\newblock Dynamic prefetching of data tiles for interactive visualization.
\newblock In \emph{Proceedings of the 2016 International Conference on
  Management of Data ({SIGMOD})} (2016), pp.~1363--1375.
\newblock \href {https://doi.org/10.1145/2882903.2882919}
  {\path{doi:10.1145/2882903.2882919}}.

\bibitem[BFN24]{bian2024neuralsi}
\textsc{Bian Y., Faust R., North C.}:
\newblock {NeuralSI}: Neural design of semantic interaction for interactive
  deep learning.
\newblock arXiv preprint, 2024.
\newblock arXiv:2402.17178.

\bibitem[BGV16]{bouali2016vizassist}
\textsc{Bouali F., Guettala A., Venturini G.}:
\newblock {VizAssist}: An interactive user assistant for visual data mining.
\newblock \emph{The Visual Computer 32}, 11 (2016), 1447--1463.
\newblock \href {https://doi.org/10.1007/s00371-015-1132-9}
  {\path{doi:10.1007/s00371-015-1132-9}}.

\bibitem[BH19]{battle2019characterizing}
\textsc{Battle L., Heer J.}:
\newblock Characterizing exploratory visual analysis: A literature review and
  evaluation of analytic provenance in {Tableau}.
\newblock \emph{Computer Graphics Forum 38}, 3 (2019), 145--159.
\newblock \href {https://doi.org/10.1111/cgf.13678}
  {\path{doi:10.1111/cgf.13678}}.

\bibitem[BIS{\etalchar{*}}26]{brossier2026}
\textsc{Brossier M., Isenberg T., Sch{\"o}nborn K., Unger J., Romero M.,
  Bj{\"o}rklund J., Ynnerman A., Besan{\c{c}}on L.}:
\newblock State of the art of {LLM}-enabled interaction with visualization.
\newblock arXiv preprint, 2026.
\newblock arXiv:2601.14943.

\bibitem[BLBC12]{brown2012disfunction}
\textsc{Brown E.~T., Liu J., Brodley C.~E., Chang R.}:
\newblock {Dis-Function}: Learning distance functions interactively.
\newblock In \emph{2012 {IEEE} Conference on Visual Analytics Science and
  Technology ({VAST})} (2012), pp.~83--92.
\newblock \href {https://doi.org/10.1109/VAST.2012.6400486}
  {\path{doi:10.1109/VAST.2012.6400486}}.

\bibitem[BLC{\etalchar{*}}11]{browne2011sketchvis}
\textsc{Browne J., Lee B., Carpendale S., Henry~Riche N., Sherwood T.}:
\newblock Data analysis on interactive whiteboards through sketch-based
  interaction.
\newblock In \emph{Proceedings of the ACM International Conference on
  Interactive Tabletops and Surfaces (ITS)} (2011), pp.~154--157.
\newblock \href {https://doi.org/10.1145/2076354.2076383}
  {\path{doi:10.1145/2076354.2076383}}.

\bibitem[BM13]{brehmer2013tasks}
\textsc{Brehmer M., Munzner T.}:
\newblock A multi-level typology of abstract visualization tasks.
\newblock \emph{IEEE Transactions on Visualization and Computer Graphics 19},
  12 (2013), 2376--2385.
\newblock \href {https://doi.org/10.1109/TVCG.2013.124}
  {\path{doi:10.1109/TVCG.2013.124}}.

\bibitem[BN21]{bian2021deepsi}
\textsc{Bian Y., North C.}:
\newblock {DeepSI}: Interactive deep learning for semantic interaction.
\newblock In \emph{Proceedings of the 26th International Conference on
  Intelligent User Interfaces ({IUI})} (2021), pp.~197--207.
\newblock \href {https://doi.org/10.1145/3397481.3450670}
  {\path{doi:10.1145/3397481.3450670}}.

\bibitem[Bol80]{bolt1980put}
\textsc{Bolt R.~A.}:
\newblock ``{Put-that-there}'': Voice and gesture at the graphics interface.
\newblock In \emph{Proceedings of the 7th Annual Conference on Computer
  Graphics and Interactive Techniques (SIGGRAPH)} (1980), pp.~262--270.
\newblock \href {https://doi.org/10.1145/800250.807503}
  {\path{doi:10.1145/800250.807503}}.

\bibitem[BWN19]{bian2020deepva}
\textsc{Bian Y., Wenskovitch J., North C.}:
\newblock {DeepVA}: Bridging cognition and computation through semantic
  interaction and deep learning.
\newblock In \emph{2019 IEEE Workshop on Machine Learning from User Interaction
  for Visualization and Analytics (MLUI)} (2019), pp.~1--10.
\newblock \href {https://doi.org/10.1109/MLUI52769.2019.10075565}
  {\path{doi:10.1109/MLUI52769.2019.10075565}}.

\bibitem[BWS26]{bromley2026here}
\textsc{Bromley D., Wang D., Setlur V.}:
\newblock From `here' to `there': Exploring proximity semantics in multimodal
  data exploration.
\newblock In \emph{{\mbox{EuroVis}} 2026 -- Short Papers} (2026), By{\v{s}}ka
  J., Ottley A., Waldner M., (Eds.).
\newblock \href {https://doi.org/10.2312/evs.20261008}
  {\path{doi:10.2312/evs.20261008}}.

\bibitem[CB91]{clark1991grounding}
\textsc{Clark H.~H., Brennan S.~E.}:
\newblock Grounding in communication.
\newblock In \emph{Perspectives on Socially Shared Cognition}, Resnick L.~B.,
  Levine J.~M., Teasley S.~D., (Eds.). American Psychological Association,
  1991, pp.~127--149.
\newblock \href {https://doi.org/10.1037/10096-006}
  {\path{doi:10.1037/10096-006}}.

\bibitem[CGH{\etalchar{*}}01]{cox2001multimodal}
\textsc{Cox K., Grinter R.~E., Hibino S.~L., Jagadeesan L.~J., Mantilla D.}:
\newblock A multi-modal natural language interface to an information
  visualization environment.
\newblock \emph{International Journal of Speech Technology 4}, 3--4 (2001),
  297--314.
\newblock \href {https://doi.org/10.1023/A:1011368926479}
  {\path{doi:10.1023/A:1011368926479}}.

\bibitem[CGM19]{ceneda2019review}
\textsc{Ceneda D., Gschwandtner T., Miksch S.}:
\newblock A review of guidance approaches in visual data analysis: A multifocal
  perspective.
\newblock \emph{Computer Graphics Forum 38}, 3 (2019), 861--879.
\newblock \href {https://doi.org/10.1111/cgf.13730}
  {\path{doi:10.1111/cgf.13730}}.

\bibitem[CJC{\etalchar{*}}26]{cho2026featuredriven}
\textsc{Cho A., Jeon H., Choe K., Park S., Seo J.}:
\newblock Toward more explainable nonlinear dimensionality reduction: A
  feature-driven interaction approach.
\newblock \emph{IEEE Transactions on Visualization and Computer Graphics 32}, 2
  (2026), 1835--1849.
\newblock \href {https://doi.org/10.1109/TVCG.2025.3622114}
  {\path{doi:10.1109/TVCG.2025.3622114}}.

\bibitem[Cla16]{clark2016depicting}
\textsc{Clark H.~H.}:
\newblock Depicting as a method of communication.
\newblock \emph{Psychological Review 123}, 3 (2016), 324--347.
\newblock \href {https://doi.org/10.1037/rev0000026}
  {\path{doi:10.1037/rev0000026}}.

\bibitem[CMH{\etalchar{*}}21]{chowdhury2021designing}
\textsc{Chowdhury I., Moeid A., Hoque E., Kabir M.~A., Hossain M.~S., Islam
  M.~M.}:
\newblock Designing and evaluating multimodal interactions for facilitating
  visual analysis with dashboards.
\newblock \emph{IEEE Access 9} (2021), 60--71.
\newblock \href {https://doi.org/10.1109/ACCESS.2020.3046623}
  {\path{doi:10.1109/ACCESS.2020.3046623}}.

\bibitem[CNS{\etalchar{*}}95]{coutaz1995care}
\textsc{Coutaz J., Nigay L., Salber D., Blandford A., May J., Young R.~M.}:
\newblock Four easy pieces for assessing the usability of multimodal
  interaction: The {CARE} properties.
\newblock In \emph{Human--Computer Interaction: {INTERACT}'95} (1995),
  pp.~115--120.
\newblock \href {https://doi.org/10.1007/978-1-5041-2896-4_19}
  {\path{doi:10.1007/978-1-5041-2896-4_19}}.

\bibitem[CSMD26]{ceccarini2026}
\textsc{Ceccarini C., Salomoni P., Mirri S., Delnevo G.}:
\newblock A systematic literature review of {LLM}-based data visualization.
\newblock \emph{Discover Artificial Intelligence 6} (2026).
\newblock Article 1246.
\newblock \href {https://doi.org/10.1007/s44163-026-02291-z}
  {\path{doi:10.1007/s44163-026-02291-z}}.

\bibitem[CWG{\etalchar{*}}25]{chen2025interchat}
\textsc{Chen J., Wu J., Guo J., Mohanty V., Li X., Ono J.~P., He W., Ren L.,
  Liu D.}:
\newblock {InterChat}: Enhancing generative visual analytics using multimodal
  interactions.
\newblock \emph{Computer Graphics Forum 44}, 3 (2025), e70112.
\newblock \href {https://doi.org/10.1111/cgf.70112}
  {\path{doi:10.1111/cgf.70112}}.

\bibitem[CWR{\etalchar{*}}26]{castelo2026urbantrace}
\textsc{Castelo S., Wu E., Rulff J., Doraiswamy H., Freire J., Silva C.}:
\newblock {UrbanTrace}: {LLM}-assisted discovery and semantics-aware
  integration of spatial data.
\newblock \emph{IEEE Transactions on Visualization and Computer Graphics (in
  press)} (2026).
\newblock IEEE VIS 2026.

\bibitem[DJS{\etalchar{*}}09]{dou2009reasoning}
\textsc{Dou W., Jeong D.~H., Stukes F., Ribarsky W., Lipford H.~R., Chang R.}:
\newblock Recovering reasoning processes from user interactions.
\newblock \emph{IEEE Computer Graphics and Applications 29}, 3 (2009), 52--61.
\newblock \href {https://doi.org/10.1109/MCG.2009.49}
  {\path{doi:10.1109/MCG.2009.49}}.

\bibitem[DMN{\etalchar{*}}17]{dhamdhere2017analyza}
\textsc{Dhamdhere K., McCurley K.~S., Nahmias R., Sundararajan M., Yan Q.}:
\newblock {Analyza}: Exploring data with conversation.
\newblock In \emph{Proceedings of the 22nd International Conference on
  Intelligent User Interfaces ({IUI})} (2017), pp.~493--504.
\newblock \href {https://doi.org/10.1145/3025171.3025227}
  {\path{doi:10.1145/3025171.3025227}}.

\bibitem[DN26]{dash2026poseforge}
\textsc{Dash S.~S., Narechania A.}:
\newblock {PoseForge}: Editable pose analytics for {AI}-assisted sports
  coaching.
\newblock \emph{IEEE Transactions on Visualization and Computer Graphics (in
  press)} (2026).
\newblock IEEE VIS 2026.

\bibitem[DP20]{dimara2020interaction}
\textsc{Dimara E., Perin C.}:
\newblock What is interaction for data visualization?
\newblock \emph{IEEE Transactions on Visualization and Computer Graphics 26}, 1
  (2020), 119--129.
\newblock \href {https://doi.org/10.1109/TVCG.2019.2934283}
  {\path{doi:10.1109/TVCG.2019.2934283}}.

\bibitem[EFN12a]{endert2012sensemaking}
\textsc{Endert A., Fiaux P., North C.}:
\newblock Semantic interaction for sensemaking: Inferring analytical reasoning
  for model steering.
\newblock \emph{IEEE Transactions on Visualization and Computer Graphics 18},
  12 (2012), 2879--2888.
\newblock \href {https://doi.org/10.1109/TVCG.2012.260}
  {\path{doi:10.1109/TVCG.2012.260}}.

\bibitem[EFN12b]{endert2012semantic}
\textsc{Endert A., Fiaux P., North C.}:
\newblock Semantic interaction for visual text analytics.
\newblock In \emph{Proceedings of the {SIGCHI} Conference on Human Factors in
  Computing Systems ({CHI})} (2012), pp.~473--482.
\newblock \href {https://doi.org/10.1145/2207676.2207741}
  {\path{doi:10.1145/2207676.2207741}}.

\bibitem[FSS{\etalchar{*}}26]{feng2026deepconnect}
\textsc{Feng Y., Shao Z., Sun Y., Tang Y., Tung A. K.~H.}:
\newblock {DeepConnect}: A visual analytics system for bridging
  interdisciplinary research collaborations.
\newblock \emph{IEEE Transactions on Visualization and Computer Graphics (in
  press)} (2026).
\newblock IEEE VIS 2026.

\bibitem[FWP{\etalchar{*}}24]{feng2024xnli}
\textsc{Feng Y., Wang X., Pan B., Wong K.~K., Ren Y., Liu S., Yan Z., Ma Y., Qu
  H., Chen W.}:
\newblock {XNLI}: Explaining and diagnosing {NLI}-based visual data analysis.
\newblock \emph{IEEE Transactions on Visualization and Computer Graphics 30}, 7
  (2024), 3813--3827.
\newblock \href {https://doi.org/10.1109/TVCG.2023.3240003}
  {\path{doi:10.1109/TVCG.2023.3240003}}.

\bibitem[FXG{\etalchar{*}}20]{fu2020quda}
\textsc{Fu S., Xiong K., Ge X., Tang S., Chen W., Wu Y.}:
\newblock {Quda}: Natural language queries for visual data analytics.
\newblock arXiv preprint, 2020.
\newblock arXiv:2005.03257.

\bibitem[GDA{\etalchar{*}}15]{gao2015datatone}
\textsc{Gao T., Dontcheva M., Adar E., Liu Z., Karahalios K.~G.}:
\newblock {DataTone}: Managing ambiguity in natural language interfaces for
  data visualization.
\newblock In \emph{Proceedings of the 28th Annual ACM Symposium on User
  Interface Software \& Technology ({UIST})} (2015), pp.~489--500.
\newblock \href {https://doi.org/10.1145/2807442.2807478}
  {\path{doi:10.1145/2807442.2807478}}.

\bibitem[GDZE25]{guo2025morelike}
\textsc{Guo G., Das S., Zhao J., Endert A.}:
\newblock {More Like Vis, Less Like Vis}: Comparing interactions for
  integrating user preferences into partial specification recommenders.
\newblock \emph{IEEE Transactions on Visualization and Computer Graphics 31},
  12 (2025), 10328--10339.
\newblock \href {https://doi.org/10.1109/TVCG.2025.3596541}
  {\path{doi:10.1109/TVCG.2025.3596541}}.

\bibitem[GKWK24]{gorniak2024vizability}
\textsc{Gorniak J., Kim Y., Wei D., Kim N.~W.}:
\newblock {VizAbility}: Enhancing chart accessibility with {LLM}-based
  conversational interaction.
\newblock In \emph{Proceedings of the 37th Annual ACM Symposium on User
  Interface Software and Technology (UIST)} (2024), pp.~1--19.
\newblock \href {https://doi.org/10.1145/3654777.3676414}
  {\path{doi:10.1145/3654777.3676414}}.

\bibitem[GMOB22]{gathani2022grammar}
\textsc{Gathani S., Monadjemi S., Ottley A., Battle L.}:
\newblock A grammar-based approach for applying visualization taxonomies to
  interaction logs.
\newblock \emph{Computer Graphics Forum 41}, 3 (2022), 489--500.
\newblock \href {https://doi.org/10.1111/cgf.14557}
  {\path{doi:10.1111/cgf.14557}}.

\bibitem[GTY{\etalchar{*}}26]{gao2026paintecho}
\textsc{Gao Y., Tang T., Yin J., Zheng H., Chen T., Ying L., Wu Y., Wu Y.}:
\newblock {PaintEcho}: Bringing paintings to photos through cross-domain visual
  exploration.
\newblock \emph{IEEE Transactions on Visualization and Computer Graphics (in
  press)} (2026).
\newblock IEEE VIS 2026.

\bibitem[GW09]{gotz2009behavior}
\textsc{Gotz D., Wen Z.}:
\newblock Behavior-driven visualization recommendation.
\newblock In \emph{Proceedings of the 14th International Conference on
  Intelligent User Interfaces (IUI)} (2009), pp.~315--324.
\newblock \href {https://doi.org/10.1145/1502650.1502695}
  {\path{doi:10.1145/1502650.1502695}}.

\bibitem[GZ09]{gotz2009characterizing}
\textsc{Gotz D., Zhou M.~X.}:
\newblock Characterizing users' visual analytic activity for insight
  provenance.
\newblock \emph{Information Visualization 8}, 1 (2009), 42--55.
\newblock \href {https://doi.org/10.1057/ivs.2008.31}
  {\path{doi:10.1057/ivs.2008.31}}.

\bibitem[HC25]{hong2023aithreads}
\textsc{Hong M.-H., Crisan A.}:
\newblock Data has entered the chat: How data workers conduct exploratory
  visual analytic conversations with {GenAI} agents.
\newblock \emph{ACM Transactions on Interactive Intelligent Systems 15}, 4
  (2025), 1--40.
\newblock Article 21.
\newblock \href {https://doi.org/10.1145/3744750} {\path{doi:10.1145/3744750}}.

\bibitem[HHN85]{hutchins1985direct}
\textsc{Hutchins E.~L., Hollan J.~D., Norman D.~A.}:
\newblock Direct manipulation interfaces.
\newblock \emph{Human--Computer Interaction 1}, 4 (1985), 311--338.
\newblock \href {https://doi.org/10.1207/s15327051hci0104_2}
  {\path{doi:10.1207/s15327051hci0104_2}}.

\bibitem[HMGO23]{ha2023unified}
\textsc{Ha S., Monadjemi S., Garnett R., Ottley A.}:
\newblock A unified comparison of user modeling techniques for predicting data
  interaction and detecting exploration bias.
\newblock \emph{IEEE Transactions on Visualization and Computer Graphics 29}, 1
  (2023), 483--492.
\newblock \href {https://doi.org/10.1109/TVCG.2022.3209476}
  {\path{doi:10.1109/TVCG.2022.3209476}}.

\bibitem[Hor99]{horvitz1999mixed}
\textsc{Horvitz E.}:
\newblock Principles of mixed-initiative user interfaces.
\newblock In \emph{Proceedings of the SIGCHI Conference on Human Factors in
  Computing Systems (CHI)} (1999), pp.~159--166.
\newblock \href {https://doi.org/10.1145/302979.303030}
  {\path{doi:10.1145/302979.303030}}.

\bibitem[HS04]{hochheiser2004dynamic}
\textsc{Hochheiser H., Shneiderman B.}:
\newblock Dynamic query tools for time series data sets: Timebox widgets for
  interactive exploration.
\newblock \emph{Information Visualization 3}, 1 (2004), 1--18.
\newblock \href {https://doi.org/10.1057/palgrave.ivs.9500061}
  {\path{doi:10.1057/palgrave.ivs.9500061}}.

\bibitem[HSNEA26]{holter2026interaction}
\textsc{Holter S., St{\"a}hle T., Narechania A., El-Assady M.}:
\newblock From interaction to intent: Inferring user objectives from provenance
  logs.
\newblock arXiv preprint, 2026.
\newblock arXiv:2607.04501.

\bibitem[HSTD18]{hoque2018pragmatics}
\textsc{Hoque E., Setlur V., Tory M., Dykeman I.}:
\newblock Applying pragmatics principles for interaction with visual analytics.
\newblock \emph{IEEE Transactions on Visualization and Computer Graphics 24}, 1
  (2018), 309--318.
\newblock \href {https://doi.org/10.1109/TVCG.2017.2744684}
  {\path{doi:10.1109/TVCG.2017.2744684}}.

\bibitem[HTS19]{hearst2019toward}
\textsc{Hearst M., Tory M., Setlur V.}:
\newblock Toward interface defaults for vague modifiers in natural language
  interfaces for visual analysis.
\newblock In \emph{2019 {IEEE} Visualization Conference ({VIS})} (2019),
  pp.~21--25.
\newblock \href {https://doi.org/10.1109/VISUAL.2019.8933569}
  {\path{doi:10.1109/VISUAL.2019.8933569}}.

\bibitem[HZX{\etalchar{*}}24]{he2024text2analysis}
\textsc{He X., Zhou M., Xu X., Ma X., Ding R., Du L., Gao Y., Jia R., Chen X.,
  Han S., Yuan Z., Zhang D.}:
\newblock {Text2Analysis}: A benchmark of table question answering with
  advanced data analysis and unclear queries.
\newblock \emph{Proceedings of the AAAI Conference on Artificial Intelligence
  38}, 16 (2024), 18206--18215.
\newblock \href {https://doi.org/10.1609/aaai.v38i16.29779}
  {\path{doi:10.1609/aaai.v38i16.29779}}.

\bibitem[JAL{\etalchar{*}}26]{jeon2026distortionbrushing}
\textsc{Jeon H., Aupetit M., Lee S., Ko K., Kim Y., Quadri G.~J., Seo J.}:
\newblock Distortion-aware brushing for reliable cluster analysis in
  multidimensional projections.
\newblock \emph{IEEE Transactions on Visualization and Computer Graphics 32}, 2
  (2026), 2165--2182.
\newblock \href {https://doi.org/10.1109/TVCG.2025.3615314}
  {\path{doi:10.1109/TVCG.2025.3615314}}.

\bibitem[JCM{\etalchar{*}}97]{johnston1997unification}
\textsc{Johnston M., Cohen P.~R., McGee D., Oviatt S.~L., Pittman J.~A., Smith
  I.}:
\newblock Unification-based multimodal integration.
\newblock In \emph{Proceedings of the 35th Annual Meeting of the Association
  for Computational Linguistics and 8th Conference of the European Chapter of
  the Association for Computational Linguistics} (1997), pp.~281--288.
\newblock \href {https://doi.org/10.3115/976909.979653}
  {\path{doi:10.3115/976909.979653}}.

\bibitem[JHA{\etalchar{*}}25]{jianu2025mind}
\textsc{Jianu R., Hutchinson M., Andrienko N., Andrienko G., Elshehaly M.,
  Slingsby A.}:
\newblock Mind-mapping data analysis with {LLMs}: From vision to first steps.
\newblock In \emph{Computer Graphics and Visual Computing (CGVC)} (2025).
\newblock \href {https://doi.org/10.2312/cgvc.20251221}
  {\path{doi:10.2312/cgvc.20251221}}.

\bibitem[JTWJ26]{jeon2026supergaussian}
\textsc{Jeon S., Tang K., Wang C., Jeong W.-K.}:
\newblock {Super-Gaussian}: Interactive scene editing for {3D} {Gaussian}
  splatting and {NLI}-based volume visualization in virtual reality.
\newblock \emph{IEEE Transactions on Visualization and Computer Graphics (in
  press)} (2026).
\newblock IEEE VIS 2026.

\bibitem[KADE{\etalchar{*}}16]{kumar2016articulate}
\textsc{Kumar A., Aurisano J., Di~Eugenio B., Johnson A., Gonzalez A., Leigh
  J.}:
\newblock Towards a dialogue system that supports rich visualizations of data.
\newblock In \emph{Proceedings of the 17th Annual Meeting of the Special
  Interest Group on Discourse and Dialogue (SIGDIAL)} (2016), pp.~304--309.
\newblock \href {https://doi.org/10.18653/v1/W16-3639}
  {\path{doi:10.18653/v1/W16-3639}}.

\bibitem[KADE{\etalchar{*}}17]{kumar2017multimodal}
\textsc{Kumar A., Aurisano J., Di~Eugenio B., Johnson A., Alsaiari A., Flowers
  N., Gonzalez A., Leigh J.}:
\newblock Multimodal coreference resolution for exploratory data visualization
  dialogue: Context-based annotation and gesture identification.
\newblock In \emph{Proceedings of the 21st Workshop on the Semantics and
  Pragmatics of Dialogue ({SemDial} 2017 -- {SaarDial})} (2017), pp.~41--51.
\newblock \href {https://doi.org/10.21437/SemDial.2017-5}
  {\path{doi:10.21437/SemDial.2017-5}}.

\bibitem[KDC{\etalchar{*}}26]{kristanto2026manyhans}
\textsc{Kristanto A., Dwyer T., Cordeil M., Grønbæk J. E.~S., Tag B., Hurter
  C., Kjeldskov J.}:
\newblock Embedding video into collaborative visualizations: Hybrid gesture
  interaction and snapping fisheye support for remote sensemaking.
\newblock \emph{IEEE Transactions on Visualization and Computer Graphics (in
  press)} (2026).
\newblock IEEE VIS 2026.

\bibitem[KDEB{\etalchar{*}}22]{kumar2022reference}
\textsc{Kumar A., Di~Eugenio B., Bhattacharya A., Aurisano J., Johnson A.}:
\newblock Reference resolution and context change in multimodal situated
  dialogue for exploring data visualizations.
\newblock arXiv preprint, 2022.
\newblock arXiv:2209.02215.

\bibitem[KHA20]{kim2020answering}
\textsc{Kim D.~H., Hoque E., Agrawala M.}:
\newblock Answering questions about charts and generating visual explanations.
\newblock In \emph{Proceedings of the 2020 CHI Conference on Human Factors in
  Computing Systems} (2020), pp.~1--13.
\newblock \href {https://doi.org/10.1145/3313831.3376467}
  {\path{doi:10.1145/3313831.3376467}}.

\bibitem[KLJ{\etalchar{*}}25]{kim2025phenoflow}
\textsc{Kim J., Lee S., Jeon H., Lee K.-J., Bae H.-J., Kim B., Seo J.}:
\newblock {PhenoFlow}: A human-{LLM} driven visual analytics system for
  exploring large and complex stroke datasets.
\newblock \emph{IEEE Transactions on Visualization and Computer Graphics 31}, 1
  (2025), 470--480.
\newblock \href {https://doi.org/10.1109/TVCG.2024.3456215}
  {\path{doi:10.1109/TVCG.2024.3456215}}.

\bibitem[KLL{\etalchar{*}}24]{kim2024datadive}
\textsc{Kim H., Le K.~D., Lim G., Kim D.~H., Hong Y.~J., Kim J.}:
\newblock {DataDive}: Supporting readers' contextualization of statistical
  statements with data exploration.
\newblock In \emph{Proceedings of the 29th International Conference on
  Intelligent User Interfaces ({IUI})} (2024), pp.~623--639.
\newblock \href {https://doi.org/10.1145/3640543.3645155}
  {\path{doi:10.1145/3640543.3645155}}.

\bibitem[KLSC21]{kim2021datahand}
\textsc{Kim Y.-H., Lee B., Srinivasan A., Choe E.~K.}:
\newblock {Data@Hand}: Fostering visual exploration of personal data on
  smartphones leveraging speech and touch interaction.
\newblock In \emph{Proceedings of the 2021 CHI Conference on Human Factors in
  Computing Systems} (2021), pp.~1--17.
\newblock \href {https://doi.org/10.1145/3411764.3445421}
  {\path{doi:10.1145/3411764.3445421}}.

\bibitem[KPS{\etalchar{*}}17]{kodagoda2017machine}
\textsc{Kodagoda N., Pontis S., Simmie D., Attfield S., Wong B. L.~W.,
  Blandford A., Hankin C.}:
\newblock Using machine learning to infer reasoning provenance from user
  interaction log data: Based on the data/frame theory of sensemaking.
\newblock \emph{Journal of Cognitive Engineering and Decision Making 11}, 1
  (2017), 23--41.
\newblock \href {https://doi.org/10.1177/1555343416672782}
  {\path{doi:10.1177/1555343416672782}}.

\bibitem[KR18]{kassel2018valletto}
\textsc{Kassel J.-F., Rohs M.}:
\newblock Valletto: A multimodal interface for ubiquitous visual analytics.
\newblock In \emph{Extended Abstracts of the 2018 CHI Conference on Human
  Factors in Computing Systems} (2018), pp.~1--6.
\newblock \href {https://doi.org/10.1145/3170427.3188445}
  {\path{doi:10.1145/3170427.3188445}}.

\bibitem[LCB{\etalchar{*}}26]{lee2026treadstone}
\textsc{Lee H., Cho S., Benjamin W., Lee C., Jeon H., Jeong D., Shin S., Ko S.,
  Elmqvist N.}:
\newblock {Treadstone}: A communication channel for human-{AI} collaborative
  data analysis.
\newblock \emph{IEEE Transactions on Visualization and Computer Graphics (in
  press)} (2026).
\newblock IEEE VIS 2026.

\bibitem[LCQ{\etalchar{*}}24]{li2024inferring}
\textsc{Li H., Chalapathi N., Qu H., Cheung A., Parameswaran A.~G.}:
\newblock Inferring visualization intent from conversation.
\newblock In \emph{Proceedings of the 33rd ACM International Conference on
  Information and Knowledge Management ({CIKM})} (2024), pp.~1184--1194.
\newblock \href {https://doi.org/10.1145/3627673.3679589}
  {\path{doi:10.1145/3627673.3679589}}.

\bibitem[LHS{\etalchar{*}}25]{luo2025nvbench}
\textsc{Luo T., Huang C., Shen L., Li B., Shen S., Zeng W., Tang N., Luo Y.}:
\newblock {nvBench 2.0}: Resolving ambiguity in text-to-visualization through
  stepwise reasoning.
\newblock In \emph{Advances in Neural Information Processing Systems (NeurIPS
  2025), Datasets and Benchmarks Track} (2025), vol.~38, pp.~138749--138786.
\newblock \href {https://doi.org/10.52202/085713-4172}
  {\path{doi:10.52202/085713-4172}}.

\bibitem[LJW{\etalchar{*}}26]{lee2026videe}
\textsc{Lee S. Y.-T., Ji C., Wen S., Huang L., Liu D., Ma K.-L.}:
\newblock {VIDEE}: Visual and interactive decomposition, execution, and
  evaluation of text analytics with intelligent agents.
\newblock arXiv preprint, 2026.
\newblock arXiv:2506.21582.

\bibitem[LKW{\etalchar{*}}26]{liu2026llmaugmented}
\textsc{Liu W., Krokos E., Whitley K., Faust R., North C.}:
\newblock {LLM}-augmented semantic steering of text embedding projection
  spaces.
\newblock In \emph{Proceedings of the 2026 International Conference on Advanced
  Visual Interfaces (AVI)} (2026), pp.~1--9.
\newblock \href {https://doi.org/10.1145/3811427.3811450}
  {\path{doi:10.1145/3811427.3811450}}.

\bibitem[LLY{\etalchar{*}}24]{lin2024inksight}
\textsc{Lin Y., Li H., Yang L., Wu A., Qu H.}:
\newblock {InkSight}: Leveraging sketch interaction for documenting chart
  findings in computational notebooks.
\newblock \emph{IEEE Transactions on Visualization and Computer Graphics 30}, 1
  (2024), 944--954.
\newblock \href {https://doi.org/10.1109/TVCG.2023.3327170}
  {\path{doi:10.1109/TVCG.2023.3327170}}.

\bibitem[LLYP26]{lee2026whosthatplayer}
\textsc{Lee C., Lin T., Yang Y., Pfister H.}:
\newblock {Who's That Player?}: Externalizing query interpretation in spoken
  {XR} sports interaction.
\newblock \emph{IEEE Transactions on Visualization and Computer Graphics (in
  press)} (2026).
\newblock IEEE VIS 2026.

\bibitem[LMB25]{liu2025paraview}
\textsc{Liu S., Miao H., Bremer P.-T.}:
\newblock {ParaView-MCP}: An autonomous visualization agent with direct tool
  use.
\newblock In \emph{2025 IEEE Visualization and Visual Analytics (VIS)} (2025),
  pp.~61--65.
\newblock \href {https://doi.org/10.1109/VIS60296.2025.00018}
  {\path{doi:10.1109/VIS60296.2025.00018}}.

\bibitem[LN26]{luong2026}
\textsc{Luong H. T.~M., Nguyen V.~T.}:
\newblock {NL2Vis} transformed: From linguistic abstraction to visual
  specification in the generative {AI} era.
\newblock \emph{SN Computer Science 7}, 1 (2026).
\newblock Article 19.
\newblock \href {https://doi.org/10.1007/s42979-025-04636-4}
  {\path{doi:10.1007/s42979-025-04636-4}}.

\bibitem[LSHR{\etalchar{*}}15]{lee2015sketchinsight}
\textsc{Lee B., Smith G., Henry~Riche N., Karlson A., Carpendale S.}:
\newblock {SketchInsight}: Natural data exploration on interactive whiteboards
  leveraging pen and touch interaction.
\newblock In \emph{2015 IEEE Pacific Visualization Symposium (PacificVis)}
  (2015), pp.~199--206.
\newblock \href {https://doi.org/10.1109/PACIFICVIS.2015.7156378}
  {\path{doi:10.1109/PACIFICVIS.2015.7156378}}.

\bibitem[LTA{\etalchar{*}}21]{lee2021lux}
\textsc{Lee D. J.-L., Tang D., Agarwal K., Boonmark T., Chen C., Kang J.,
  Mukhopadhyay U., Song J., Yong M., Hearst M.~A., Parameswaran A.~G.}:
\newblock {Lux}: Always-on visualization recommendations for exploratory
  dataframe workflows.
\newblock \emph{Proceedings of the {VLDB} Endowment 15}, 3 (2021), 727--738.
\newblock \href {https://doi.org/10.14778/3494124.3494151}
  {\path{doi:10.14778/3494124.3494151}}.

\bibitem[LWL{\etalchar{*}}25]{li2025havior}
\textsc{Li H., Wong K.-K., Luo Y., Chen J., Liu C., Zhang Y., Lau A. K.~H., Qu
  H., Liu D.}:
\newblock Save it for the ``hot'' day: An {LLM}-empowered visual analytics
  system for heat risk management.
\newblock \emph{IEEE Transactions on Visualization and Computer Graphics 31},
  10 (2025), 8928--8943.
\newblock \href {https://doi.org/10.1109/TVCG.2025.3586689}
  {\path{doi:10.1109/TVCG.2025.3586689}}.

\bibitem[LWZ{\etalchar{*}}26]{luo2026rulescope}
\textsc{Luo Z., Weng D., Zhu J., Liu S., Cai X., Chen R., Xiong K., Zhu J., Shu
  X., Wu Y.}:
\newblock {RuleScope}: Semantic-aware authoring of data validation rules.
\newblock \emph{IEEE Transactions on Visualization and Computer Graphics 32}, 8
  (2026), 7500--7516.
\newblock \href {https://doi.org/10.1109/TVCG.2026.3697222}
  {\path{doi:10.1109/TVCG.2026.3697222}}.

\bibitem[LXH{\etalchar{*}}25]{liu2025smartboard}
\textsc{Liu Z., Xie X., He M., Zhao W., Wu Y., Cheng L., Zhang H., Wu Y.}:
\newblock {Smartboard}: Visual exploration of team tactics with {LLM} agent.
\newblock \emph{IEEE Transactions on Visualization and Computer Graphics 31}, 1
  (2025), 23--33.
\newblock \href {https://doi.org/10.1109/TVCG.2024.3456200}
  {\path{doi:10.1109/TVCG.2024.3456200}}.

\bibitem[MA18]{mannino2018qetch}
\textsc{Mannino M., Abouzied A.}:
\newblock Expressive time series querying with hand-drawn scale-free sketches.
\newblock In \emph{Proceedings of the 2018 CHI Conference on Human Factors in
  Computing Systems} (2018), pp.~1--13.
\newblock \href {https://doi.org/10.1145/3173574.3173962}
  {\path{doi:10.1145/3173574.3173962}}.

\bibitem[MGO21]{monadjemi2021competing}
\textsc{Monadjemi S., Garnett R., Ottley A.}:
\newblock {Competing Models}: Inferring exploration patterns and information
  relevance via {B}ayesian model selection.
\newblock \emph{IEEE Transactions on Visualization and Computer Graphics 27}, 2
  (2021), 412--421.
\newblock \href {https://doi.org/10.1109/TVCG.2020.3030430}
  {\path{doi:10.1109/TVCG.2020.3030430}}.

\bibitem[MNES22]{mitra2022facilitating}
\textsc{Mitra R., Narechania A., Endert A., Stasko J.}:
\newblock Facilitating conversational interaction in natural language
  interfaces for visualization.
\newblock In \emph{IEEE Visualization and Visual Analytics ({VIS})} (2022),
  pp.~6--10.
\newblock \href {https://doi.org/10.1109/VIS54862.2022.00010}
  {\path{doi:10.1109/VIS54862.2022.00010}}.

\bibitem[MS23]{maddigan2023chat2vis}
\textsc{Maddigan P., Susnjak T.}:
\newblock {Chat2VIS}: Generating data visualizations via natural language using
  {ChatGPT}, {Codex} and {GPT-3} large language models.
\newblock \emph{IEEE Access 11} (2023), 45181--45193.
\newblock \href {https://doi.org/10.1109/ACCESS.2023.3274199}
  {\path{doi:10.1109/ACCESS.2023.3274199}}.

\bibitem[NC93]{nigay1993design}
\textsc{Nigay L., Coutaz J.}:
\newblock A design space for multimodal systems: Concurrent processing and data
  fusion.
\newblock In \emph{Proceedings of the {INTERACT} '93 and {CHI} '93 Conference
  on Human Factors in Computing Systems} (1993), pp.~172--178.
\newblock \href {https://doi.org/10.1145/169059.169143}
  {\path{doi:10.1145/169059.169143}}.

\bibitem[NCWE22]{narechania2022lumos}
\textsc{Narechania A., Coscia A., Wall E., Endert A.}:
\newblock {Lumos}: Increasing awareness of analytic behavior during visual data
  analysis.
\newblock \emph{IEEE Transactions on Visualization and Computer Graphics 28}, 1
  (2022), 1009--1018.
\newblock \href {https://doi.org/10.1109/TVCG.2021.3114827}
  {\path{doi:10.1109/TVCG.2021.3114827}}.

\bibitem[NSS21]{narechania2021nl4dv}
\textsc{Narechania A., Srinivasan A., Stasko J.}:
\newblock {NL4DV}: A toolkit for generating analytic specifications for data
  visualization from natural language queries.
\newblock \emph{IEEE Transactions on Visualization and Computer Graphics 27}, 2
  (2021), 369--379.
\newblock \href {https://doi.org/10.1109/TVCG.2020.3030378}
  {\path{doi:10.1109/TVCG.2020.3030378}}.

\bibitem[OGW19]{ottley2019follow}
\textsc{Ottley A., Garnett R., Wan R.}:
\newblock {Follow the Clicks}: Learning and anticipating mouse interactions
  during exploratory data analysis.
\newblock \emph{Computer Graphics Forum 38}, 3 (2019), 41--52.
\newblock \href {https://doi.org/10.1111/cgf.13670}
  {\path{doi:10.1111/cgf.13670}}.

\bibitem[Ovi99]{oviatt1999myths}
\textsc{Oviatt S.}:
\newblock Ten myths of multimodal interaction.
\newblock \emph{Communications of the ACM 42}, 11 (1999), 74--81.
\newblock \href {https://doi.org/10.1145/319382.319398}
  {\path{doi:10.1145/319382.319398}}.

\bibitem[RZL{\etalchar{*}}26]{reinders2026graphy}
\textsc{Reinders S., Zaib M., Lee B., Zukerman I., Butler M., Autran T., Cowley
  S., Jacobs F., Qu L., Marriott K.}:
\newblock Conversational tactile data interfaces: Co-designing accessible data
  experiences with blind users using refreshable tactile displays and
  conversational {AI}.
\newblock \emph{IEEE Transactions on Visualization and Computer Graphics (in
  press)} (2026).
\newblock IEEE VIS 2026.

\bibitem[SBT{\etalchar{*}}16]{setlur2016eviza}
\textsc{Setlur V., Battersby S.~E., Tory M., Gossweiler R., Chang A.~X.}:
\newblock {Eviza}: A natural language interface for visual analysis.
\newblock In \emph{Proceedings of the 29th Annual Symposium on User Interface
  Software and Technology ({UIST})} (2016), pp.~365--377.
\newblock \href {https://doi.org/10.1145/2984511.2984588}
  {\path{doi:10.1145/2984511.2984588}}.

\bibitem[SCC13]{steichen2013gaze}
\textsc{Steichen B., Carenini G., Conati C.}:
\newblock User-adaptive information visualization: Using eye gaze data to infer
  visualization tasks and user cognitive abilities.
\newblock In \emph{Proceedings of the 2013 International Conference on
  Intelligent User Interfaces (IUI)} (2013), pp.~317--328.
\newblock \href {https://doi.org/10.1145/2449396.2449439}
  {\path{doi:10.1145/2449396.2449439}}.

\bibitem[SCG{\etalchar{*}}26]{sun2026shapetalk}
\textsc{Sun G., Chen Y., Guo E., Yao Y., Liu D.}:
\newblock {ShapeTalk}: Combining natural language and sketch for time-series
  pattern querying.
\newblock arXiv preprint, 2026.
\newblock arXiv:2607.07073.

\bibitem[SE26]{srinivasan2026heedvision}
\textsc{Srinivasan A., Elmqvist N.}:
\newblock {HeedVision}: Attention awareness in collaborative immersive
  analytics environments.
\newblock \emph{IEEE Transactions on Visualization and Computer Graphics (in
  press)} (2026).
\newblock IEEE VIS 2026.

\bibitem[SEAAC25]{sperrle2025wizard}
\textsc{Sperrle F., El-Assady M., Arleo A., Ceneda D.}:
\newblock A {Wizard of Oz} study of guidance strategies and dynamics.
\newblock \emph{IEEE Transactions on Visualization and Computer Graphics 31}, 9
  (2025), 4968--4982.
\newblock \href {https://doi.org/10.1109/TVCG.2024.3418782}
  {\path{doi:10.1109/TVCG.2024.3418782}}.

\bibitem[SEB{\etalchar{*}}25]{srinivasan2025attention}
\textsc{Srinivasan A., Ellemose J., Butcher P. W.~S., Ritsos P.~D., Elmqvist
  N.}:
\newblock Attention-aware visualization: Tracking and responding to user
  perception over time.
\newblock \emph{IEEE Transactions on Visualization and Computer Graphics 31}, 1
  (2025), 1017--1027.
\newblock \href {https://doi.org/10.1109/TVCG.2024.3456300}
  {\path{doi:10.1109/TVCG.2024.3456300}}.

\bibitem[SGL09]{shrinivasan2009connecting}
\textsc{Shrinivasan Y.~B., Gotz D., Lu J.}:
\newblock Connecting the dots in visual analysis.
\newblock In \emph{Proceedings of the {IEEE} Symposium on Visual Analytics
  Science and Technology ({VAST})} (2009), pp.~123--130.
\newblock \href {https://doi.org/10.1109/VAST.2009.5333023}
  {\path{doi:10.1109/VAST.2009.5333023}}.

\bibitem[SHKC20]{setlur2020sneakpique}
\textsc{Setlur V., Hoque E., Kim D.~H., Chang A.~X.}:
\newblock {Sneak Pique}: Exploring autocompletion as a data discovery scaffold
  for supporting visual analysis.
\newblock In \emph{Proceedings of the 33rd Annual ACM Symposium on User
  Interface Software and Technology (UIST)} (2020), pp.~966--978.
\newblock \href {https://doi.org/10.1145/3379337.3415813}
  {\path{doi:10.1145/3379337.3415813}}.

\bibitem[SK20]{setlur2020sentifiers}
\textsc{Setlur V., Kumar A.}:
\newblock {Sentifiers}: Interpreting vague intent modifiers in visual analysis
  using word co-occurrence and sentiment analysis.
\newblock In \emph{2020 {IEEE} Visualization Conference ({VIS})} (2020),
  pp.~216--220.
\newblock \href {https://doi.org/10.1109/VIS47514.2020.00050}
  {\path{doi:10.1109/VIS47514.2020.00050}}.

\bibitem[SKBE17]{saket2017visualization}
\textsc{Saket B., Kim H., Brown E.~T., Endert A.}:
\newblock Visualization by demonstration: An interaction paradigm for visual
  data exploration.
\newblock \emph{IEEE Transactions on Visualization and Computer Graphics 23}, 1
  (2017), 331--340.
\newblock \href {https://doi.org/10.1109/TVCG.2016.2598839}
  {\path{doi:10.1109/TVCG.2016.2598839}}.

\bibitem[SKL{\etalchar{*}}16]{siddiqui2016zenvisage}
\textsc{Siddiqui T., Kim A., Lee J., Karahalios K., Parameswaran A.}:
\newblock Effortless data exploration with zenvisage: An expressive and
  interactive visual analytics system.
\newblock \emph{Proceedings of the VLDB Endowment 10}, 4 (2016), 457--468.
\newblock \href {https://doi.org/10.14778/3025111.3025126}
  {\path{doi:10.14778/3025111.3025126}}.

\bibitem[SLHR{\etalchar{*}}20]{srinivasan2020inchorus}
\textsc{Srinivasan A., Lee B., Henry~Riche N., Drucker S.~M., Hinckley K.}:
\newblock {InChorus}: Designing consistent multimodal interactions for data
  visualization on tablet devices.
\newblock In \emph{Proceedings of the 2020 CHI Conference on Human Factors in
  Computing Systems} (2020), pp.~1--13.
\newblock \href {https://doi.org/10.1145/3313831.3376782}
  {\path{doi:10.1145/3313831.3376782}}.

\bibitem[SLJL10]{sun2010articulate}
\textsc{Sun Y., Leigh J., Johnson A., Lee S.}:
\newblock Articulate: A semi-automated model for translating natural language
  queries into meaningful visualizations.
\newblock In \emph{Smart Graphics ({SG} 2010)} (2010), vol.~6133 of
  \emph{Lecture Notes in Computer Science}, Springer, pp.~184--195.
\newblock \href {https://doi.org/10.1007/978-3-642-13544-6_18}
  {\path{doi:10.1007/978-3-642-13544-6_18}}.

\bibitem[SLS21]{srinivasan2021databreeze}
\textsc{Srinivasan A., Lee B., Stasko J.}:
\newblock Interweaving multimodal interaction with flexible unit visualizations
  for data exploration.
\newblock \emph{IEEE Transactions on Visualization and Computer Graphics 27}, 8
  (2021), 3519--3533.
\newblock \href {https://doi.org/10.1109/TVCG.2020.2978050}
  {\path{doi:10.1109/TVCG.2020.2978050}}.

\bibitem[SLW{\etalchar{*}}20]{siddiqui2020shapesearch}
\textsc{Siddiqui T., Luh P., Wang Z., Karahalios K., Parameswaran A.}:
\newblock {ShapeSearch}: A flexible and efficient system for shape-based
  exploration of trendlines.
\newblock In \emph{Proceedings of the 2020 ACM SIGMOD International Conference
  on Management of Data} (2020), pp.~51--65.
\newblock \href {https://doi.org/10.1145/3318464.3389722}
  {\path{doi:10.1145/3318464.3389722}}.

\bibitem[SMN{\etalchar{*}}24]{sah2024generating}
\textsc{Sah S., Mitra R., Narechania A., Endert A., Stasko J., Dou W.}:
\newblock Generating analytic specifications for data visualization from
  natural language queries using large language models.
\newblock arXiv preprint, 2024.
\newblock arXiv:2408.13391.

\bibitem[SN20]{shao2020chartdialogs}
\textsc{Shao Y., Nakashole N.}:
\newblock {ChartDialogs}: Plotting from natural language instructions.
\newblock In \emph{Proceedings of the 58th Annual Meeting of the Association
  for Computational Linguistics} (2020), pp.~3559--3574.
\newblock \href {https://doi.org/10.18653/v1/2020.acl-main.328}
  {\path{doi:10.18653/v1/2020.acl-main.328}}.

\bibitem[SNL{\etalchar{*}}21]{srinivasan2021nlv}
\textsc{Srinivasan A., Nyapathy N., Lee B., Drucker S.~M., Stasko J.}:
\newblock Collecting and characterizing natural language utterances for
  specifying data visualizations.
\newblock In \emph{Proceedings of the 2021 {CHI} Conference on Human Factors in
  Computing Systems} (2021), pp.~1--10.
\newblock \href {https://doi.org/10.1145/3411764.3445400}
  {\path{doi:10.1145/3411764.3445400}}.

\bibitem[SPL{\etalchar{*}}26]{song2026tailvis}
\textsc{Song Y., Park S., Lee S., Cho A., Jeon H., Chung J. J.~Y., Seo J.}:
\newblock {TailVis}: Expressive visualization refinement preserving
  data-binding integrity.
\newblock \emph{IEEE Transactions on Visualization and Computer Graphics (in
  press)} (2026).
\newblock IEEE VIS 2026.

\bibitem[SPP{\etalchar{*}}24]{subramonyam2024envisioning}
\textsc{Subramonyam H., Pea R., Pondoc C.~L., Agrawala M., Seifert C.}:
\newblock Bridging the gulf of envisioning: Cognitive challenges in prompt
  based interactions with {LLMs}.
\newblock In \emph{Proceedings of the {CHI} Conference on Human Factors in
  Computing Systems ({CHI})} (2024), pp.~1--19.
\newblock \href {https://doi.org/10.1145/3613904.3642754}
  {\path{doi:10.1145/3613904.3642754}}.

\bibitem[SS18]{srinivasan2018orko}
\textsc{Srinivasan A., Stasko J.}:
\newblock Orko: Facilitating multimodal interaction for visual exploration and
  analysis of networks.
\newblock \emph{IEEE Transactions on Visualization and Computer Graphics 24}, 1
  (2018), 511--521.
\newblock \href {https://doi.org/10.1109/TVCG.2017.2745219}
  {\path{doi:10.1109/TVCG.2017.2745219}}.

\bibitem[SS21]{srinivasan2021snowy}
\textsc{Srinivasan A., Setlur V.}:
\newblock {Snowy}: Recommending utterances for conversational visual analysis.
\newblock In \emph{Proceedings of the 34th Annual ACM Symposium on User
  Interface Software and Technology (UIST)} (2021), pp.~864--880.
\newblock \href {https://doi.org/10.1145/3472749.3474792}
  {\path{doi:10.1145/3472749.3474792}}.

\bibitem[SSKEA21]{sperrle2021preferences}
\textsc{Sperrle F., Sch{\"a}fer H., Keim D., El-Assady M.}:
\newblock Learning contextualized user preferences for co-adaptive guidance in
  mixed-initiative topic model refinement.
\newblock \emph{Computer Graphics Forum 40}, 3 (2021), 215--226.
\newblock \href {https://doi.org/10.1111/cgf.14301}
  {\path{doi:10.1111/cgf.14301}}.

\bibitem[SSL{\etalchar{*}}23]{shen2023towards}
\textsc{Shen L., Shen E., Luo Y., Yang X., Hu X., Zhang X., Tai Z., Wang J.}:
\newblock Towards natural language interfaces for data visualization: A survey.
\newblock \emph{IEEE Transactions on Visualization and Computer Graphics 29}, 6
  (2023), 3121--3144.
\newblock \href {https://doi.org/10.1109/TVCG.2022.3148007}
  {\path{doi:10.1109/TVCG.2022.3148007}}.

\bibitem[SSS{\etalchar{*}}14]{sacha2014knowledge}
\textsc{Sacha D., Stoffel A., Stoffel F., Kwon B.~C., Ellis G., Keim D.~A.}:
\newblock Knowledge generation model for visual analytics.
\newblock \emph{IEEE Transactions on Visualization and Computer Graphics 20},
  12 (2014), 1604--1613.
\newblock \href {https://doi.org/10.1109/TVCG.2014.2346481}
  {\path{doi:10.1109/TVCG.2014.2346481}}.

\bibitem[SSS20]{saktheeswaran2020touch}
\textsc{Saktheeswaran A., Srinivasan A., Stasko J.}:
\newblock {Touch? Speech? or Touch and Speech? Investigating} multimodal
  interaction for visual network exploration and analysis.
\newblock \emph{IEEE Transactions on Visualization and Computer Graphics 26}, 6
  (2020), 2168--2179.
\newblock \href {https://doi.org/10.1109/TVCG.2020.2970512}
  {\path{doi:10.1109/TVCG.2020.2970512}}.

\bibitem[ST22]{setlur2022chatbot}
\textsc{Setlur V., Tory M.}:
\newblock How do you converse with an analytical chatbot? {R}evisiting
  {G}ricean maxims for designing analytical conversational behavior.
\newblock In \emph{Proceedings of the 2022 CHI Conference on Human Factors in
  Computing Systems} (2022), pp.~1--17.
\newblock \href {https://doi.org/10.1145/3491102.3501972}
  {\path{doi:10.1145/3491102.3501972}}.

\bibitem[STD19]{setlur2019inferencing}
\textsc{Setlur V., Tory M., Djalali A.}:
\newblock Inferencing underspecified natural language utterances in visual
  analysis.
\newblock In \emph{Proceedings of the 24th International Conference on
  Intelligent User Interfaces ({IUI})} (2019), pp.~40--51.
\newblock \href {https://doi.org/10.1145/3301275.3302270}
  {\path{doi:10.1145/3301275.3302270}}.

\bibitem[SWB{\etalchar{*}}26]{shahriari2026nexo}
\textsc{Shahriari R., Whorton J., Bona J., Sexton K., Brochhausen M., Ruiz J.,
  Ragan E.~D.}:
\newblock {NEXO}: Adaptive visualization for comparative exploration of
  knowledge graphs with natural language interaction.
\newblock \emph{IEEE Transactions on Visualization and Computer Graphics (in
  press)} (2026).
\newblock IEEE VIS 2026.

\bibitem[SWQ{\etalchar{*}}26]{shen2026iai}
\textsc{Shen L., Wang Y., Qu H., Xie X., Li H.}:
\newblock Interaction-augmented instruction: Modeling the synergy of prompts
  and interactions in human-{GenAI} collaboration.
\newblock In \emph{Proceedings of the 2026 CHI Conference on Human Factors in
  Computing Systems (CHI)} (2026), pp.~1--21.
\newblock \href {https://doi.org/10.1145/3772318.3790505}
  {\path{doi:10.1145/3772318.3790505}}.

\bibitem[TAK{\etalchar{*}}25]{tang2025agentic}
\textsc{Tang X., Abulikemu R., Krokos E., Whitley K., Wang X., North C.}:
\newblock Agentic reasoning and refinement through semantic interaction.
\newblock arXiv preprint, 2025.
\newblock arXiv:2510.02157.

\bibitem[TCD{\etalchar{*}}25]{tian2025chartgpt}
\textsc{Tian Y., Cui W., Deng D., Yi X., Yang Y., Zhang H., Wu Y.}:
\newblock {ChartGPT}: Leveraging {LLMs} to generate charts from abstract
  natural language.
\newblock \emph{IEEE Transactions on Visualization and Computer Graphics 31}, 3
  (2025), 1731--1745.
\newblock \href {https://doi.org/10.1109/TVCG.2024.3368621}
  {\path{doi:10.1109/TVCG.2024.3368621}}.

\bibitem[TDKN26]{thinh2026fyi}
\textsc{Thinh N.-T., Du Y., Konrad P.~M., Narechania A.}:
\newblock {Fact-Check Your Information (FYI)}: A design probe to understand how
  people actually fact-check data-driven articles.
\newblock \emph{IEEE Transactions on Visualization and Computer Graphics (in
  press)} (2026).
\newblock IEEE VIS 2026.

\bibitem[TLT{\etalchar{*}}25]{tabalba2025pragmatics}
\textsc{Tabalba Jr. R.~S., Lee C.~J., Tran G., Kirshenbaum N., Leigh J.}:
\newblock A pragmatics-based approach to proactive digital assistants for data
  exploration.
\newblock In \emph{Proceedings of the 7th {ACM} Conference on Conversational
  User Interfaces ({CUI})} (2025), pp.~1--14.
\newblock \href {https://doi.org/10.1145/3719160.3736632}
  {\path{doi:10.1145/3719160.3736632}}.

\bibitem[TS19]{tory2019do}
\textsc{Tory M., Setlur V.}:
\newblock Do what {I} mean, not what {I} say! {D}esign considerations for
  supporting intent and context in analytical conversation.
\newblock In \emph{2019 IEEE Conference on Visual Analytics Science and
  Technology (VAST)} (2019), pp.~93--103.
\newblock \href {https://doi.org/10.1109/VAST47406.2019.8986918}
  {\path{doi:10.1109/VAST47406.2019.8986918}}.

\bibitem[UDJB26]{ueno2026viscanvas}
\textsc{Ueno Y., Danzy III B., Jiang Z., Bryan C.}:
\newblock {VisCanvas}: A node-based interface for exploratory visualization
  authoring with {LLMs}.
\newblock \emph{IEEE Transactions on Visualization and Computer Graphics (in
  press)} (2026).
\newblock IEEE VIS 2026.

\bibitem[VAM{\etalchar{*}}22]{voigt2022why}
\textsc{Voigt H., Ala{\c{c}}am {\"O}., Meuschke M., Lawonn K., Zarrie{\ss} S.}:
\newblock The why and the how: A survey on natural language interaction in
  visualization.
\newblock In \emph{Proceedings of the 2022 Conference of the North American
  Chapter of the Association for Computational Linguistics: Human Language
  Technologies} (2022), pp.~348--374.
\newblock \href {https://doi.org/10.18653/v1/2022.naacl-main.27}
  {\path{doi:10.18653/v1/2022.naacl-main.27}}.

\bibitem[VCM{\etalchar{*}}23]{voigt2023vist5}
\textsc{Voigt H., Carvalhais N., Meuschke M., Reichstein M., Zarrie{\ss} S.,
  Lawonn K.}:
\newblock {VIST5}: An adaptive, retrieval-augmented language model for
  visualization-oriented dialog.
\newblock In \emph{Proceedings of the 2023 Conference on Empirical Methods in
  Natural Language Processing: System Demonstrations} (2023), pp.~70--81.
\newblock \href {https://doi.org/10.18653/v1/2023.emnlp-demo.5}
  {\path{doi:10.18653/v1/2023.emnlp-demo.5}}.

\bibitem[VGIW24]{vaithilingam2024dynavis}
\textsc{Vaithilingam P., Glassman E.~L., Inala J.~P., Wang C.}:
\newblock {DynaVis}: Dynamically synthesized {UI} widgets for visualization
  editing.
\newblock In \emph{Proceedings of the CHI Conference on Human Factors in
  Computing Systems} (2024), pp.~1--17.
\newblock \href {https://doi.org/10.1145/3613904.3642639}
  {\path{doi:10.1145/3613904.3642639}}.

\bibitem[VLM{\etalchar{*}}26]{vink2026zipline}
\textsc{Vink S., Li S., Montambault B., Behrisch M., Li M., Chang R.}:
\newblock {ZipLine}: Visual analysis of multivariate graphs with predicate
  logic.
\newblock \emph{IEEE Transactions on Visualization and Computer Graphics (in
  press)} (2026).
\newblock IEEE VIS 2026.

\bibitem[Wat01]{wattenberg2001sketching}
\textsc{Wattenberg M.}:
\newblock Sketching a graph to query a time-series database.
\newblock In \emph{{CHI} '01 Extended Abstracts on Human Factors in Computing
  Systems} (2001), pp.~381--382.
\newblock \href {https://doi.org/10.1145/634067.634292}
  {\path{doi:10.1145/634067.634292}}.

\bibitem[WBFE17]{wall2017warning}
\textsc{Wall E., Blaha L.~M., Franklin L., Endert A.}:
\newblock Warning, bias may occur: A proposed approach to detecting cognitive
  bias in interactive visual analytics.
\newblock In \emph{2017 {IEEE} Conference on Visual Analytics Science and
  Technology ({VAST})} (2017), pp.~104--115.
\newblock \href {https://doi.org/10.1109/VAST.2017.8585669}
  {\path{doi:10.1109/VAST.2017.8585669}}.

\bibitem[WLD{\etalchar{*}}25]{wang2025dataformulator2}
\textsc{Wang C., Lee B., Drucker S.~M., Marshall D., Gao J.}:
\newblock {Data Formulator 2}: Iterative creation of data visualizations, with
  {AI} transforming data along the way.
\newblock In \emph{Proceedings of the 2025 CHI Conference on Human Factors in
  Computing Systems} (2025), pp.~1--17.
\newblock \href {https://doi.org/10.1145/3706598.3713296}
  {\path{doi:10.1145/3706598.3713296}}.

\bibitem[WLJ{\etalchar{*}}12]{walny2012pen}
\textsc{Walny J., Lee B., Johns P., Henry~Riche N., Carpendale S.}:
\newblock Understanding pen and touch interaction for data exploration on
  interactive whiteboards.
\newblock \emph{IEEE Transactions on Visualization and Computer Graphics 18},
  12 (2012), 2779--2788.
\newblock \href {https://doi.org/10.1109/TVCG.2012.275}
  {\path{doi:10.1109/TVCG.2012.275}}.

\bibitem[WNC{\etalchar{*}}22]{wall2022left}
\textsc{Wall E., Narechania A., Coscia A., Paden J., Endert A.}:
\newblock Left, right, and gender: Exploring interaction traces to mitigate
  human biases.
\newblock \emph{IEEE Transactions on Visualization and Computer Graphics 28}, 1
  (2022), 966--975.
\newblock \href {https://doi.org/10.1109/TVCG.2021.3114862}
  {\path{doi:10.1109/TVCG.2021.3114862}}.

\bibitem[WQM{\etalchar{*}}17]{wongsuphasawat2017voyager2}
\textsc{Wongsuphasawat K., Qu Z., Moritz D., Chang R., Ouk F., Anand A.,
  Mackinlay J., Howe B., Heer J.}:
\newblock {Voyager 2}: Augmenting visual analysis with partial view
  specifications.
\newblock In \emph{Proceedings of the 2017 CHI Conference on Human Factors in
  Computing Systems} (2017), pp.~2648--2659.
\newblock \href {https://doi.org/10.1145/3025453.3025768}
  {\path{doi:10.1145/3025453.3025768}}.

\bibitem[WQZC24]{wang2024graph}
\textsc{Wang Y., Qi Y., Zhang X.~L., Chen S.}:
\newblock Graph-neural-network-based user intent understanding for visual
  analytics.
\newblock In \emph{Proceedings of the 2024 {IEEE} 17th Pacific Visualization
  Conference ({PacificVis})} (2024), pp.~11--21.
\newblock \href {https://doi.org/10.1109/PacificVis60374.2024.00011}
  {\path{doi:10.1109/PacificVis60374.2024.00011}}.

\bibitem[WSS{\etalchar{*}}26]{wang2026figures}
\textsc{Wang Y., Sheng R., Shao E., Qian Y., Li H., Cao N., Wang D.}:
\newblock Figures as interfaces: Toward {LLM}-native artifacts for scientific
  discovery.
\newblock arXiv preprint, 2026.
\newblock arXiv:2604.08491v3.

\bibitem[WTL24]{wang2024dataformulator}
\textsc{Wang C., Thompson J., Lee B.}:
\newblock {Data Formulator}: {AI}-powered concept-driven visualization
  authoring.
\newblock \emph{IEEE Transactions on Visualization and Computer Graphics 30}, 1
  (2024), 1128--1138.
\newblock \href {https://doi.org/10.1109/TVCG.2023.3326585}
  {\path{doi:10.1109/TVCG.2023.3326585}}.

\bibitem[WWS{\etalchar{*}}22]{wu2022ai4vis}
\textsc{Wu A., Wang Y., Shu X., Moritz D., Cui W., Zhang H., Zhang D., Qu H.}:
\newblock {AI4VIS}: Survey on artificial intelligence approaches for data
  visualization.
\newblock \emph{IEEE Transactions on Visualization and Computer Graphics 28},
  12 (2022), 5049--5070.
\newblock \href {https://doi.org/10.1109/TVCG.2021.3099002}
  {\path{doi:10.1109/TVCG.2021.3099002}}.

\bibitem[WWT{\etalchar{*}}26]{wen2026exploring}
\textsc{Wen Z., Weng L., Tang Y., Zhang R., Liu Y., Pan B., Zhu M., Chen W.}:
\newblock Exploring multimodal prompt for visualization authoring with large
  language models.
\newblock \emph{IEEE Transactions on Visualization and Computer Graphics 32}, 9
  (2026), 7685--7700.
\newblock \href {https://doi.org/10.1109/TVCG.2026.3701510}
  {\path{doi:10.1109/TVCG.2026.3701510}}.

\bibitem[XOW{\etalchar{*}}20]{xu2020provenance}
\textsc{Xu K., Ottley A., Walchshofer C., Streit M., Chang R., Wenskovitch J.}:
\newblock Survey on the analysis of user interactions and visualization
  provenance.
\newblock \emph{Computer Graphics Forum 39}, 3 (2020), 757--783.
\newblock \href {https://doi.org/10.1111/cgf.14035}
  {\path{doi:10.1111/cgf.14035}}.

\bibitem[XZX{\etalchar{*}}24]{xie2024waitgpt}
\textsc{Xie L., Zheng C., Xia H., Qu H., Chen Z.-T.}:
\newblock {WaitGPT}: Monitoring and steering conversational {LLM} agent in data
  analysis with on-the-fly code visualization.
\newblock In \emph{Proceedings of the 37th Annual ACM Symposium on User
  Interface Software and Technology} (2024), pp.~1--14.
\newblock \href {https://doi.org/10.1145/3654777.3676374}
  {\path{doi:10.1145/3654777.3676374}}.

\bibitem[YCON25]{yanez2025adaptive}
\textsc{Yanez F., Conati C., Ottley A., Nobre C.}:
\newblock The state of the art in user-adaptive visualizations.
\newblock \emph{Computer Graphics Forum 44}, 1 (2025), e15271.
\newblock \href {https://doi.org/10.1111/cgf.15271}
  {\path{doi:10.1111/cgf.15271}}.

\bibitem[YHH{\etalchar{*}}24]{ye2024generative}
\textsc{Ye Y., Hao J., Hou Y., Wang Z., Xiao S., Luo Y., Zeng W.}:
\newblock Generative {AI} for visualization: State of the art and future
  directions.
\newblock \emph{Visual Informatics 8}, 2 (2024), 43--66.
\newblock \href {https://doi.org/10.1016/j.visinf.2024.04.003}
  {\path{doi:10.1016/j.visinf.2024.04.003}}.

\bibitem[YKSJ07]{yi2007interaction}
\textsc{Yi J.~S., Kang Y.~A., Stasko J.~T., Jacko J.~A.}:
\newblock Toward a deeper understanding of the role of interaction in
  information visualization.
\newblock \emph{IEEE Transactions on Visualization and Computer Graphics 13}, 6
  (2007), 1224--1231.
\newblock \href {https://doi.org/10.1109/TVCG.2007.70515}
  {\path{doi:10.1109/TVCG.2007.70515}}.

\bibitem[YS20]{yu2020flowsense}
\textsc{Yu B., Silva C.~T.}:
\newblock {FlowSense}: A natural language interface for visual data exploration
  within a dataflow system.
\newblock \emph{IEEE Transactions on Visualization and Computer Graphics 26}, 1
  (2020), 1--11.
\newblock \href {https://doi.org/10.1109/TVCG.2019.2934668}
  {\path{doi:10.1109/TVCG.2019.2934668}}.

\bibitem[YWY{\etalchar{*}}26]{yang2026smgvis}
\textsc{Yang Y., Wang K., Yi C., Hu C., Lan X., Chen S.}:
\newblock {SMG-Vis}: Supporting judgment in multi-target social media analysis
  through group exploration and stance reasoning.
\newblock \emph{IEEE Transactions on Visualization and Computer Graphics (in
  press)} (2026).
\newblock IEEE VIS 2026.

\bibitem[ZBZ{\etalchar{*}}26]{zhou2026provagt}
\textsc{Zhou Q., Bi Q., Zhou W., Chen D., Fu S.}:
\newblock {PROVA-GT}: {PROvenance}-centered visual analytics for grounded
  theory.
\newblock \emph{IEEE Transactions on Visualization and Computer Graphics (in
  press)} (2026).
\newblock IEEE VIS 2026.

\bibitem[ZCF26]{zhu2026keysi}
\textsc{Zhu Y., Chen Y., Faust R.}:
\newblock {KeySI}: An interaction framework for tuning text embeddings based on
  human feedback.
\newblock \emph{IEEE Transactions on Visualization and Computer Graphics (in
  press)} (2026).
\newblock IEEE VIS 2026.

\bibitem[ZGL{\etalchar{*}}26]{zhang2026dava}
\textsc{Zhang W., Gu X., Liu H., Jiang P., Peng X., Xu Z., Wang Y., Chen W.}:
\newblock {DAVA}: Decoding art with visual analytics through feature modeling
  and multi-agent collaboration.
\newblock \emph{IEEE Transactions on Visualization and Computer Graphics 32}, 3
  (2026), 2773--2786.
\newblock \href {https://doi.org/10.1109/TVCG.2026.3653892}
  {\path{doi:10.1109/TVCG.2026.3653892}}.

\bibitem[ZQZC26]{zheng2026intelligent}
\textsc{Zheng Z., Qiu T., Zhao Y., Chen S.}:
\newblock {Intelligent Drill-Down}: Large language model-driven drill-down
  technique for human-{AI} collaborative visual exploration.
\newblock In \emph{2026 IEEE 19th Pacific Visualization Conference
  (PacificVis)} (2026), pp.~335--345.
\newblock \href {https://doi.org/10.1109/PacificVis68791.2026.00042}
  {\path{doi:10.1109/PacificVis68791.2026.00042}}.

\bibitem[ZSF{\etalchar{*}}26]{zhao2026proactiveva}
\textsc{Zhao Y., Shu X., Fan L., Gao L., Zhang Y., Chen S.}:
\newblock {ProactiveVA}: Proactive visual analytics with {LLM}-based {UI}
  agent.
\newblock \emph{IEEE Transactions on Visualization and Computer Graphics 32}, 1
  (2026), 451--461.
\newblock \href {https://doi.org/10.1109/TVCG.2025.3642628}
  {\path{doi:10.1109/TVCG.2025.3642628}}.

\bibitem[ZWWG21]{zhou2021focus}
\textsc{Zhou Z., Wen X., Wang Y., Gotz D.}:
\newblock Modeling and leveraging analytic focus during exploratory visual
  analysis.
\newblock In \emph{Proceedings of the {CHI} Conference on Human Factors in
  Computing Systems ({CHI})} (2021), pp.~1--15.
\newblock \href {https://doi.org/10.1145/3411764.3445674}
  {\path{doi:10.1145/3411764.3445674}}.

\bibitem[ZWX{\etalchar{*}}25]{zhao2025lightva}
\textsc{Zhao Y., Wang J., Xiang L., Zhang X., Guo Z., Turkay C., Zhang Y., Chen
  S.}:
\newblock {LightVA}: Lightweight visual analytics with {LLM} agent-based task
  planning and execution.
\newblock \emph{IEEE Transactions on Visualization and Computer Graphics 31}, 9
  (2025), 6162--6177.
\newblock \href {https://doi.org/10.1109/TVCG.2024.3496112}
  {\path{doi:10.1109/TVCG.2024.3496112}}.

\bibitem[ZZZ{\etalchar{*}}25]{zhao2025leva}
\textsc{Zhao Y., Zhang Y., Zhang Y., Zhao X., Wang J., Shao Z., Turkay C., Chen
  S.}:
\newblock {LEVA}: Using large language models to enhance visual analytics.
\newblock \emph{IEEE Transactions on Visualization and Computer Graphics 31}, 3
  (2025), 1830--1847.
\newblock \href {https://doi.org/10.1109/TVCG.2024.3368060}
  {\path{doi:10.1109/TVCG.2024.3368060}}.

\end{thebibliography}
\end{document}